\documentclass[twocolumn,twocolappendix]{aastex7} 
\usepackage{multirow}
\usepackage{wasysym}
\usepackage{enumerate}
\usepackage{amssymb} 
\usepackage{verbatim}

\usepackage{siunitx}

\newcommand{\kms}{\ensuremath{\mathrm{km\,s}^{-1}}}

\newcommand{\msun}{$M_{\odot}$}

\newcommand{\OMG}{\texttt{OMG}}

\newcommand{\mj}{$M_{J}$}
\newcommand{\rj}{$R_{J}$}
\newcommand{\mearth}{\ensuremath{M_\oplus}}
\newcommand{\rearth}{\ensuremath{R_\oplus}}

\newcommand{\jitterblue}{\ensuremath{0.00053^{+0.00053}_{-0.00037}}}
\newcommand{\jitterred}{\ensuremath{0.00358^{+0.00077}_{-0.00100}}}
\newcommand{\diskfluxratiored}{\ensuremath{0.35^{+0.23}_{-0.16}}}
\newcommand{\ldoneblue}{\ensuremath{0.18^{+0.10}_{-0.10}}} 
\newcommand{\ldtwoblue}{\ensuremath{0.286^{+0.100}_{-0.098}}}
\newcommand{\ldonered}{\ensuremath{0.154^{+0.101}_{-0.098}}}
\newcommand{\ldtwored}{\ensuremath{0.321^{+0.098}_{-0.098}}}
\newcommand{\periodione}{\ensuremath{2.4512^{+0.0026}_{-0.0024}}}
\newcommand{\perioditwo}{\ensuremath{1.2256^{+0.0013}_{-0.0012}}}
\newcommand{\periodithree}{\ensuremath{0.81707^{+0.00088}_{-0.00081}}}
\newcommand{\ttransiti}{\ensuremath{942.9762^{+0.0022}_{-0.0019}}}
\newcommand{\durationi}{\ensuremath{1.42^{+0.15}_{-0.23}}}
\newcommand{\bi}{\ensuremath{0.95^{+0.39}_{-0.28}}}
\newcommand{\rprsi}{\ensuremath{0.18^{+0.33}_{-0.06}}}
\newcommand{\radi}{\ensuremath{4.56^{+8.38}_{-1.51}}}
\newcommand{\ttransitii}{\ensuremath{943.0829^{+0.0011}_{-0.0011}}}
\newcommand{\durationii}{\ensuremath{2.13^{+0.12}_{-0.14}}}
\newcommand{\bii}{\ensuremath{0.93^{+0.39}_{-0.15}}}
\newcommand{\rprsii}{\ensuremath{0.25^{+0.32}_{-0.06}}}
\newcommand{\radii}{\ensuremath{6.52^{+8.16}_{-1.73}}}
\newcommand{\ttransitiii}{\ensuremath{944.837^{+0.010}_{-0.025}}}
\newcommand{\durationiii}{\ensuremath{2.97^{+1.24}_{-0.56}}}
\newcommand{\biii}{\ensuremath{0.81^{+0.45}_{-0.47}}}
\newcommand{\rprsiii}{\ensuremath{0.34^{+0.34}_{-0.07}}}
\newcommand{\radiii}{\ensuremath{8.88^{+8.53}_{-1.94}}}
\newcommand{\periodii}{\ensuremath{1.64^{+1.47}_{-0.26}}}
\newcommand{\periodiii}{\ensuremath{2.81^{+1.96}_{-0.79}}}
\newcommand{\aii}{\ensuremath{0.0056^{+0.0038}_{-0.0009}}}
\newcommand{\aiii}{\ensuremath{0.0080^{+0.0038}_{-0.0022}}}
\newcommand{\aione}{\ensuremath{0.00715^{+0.00087}_{-0.00078}}}
\newcommand{\aitwo}{\ensuremath{0.00450^{+0.00055}_{-0.00049}}}
\newcommand{\aithree}{\ensuremath{0.00344^{+0.00042}_{-0.00037}}}

\usepackage{xcolor}
\definecolor{new_color}{HTML}{CF0000}
\definecolor{new_green}{HTML}{e69b1c}

\newcommand{\bedit}[1]{#1}

\shorttitle{A Multi-moon System around STORM 58?}
\shortauthors{Vanderburg et al. }

\begin{document}

\title{Storms are Brewing in Orion: multiple candidate exomoons transiting the super-Jupiter STORM 58}

\correspondingauthor{Andrew Vanderburg}
\email{avanderburg@cfa.harvard.edu}

\author[0000-0001-7246-5438]{Andrew Vanderburg}
\altaffiliation{Sloan Research Fellow}
\email{avanderburg@cfa.harvard.edu}
\affiliation{Center for Astrophysics, Harvard \& Smithsonian, 60 Garden Street, Cambridge, MA 02138, USA}

\author[0000-0002-9521-9798]{Mary Anne Limbach}
\email{mlimbach@umich.edu}
\affiliation{Department of Astronomy, University of Michigan, Ann Arbor, MI 48109, USA}

\author[0000-0003-3980-7808]{Yao Tang}
\affiliation{Department of Astronomy and Astrophysics, University of California, Santa Cruz, Santa Cruz, CA 95064, USA}
\email{ytang62@ucsc.edu}

\author[0009-0004-7835-3356]{Matson Garza}
\email{matson.garza@cfa.harvard.edu}
\affiliation{Center for Astrophysics, Harvard \& Smithsonian, 60 Garden Street, Cambridge, MA 02138, USA}

\author[0000-0002-0140-4475]{Aster G. Barry-Taylor}
\altaffiliation{Fannie and John Hertz Foundation Fellow}
\affiliation{Department of Astronomy, University of Michigan, Ann Arbor, MI 48109, USA}
\email{agtaylor@umich.edu}

\author[0009-0002-2901-8661]{Kaylee Barrera}
\altaffiliation{NSF Graduate Research Fellow}
\email{kbarrera@fas.harvard.edu}
\affiliation{Center for Astrophysics, Harvard \& Smithsonian, 60 Garden Street, Cambridge, MA 02138, USA}

\author[0000-0001-8943-9148]{Reza Ashtari}
\affiliation{Johns Hopkins APL, 11100 Johns Hopkins Rd, Laurel, MD 20723, USA}
\email{reza.ashtari@jhuapl.edu}

\author[0000-0003-1863-4960]{Matthew De Furio}
\affiliation{Department of Astronomy, The University of Texas at Austin, 2515 Speedway, Stop C1400, Austin, TX 78712, USA}
\email{defurio@utexas.edu}

\author[0000-0002-8167-1767]{Fred C. Adams}
\affiliation{Department of Physics, University of Michigan, Ann Arbor, MI 48109, USA}
\affiliation{Department of Astronomy, University of Michigan, Ann Arbor, MI 48109, USA}
\email{fca@umich.edu}

\author[0000-0002-8399-472X]{Madyson G. Barber}
\email{madysonb@live.unc.edu}
\affiliation{Department of Physics and Astronomy, The University of North Carolina at Chapel Hill, Chapel Hill, NC 27599-3255, USA}

\author[0000-0001-7255-3251]{\bedit{Gabriele Cugno}}
\affiliation{Department of Astrophysics, University of Z\"urich, Winterthurerstrasse 190, 8057 Z\"urich, Switzerland}
\email{gabriele.cugno@uzh.ch}

\author[0000-0002-9843-4354]{Jonathan J. Fortney}
\affiliation{Department of Astronomy and Astrophysics, University of California, Santa Cruz, Santa Cruz, CA 95064, USA}
\email{jfortney@ucsc.edu}

\author[0000-0003-4557-414X]{Kyle Franson}
\affiliation{Department of Astronomy and Astrophysics, University of California, Santa Cruz, Santa Cruz, CA 95064, USA}
\affiliation{Department of Astronomy, University of Michigan, Ann Arbor, MI 48109, USA}
\altaffiliation{NHFP Sagan Fellow}
\email{kfranson@ucsc.edu}

\author[0009-0008-5864-9415]{Brooke Kotten}
\altaffiliation{NSF Graduate Research Fellow}
\affiliation{Department of Astronomy, University of Michigan, Ann Arbor, MI 48109, USA}
\email[]{bkotten@umich.edu}

\author[0000-0001-9811-568X]{Adam Kraus}
\affiliation{Department of Astronomy, The University of Texas at Austin, 2515 Speedway, Stop C1400, Austin, TX 78712, USA}
\email{alk@astro.as.utexas.edu}

\author[orcid=0009-0000-5553-3291]{Maggie Ju}
\affiliation{Department of Physics, University of Wisconsin--Madison, 1150 University Avenue Madison, WI 53706, USA}
\affiliation{Wisconsin Center for Origins Research, University of Wisconsin--Madison, 475 N Charter St, Madison, WI 53706, USA}
\email{mju22@wisc.edu}

\author[0000-0003-3654-1602]{Andrew W. Mann}
\affiliation{Department of Physics and Astronomy, The University of North Carolina at Chapel Hill, Chapel Hill, NC 27599-3255, USA}
\email{awmann@unc.edu}

\author[0000-0003-2015-5029]{Allison M. McCarthy}
\affiliation{School of Physics, Trinity College Dublin, The University of Dublin, Dublin 2, Ireland}
\email{MCCARA45@tcd.ie}

\author[orcid=0009-0006-2956-7969,
gname=Pablo,sname={Mercader-Perez}]{\bedit{Pablo Mercader-Perez}}
\affiliation{Department of Electrical Engineering and Computer Science, MIT}
\affiliation{MIT Kavli Institute for Astrophysics and Space Research}
\email{pablomer@mit.edu}

\author[0000-0001-7615-6798]{James G. Rogers}
\affiliation{Institute of Astronomy, University of Cambridge, Madingley Road, Cambridge CB3 0HA, United Kingdom}
\email{jr2011@cam.ac.uk}

\author[orcid=0000-0001-7493-7419]{Melinda Soares-Furtado}
\affiliation{Department of Astronomy,  University of Wisconsin--Madison, 475 N.~Charter St., Madison, WI 53706, USA}
\affiliation{Department of Physics, University of Wisconsin--Madison, 1150 University Avenue Madison, WI 53706, USA}
\affiliation{Wisconsin Center for Origins Research, University of Wisconsin--Madison, 475 N Charter St, Madison, WI 53706, USA}
\email{mmsoares@wisc.edu}

\author[0000-0002-7352-7941]{Kevin B. Stevenson}
\affiliation{Johns Hopkins APL, 11100 Johns Hopkins Rd, Laurel, MD 20723, USA}
\email{Kevin.Stevenson@jhuapl.edu}

\author[0000-0003-0489-1528]{Johanna M. Vos}
\affiliation{School of Physics, Trinity College Dublin, The University of Dublin, Dublin 2, Ireland}
\email{johanna.vos@tcd.ie}

\author[0000-0003-3008-1975]{Mikayla J. Wilson}
\altaffiliation{NSF Graduate Research Fellow}
\affiliation{Department of Astronomy and Astrophysics, University of California, Santa Cruz, Santa Cruz, CA 95064, USA}
\email[]{mijawils@ucsc.edu}

\begin{abstract}

JWST time-series observations of the Orion Nebula have revealed that the light curve of STORM 58, an $\approx$ 8.5 Jupiter-mass planet located in a dense stellar region near the Trapezium, shows multiple dimming events consistent with transits of orbiting companions. Here, we analyze the STORM 58 light curve and arrive at a tentative physical interpretation of the system. Numerous tests show no indication the signals are instrumental systematics or contamination from other sources; instead, they appear astrophysical and on target. Most false positive scenarios are ruled out, and \bedit{we conclude that while transiting clumps of dust could explain the signals, their morphology is more consistent with transiting exomoons.} Under this assumption, we infer the presence of three candidate exomoons \bedit{with radii of \radi, \radii, and \radiii\ $R_\oplus$ } and most probable periods of 0.82, $\sim$1.5, and $\sim$3 days. Given the very young age of the system (estimates range from 0.1 to 3 Myr) and the likely presence of H/He envelopes, these radii imply moon masses in the range of 0.5 to 10 $M_\oplus$ and moon/planet mass ratios of $10^{-4}-10^{-3}$. \bedit{SED modeling and $\approx$30\% shallower transits at 2.5\micron\ than 1.6\micron\ suggest} infrared excess emission consistent with an inner disk or ring system near the Roche limit. STORM 58 may therefore represent an infant analog of the Galilean moons of Jupiter and --- if confirmed --- would provide a first glimpse at satellite formation beyond the solar system.

\end{abstract}

\keywords{\uat{Time domain astronomy}{2109} --- \uat{Natural satellites (Extrasolar)}{483} --- \uat{Transits}{1711} --- \uat{Young star clusters}{1833}}

\section{Introduction}\label{sec:intro}

Over 30 years ago, the hot Jupiter 51 Pegasi b \citep{Mayor1995Natur} kickstarted the study of exoplanets, but even before that discovery was made, there were already indications that exoplanets existed and were remarkably diverse. The earliest hints of exoplanets \citep{Campbell1988ApJ, Latham1989Natur, Walker1992ApJL} suggested massive planets larger than those in the solar system in unexpected architectures. Even more surprising was the discovery of planet candidates orbiting pulsars \citep{Bailes1991Natur, Wolszczan1992Natur}, whose formation and survival was a puzzle.  Even though some of the early candidates \citep{Latham1989Natur, Bailes1991Natur} ended up being false positives \citep{Lyne1992Natur, Kiefer2019A&A, Winn2022AJ}, they conclusively demonstrated that technology had advanced to the point where planets were detectable, and they already hinted at the incredible diversity in the exoplanet population we know today \citep{Christiansen2025PSJ}. 

Now, we may be witnessing a similar process unfold with early candidate discoveries of exomoons. Even though astronomers are still awaiting the first confident discovery of a moon outside the solar system, a small group of exomoon candidates is beginning to emerge \citep{Teachey2018candidate, Teachey_2018, Oza_2019, Lazzoni_2020, Limbach2021, Kipping2022NatAs, 2026A&A...705A.217K, Hoy2026Natur}. Like in the early days of exoplanet discovery, these early candidates have attracted controversy \citep{Kreidberg_2019, Kipping2020, Heller2024NatAs}, and some might be false positives \citep{Perez-Rodrigo2026arXiv}. But also like the early exoplanet discoveries, the possible moon detections hint at a much more interesting and diverse set of moon architectures \citep{Hoy2026Natur} and properties \citep{Teachey_2018} than found in the Solar System. If any of these candidates are eventually confirmed, they would fundamentally change our understanding of how and where moons can exist in our universe.

\begin{figure*}[t!]
\centering
\includegraphics[width=0.96\textwidth]{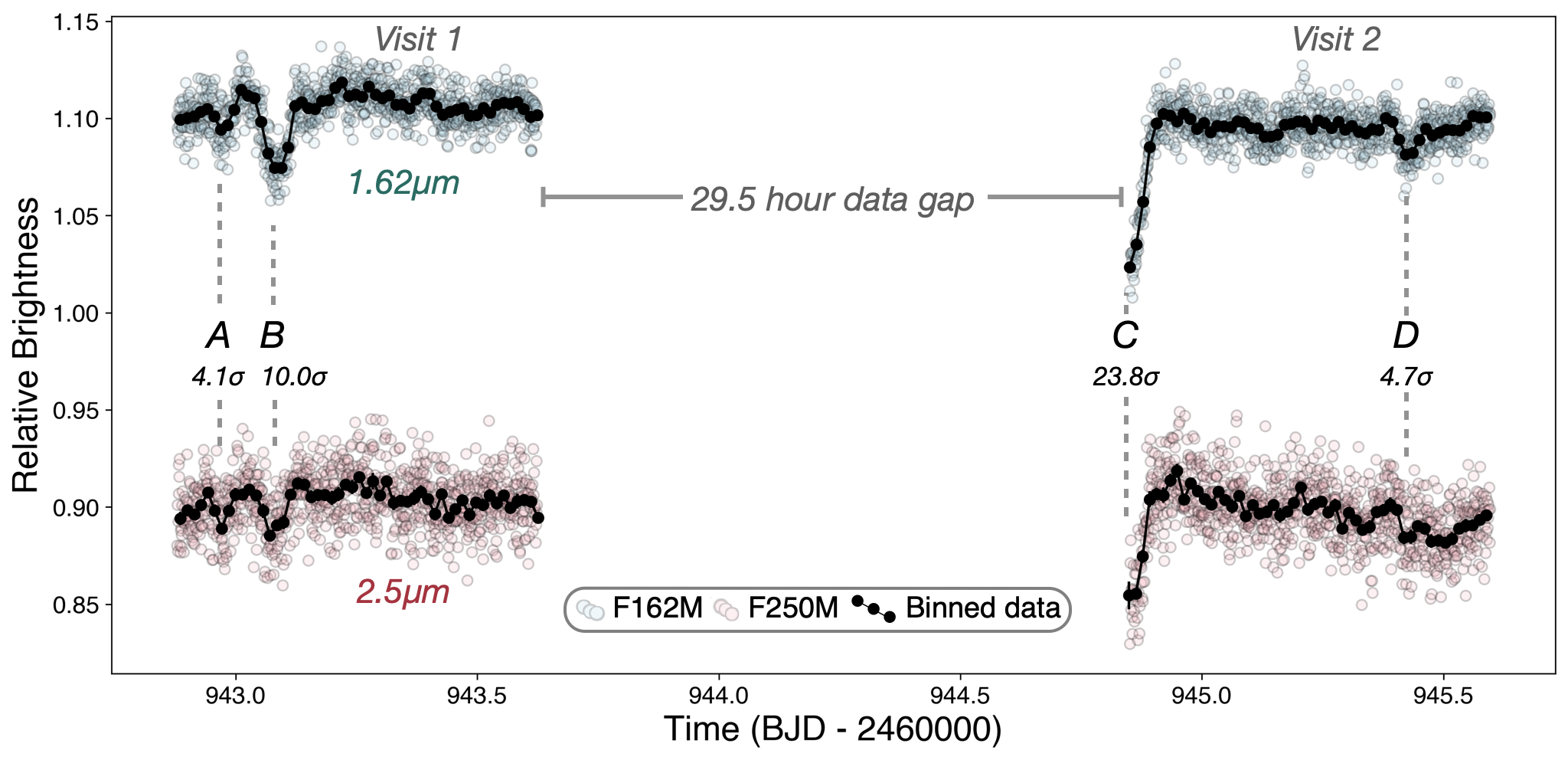}
\caption{Light curve of the planet STORM 58. The top light blue curve shows JWST observations in the F162M bandpass (1.6 microns), while the bottom pink light curve shows simultaneous observations in the F250M bandpass (2.5 microns). Black points show averages in time. Four significant events are visible in the light curves, which we label A, B, C, and D. \bedit{The light curves used in this paper are given as \textit{Data Behind The Figure.}} }
\label{overview}
\end{figure*}

In this paper series, we have added a new entry to this group of potentially transformative exomoon candidates. Using 36 hours of \textit{James Webb Space Telescope} (JWST, \citealt{Gardner2006SSRv}) multi-band time series observations, \citet{Ashtari2026Exomoon} presented the discovery of apparent transits around STORM 58, a planet with mass $M_p \approx 8.5$\,\mj\, in the Orion Nebula Cluster (ONC). STORM 58 is located about 1100 au (projected) from, but not necessarily bound to, a star with mass 0.15 \msun\, and it is situated near the Trapezium (3860 $\pm$ 24 au projected separation from $\theta$ Ori C).  The STORM 58 light curve reveals multiple transit events that are individually detected with SNR = $4-24\sigma$, making it one of the strongest possible exomoon\footnote{The IAU has no definition for a moon, so we follow the convention in literature and consider any objects orbiting a planet or planetary-mass object to be moons regardless of the planet's orbital separation or whether it is currently bound to a star. See, for example, papers referring to a possible free floating planet/exomoon interpretation of the microlensing event MOA-2011-BLG-262 \citep{2014ApJ...785..155B, 2014ApJ...785..156S, 2014ApJ...784...28K,Heller2018haex,2026AJ....172...76K}, works referring to moons surviving the host planet's ejection from its birth system \citep{Debes2007ApJL, 2019MNRAS.489.2323R, Hong2018ApJ, Avila2021IJAsB}, and papers discussing the detection and habitability of moons around free-floating planet hosts \citep{Chung2016ApJ, Limbach2021, Kleisioti2024A&A, Fu2025RAA, Dahlbudding2026MNRAS}.} signals ever detected. In the discovery paper, \citet{Ashtari2026Exomoon} presented the cold hard facts of the STORM 58 system --- statistically significant transit signals are present in the light curve. Here, we will depart from certainty and move further into the realm of hypothesis and speculation. We will follow the evidence, even when it is not definitive, and lay out what we believe is the best explanation for the observations. 

Our paper is organized as follows: Section \ref{sec:obs} gives a brief overview of the data collection and reduction. Section \ref{instrumental} describes our investigation of whether the transit-like signals could be caused by instrumental systematics, and concludes that the signals are very likely astrophysical. Next, given that the transits are likely astrophysical, in Section \ref{individualtransits}, we carefully measure the properties of each transit, determine if any appear to be repeated, and measure how they change between different bandpasses. Then, with measurements in hand of the transit properties, in Section \ref{interpretation} we consider various interpretations for the system. We consider the usual astrophysical false positives for transiting planets like blended eclipsing binaries, as well as scenarios specific to young objects like occultations from clumps of circumstellar dust. \bedit{While the STORM 58 light curve could be explained to transiting dust clumps \citep[e.g.][]{vanEyken2012ApJ, Yu2015ApJ, David2017ApJ, Bouma2020AJ, Rebull2020AJ}, we conclude that a three-moon system best matches the morphology of the observations}. In Section \ref{finalanalysis}, we model the system under the assumption that the multi-moon hypothesis is correct, and measure system parameters like moon radii and orbital periods. In Section \ref{sec:Discussion}, we discuss various aspects of the system's current state, including the moons' masses, the likely formation location for the host planet, and whether or not it is currently bound to its star. We also compare STORM 58 to other known objects, like the Galilean moons of Jupiter and the TRAPPIST-1 exoplanet system. Finally, we conclude in Section \ref{sec:Conclusion}. 

\section{Observations and Data Reduction}\label{sec:obs}

The observations used in this paper come from the JWST General Observer program 8155, which is described in detail by \citet{Limbach2026Orion}. For convenience, we provide a short description of the observing strategy and data reduction steps here. We made several slight modifications to the procedures described by \citet{Limbach2026Orion}, which we also highlight in this section. 

GO 8155 performed NIRCam \citep{Rieke2023PASP} time series observations of the central region of the ONC for approximately 36 hours in September 2025. The observations were broken into two 18 hour visits that were separated by a 29.5 hour data gap. Observations were obtained simultaneously in two bands. Each 18 hour visit consisted of 1000 exposures taken with a cadence of 64.4 seconds. The shortwave channel used the F162M filter, which is centered at 1.627 $\mu m$ and has an equivalent bandwidth of 0.168 $\mu m$. The longwave channel used the F250M filter, which is centered at 2.503 $\mu m$ and has an equivalent bandwidth of 0.181 $\mu m$. Even though only a quarter of the full NIRCam field of view was observed in both F250M and F162M, the transit candidate STORM 58 fortuitously was observed in both filters. 

Once the data were downlinked to Earth, they were processed by the JWST pipeline, which performed basic processing and ramp fitting to measure count rates to produce files known as \texttt{rateints} data products. Our team downloaded these \texttt{rateint} files from the Mikulski Archive for Space Telescopes (MAST), and used them to produce light curves for the objects reported in this paper series. We then extracted light curves using a variety of different pipelines and methods. The light curve extraction for STORM 58, in particular, is described by \citet{Ashtari2026Exomoon}, who used four different pipelines -- two aperture photometry pipelines (Orion MoonGazer or \texttt{OMG} and \texttt{Eureka!}) and two point spread function (PSF) fitting pipelines (one using a 2D Gaussian model as part of \texttt{OMG}, and one using a realistic JWST point spread function generated by the \texttt{STPSF} package released by STScI). \citet{Ashtari2026Exomoon} found that while all four data reductions gave qualitatively similar results, the highest photometric precision was attained by fitting the images of STORM 58 with a realistic JWST point spread function. The process for generating this particular light curve is described in detail by \citet{Garza2026}.  

For this paper, we decided to start with the PSF-fit light curves produced by \citet{Ashtari2026Exomoon} and \citet{Garza2026}. Out of the box, these light curves did not have any systematics mitigation applied, but \citet{Limbach2026Orion} found that performing a simple diagnostic parameter decorrelation often improved the photometric precision of light curves from the \texttt{OMG} aperture photometry pipeline. We therefore decided to perform a systematics correction similar to that applied to the \texttt{OMG} light curves on the PSF-fit light curves of STORM 58. We decorrelated the PSF-fit light curve against three different estimates of the background flux (the median and robust mean of the background annulus from the \OMG\ pipeline and the best-fit background flux value from the PSF fit), two estimates of the centroid position (X and Y positions from both the \OMG\ pipeline Gaussian PSF fit as well as those from the \texttt{STPSF} fit), and the width of the PSF ($\sigma_x$ and $\sigma_y$, see Equation 3 of \citealt{Limbach2026Orion}) from the \OMG\ pipeline PSF fit. We also included in the model a best-fit transit model (from a quick Levenberg-Marquardt nonlinear least squares optimization of the light curves, described in Section \ref{transitresponse}, \citealt{mpfit}) in order to guard against the possibility of the systematics correction biasing the shape of the transits. We estimated uncertainties in the light curve by calculating the point-to-point scatter, $\sigma_{p2p})$, defined as: 

\begin{equation} \label{p2pscatter}
    \sigma_{p2p} \approx \frac{1.48}{\sqrt{2}}\rm{median}(|f_{i+1} - f_i|) 
\end{equation}

\noindent where $f_i$ is the flux value at time $t_i$, $f_{i+1}$ is the flux value at the time of the next exposure $t_{i+1}$, and 1.48 is approximately the ratio of the standard deviation of a Gaussian distribution to its median absolute deviation. The systematics correction yielded an improvement in the point-to-point scatter in the light curve of about 2.5\% in F250M and 7.5\% in F162M. 

\begin{figure*}[t!]
\centering
\includegraphics[width=0.96\textwidth]{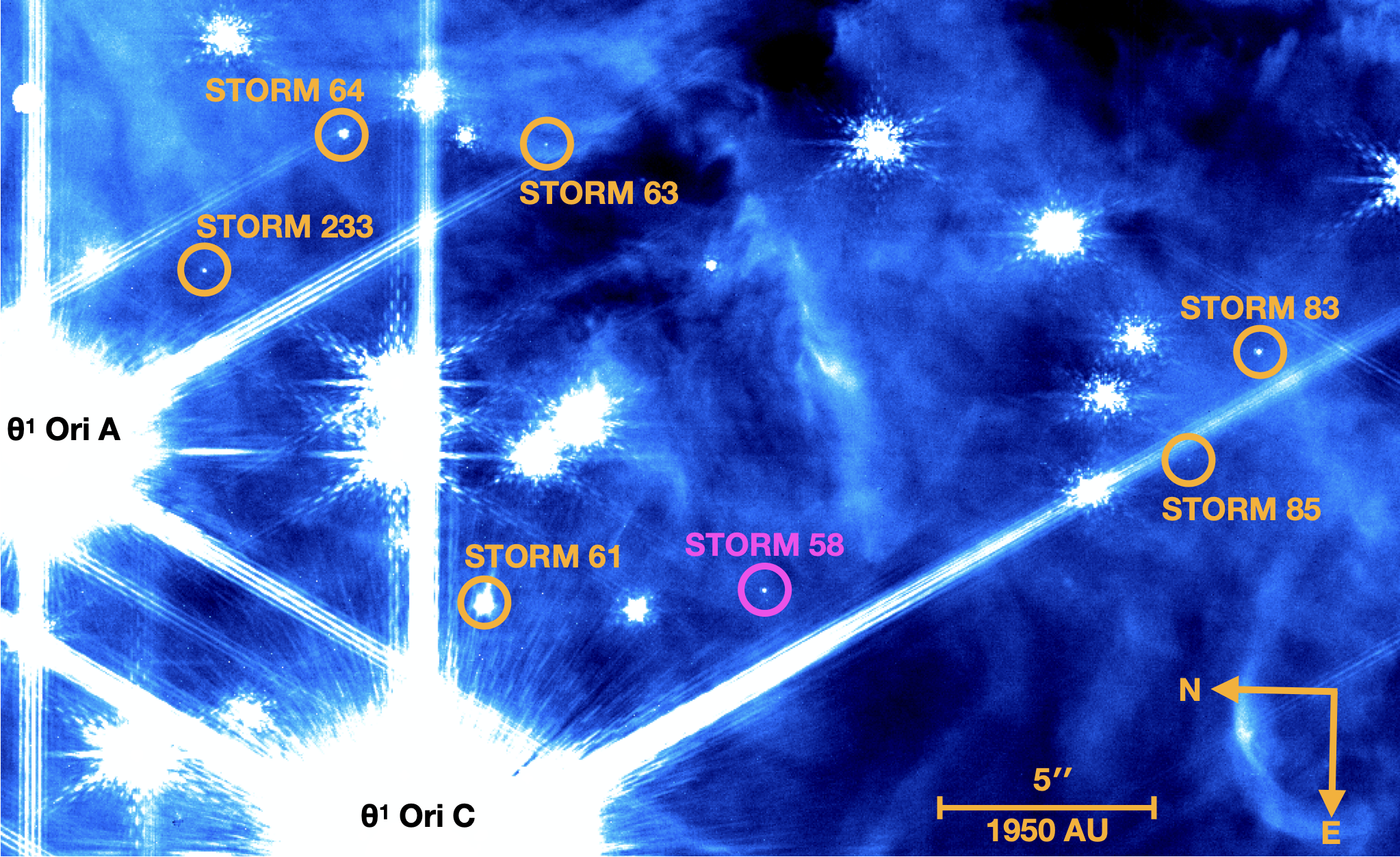}
\caption{JWST F162M image of the region surrounding STORM 58.  STORM 58 is labeled and noted by a magenta circle. Several nearby unsaturated sources are also shown and noted by orange circles; we extract light curves for each of these objects and show them in Figure \ref{neighborlcs}. We also label the bright Trapezium stars $\theta^1$ Ori C and A.  Note that while STORM 58 is located near a diffraction spike from the nearby bright O-star $\theta^1$ Ori C, other objects are located even closer and do not show similar signals, indicating that contamination from the $\theta^1$ Ori C is not the explanation for the apparent transits in the STORM 58 light curve.}
\label{neighborimage}
\end{figure*}

The resulting light curve is shown in Figure \ref{overview}, \bedit{and the light curves are available as \textit{Data Behind The Figure}}.  Four clear dips are visible in the light curve (especially in the more precise F162M band), which we label with letters A, B, C, and D. These four features in the light curve are the focus of this paper. A subset of the JWST F162M image of STORM 58 and its surroundings is shown in Figure \ref{neighborimage}. 

\section{Instrumental False Positive Scenarios} \label{instrumental}

The first possibility to consider in explaining the apparent transits of STORM 58 is that they are caused by instrumental artifacts or systematic effects. Instrumental artifacts are a broad class of false positive signals that are nearly impossible to rule out conclusively (until the signal is confirmed by multiple different instruments or methods), but we can investigate common sources of instrumental false positives and attempt to rule those out. This analysis builds on that done by \citet{Ashtari2026Exomoon}, who established that the signals are statistically significant and robust to reduction methodology. Here we summarize some of their results, and conduct additional tests to aid in our interpretation of the signals. 

\begin{figure}[t!]
\centering
\includegraphics[width=0.45\textwidth]{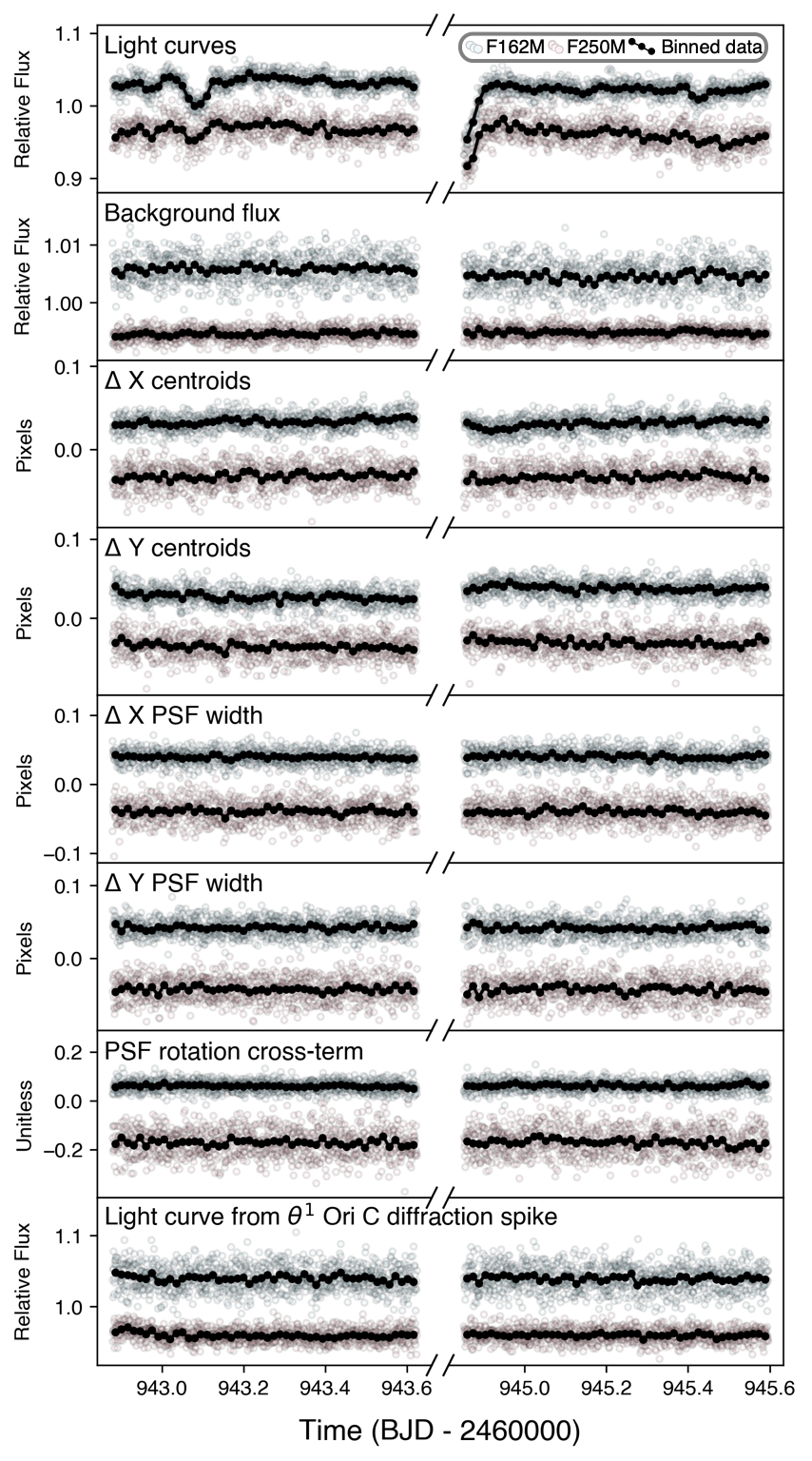}
\caption{Light curve of the planet STORM 58 (\textit{top}) compared with various instrumental diagnostics (\textit{all other panels}). In all plots, light blue points represent measurements from the F162M images, and light red points represent measurements from the F250M images. We plot the background flux measured by the \OMG\ pipeline, as well as diagnostics from the \OMG\ Gaussian PSF fits.  In addition to the instrumental diagnostics, we also show a light curve extracted from part of the diffraction spike from the nearby bright O-type star $\theta^1$ Ori C, one of the four bright members of the Trapezium system. The diffraction spike comes within about 20-40 pixels of the position of STORM 58, but it shows no similar signals, indicating that contamination from the diffraction spike is not responsible for the apparent transits we see. }
\label{diagnostics}
\end{figure}

\begin{figure}[t!]
\centering
\includegraphics[width=0.45\textwidth]{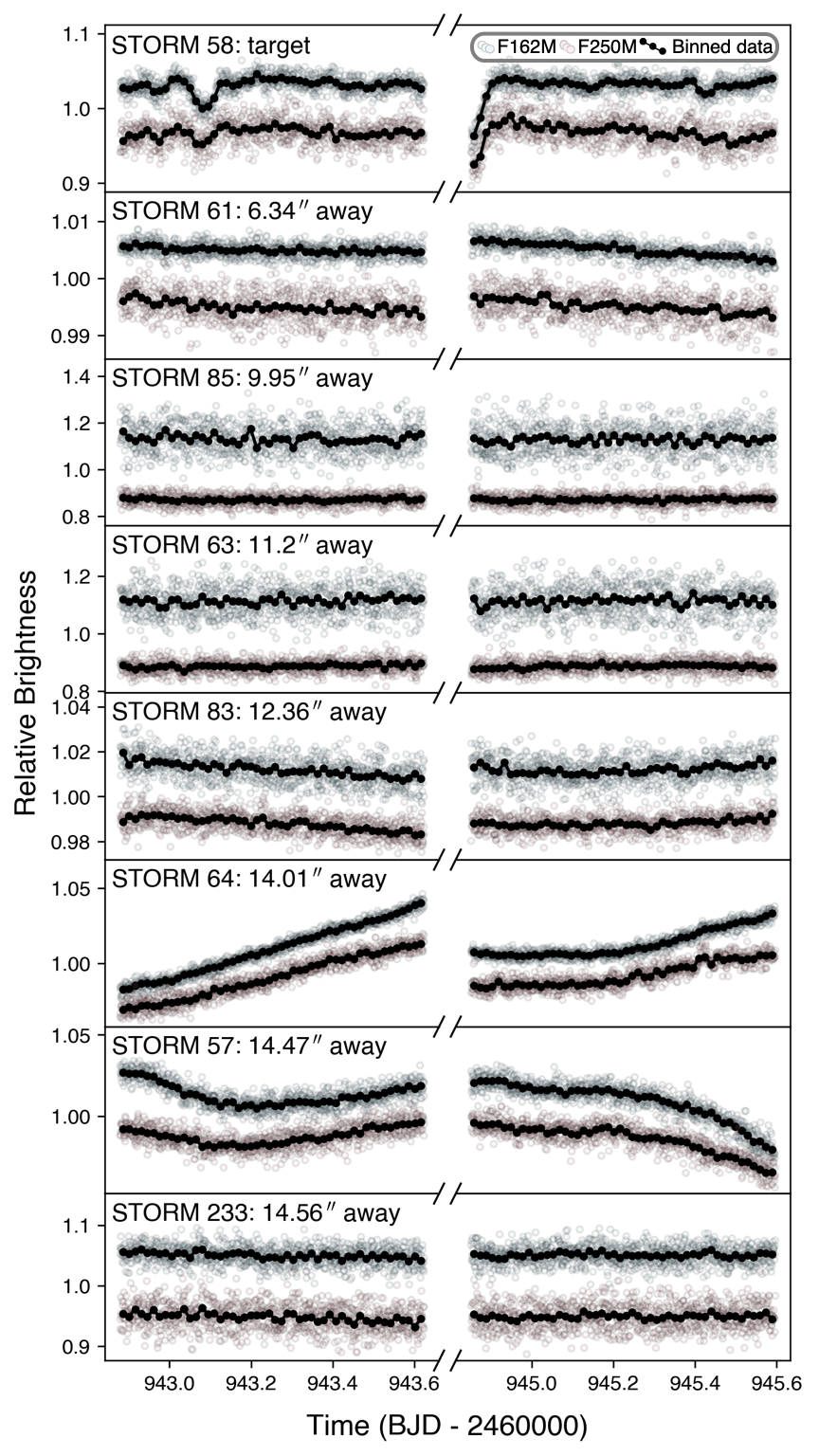}
\caption{Light curve of the planet STORM 58 (\textit{top}) compared with the light curves of the nearest unsaturated sources in the GO 8155 images. No other light curves show similar signals to STORM 58.  }
\label{neighborlcs}
\end{figure}

\subsection{Statistical Significance of Transit Events}

One possibility that must be considered for each possible transit is whether the signal could be a statistical fluke given the noise properties in the light curve. This question was studied extensively by \citet{Ashtari2026Exomoon}, so we will briefly review their findings here.  \cite{Ashtari2026Exomoon} assessed the significance of the events using three complementary methods: (1) a blind search of the GO~8155 light curves comparing the Bayesian evidence for a Gaussian process (GP) model of the host variability with a GP+transit model, (2) the agreement between event timing in independent fits to the F162M and F250M band light curves, and (3) a separate matched-filter analysis, commonly used to measure transit SNRs in TESS and Kepler\footnote{In Kepler parlance, this is known as the ``modelshift uniqueness'' test.} light curves \citep{2002ApJ...564..495J,coughlin2017description,2023ApJ...944L..35G}. Specifically, the matched-filter analysis combined information from both filters and measured each event's response relative to the light curve’s scatter away from transits. All three methods account for red noise in the light curves; the GP explicitly models correlated noise while the match filter response measures power on the specific timescale of the transits. 

\citet{Ashtari2026Exomoon} find that dips~B and C are strongly supported by all three of these diagnostics. The blind transit search recovers corresponding B and C features at consistent times in both bands and identifies STORM 58 as the only source in the survey that is flagged repeatedly with decisive Bayesian evidence for transit-like events. The matched-filter analysis gave a detection significances of $4.1\sigma$, $10.0\sigma$, $23.8\sigma$, and $4.7\sigma$ for dips~A, B, C, and D, respectively. The shallower dips~A and D are each statistically supported by two of the three diagnostics: dip~A is recovered at consistent times in both bands and dip~D is favored by the Bayesian comparison in F162M. Both dips~A and D are independently supported by the matched-filter analysis at $>$4$\sigma$, and if they are repeated transits of the same object (e.g. see Section \ref{dipadconsistency}), their combined matched-filter significance is $6.3\sigma$.  \cite{Ashtari2026Exomoon} conclude that these results provide statistical support for all four transit-like events, so we proceed under the assumption that the signals must be explained by mechanisms other than statistical flukes.

\subsection{Pointing/Focus/Wavefront variations}

The next explanation for the apparent transits of STORM 58 that we consider is that false positive signals might be introduced into the light curve of STORM 58 by a change in either the pointing or focus of the telescope, or other wavefront variations taking place during the observation (e.g. micrometeoroid hits to the mirror). We investigate this possibility by measuring instrumental quantities that should also trace such artifacts. In particular, we measured and inspected diagnostic information from the \texttt{OMG} pipeline, which performs a 2D Gaussian fit to the region surrounding the target in each image of the JWST observations, recording the centroid position as well as changes to the shape of the PSF (both the width in X and Y directions as well as a cross term that rotates the elongated PSF). We also extracted light curves from the diffraction spike of the nearby bright star $\theta^1$ Ori C, which falls within a few arcseconds of STORM 58. We plotted the time series of these diagnostic measurements and searched for anomalies in the instrument's behavior at the times of the measured transits. The observations are shown in Figure \ref{diagnostics}. NIRCam and JWST were extremely well behaved over the course of our observations; none of the time series we investigated showed any unusual behavior at any point during the observations, including at the times of the detected transits, disfavoring an instrumental origin for the signals. 

We also investigated the behavior of other nearby stars at the times of the apparent transits in STORM 58. In wide-field surveys, most instrumental systematics are not unique to one particular target; instead, they manifest in many different targets with similar behavior. We therefore identified the nearest seven unsaturated targets from our program and inspected and plotted their light curves. The targets are labeled in Figure \ref{neighborimage}, and the light curves are shown in Figure \ref{neighborlcs}. None of the light curves of nearby targets show similar transit-like signals to STORM 58. In addition to the careful inspection of these nearest neighboring sources, we performed a visual inspection of all $\approx$ 250 light curves for unsaturated sources in the dataset. None showed any similar signals at the same time as those seen towards STORM 58. 

This test is particularly important for assessing the astrophysical nature of the possible partial transit, dip C, which takes place at the beginning of Visit 2. Many transit datasets show strong systematics at the beginning of observations --- Spitzer data had a ``burn-in'' phase that produced steep ramps \citep{Knutson2012ApJ}, TESS shows scattered light signals at the beginning of its orbit \citep{hattori}, Kepler showed thermal ``hooks'' after slewing to a new orientation \citep{Jenkins2010ApJL}, and even JWST MIRI shows detector settling ramps \citep{Greene2023Natur}. However, since no other light curves besides STORM 58 show a strong isolated signal\footnote{We note that \citet{kotten2026storms} identified other objects with possible partial transits at the start of visits, but these were all accompanied with dipper-like variations throughout the light curve, in contrast to the quiet light curve of STORM 58 away from the apparent transits.} similar to dip C at the beginning of a visit, the likelihood that this signal has an instrumental origin is low. We also note that the signal is detected in both F162M and F250M bandpasses, which have separate optical paths and detectors. The consistency in the morphology as detected in these two independent systems is strong corroborating evidence for the signal's astrophysical origin. 

\subsection{Detector Crosstalk}

Detector crosstalk can cause signals from one part of a detector to inductively couple in other distant locations across the chip during readout. Crosstalk was a known source of false positive transit signals during the Kepler mission, usually taking place when a signal from an eclipsing binary star coupled into images of unrelated stars, causing apparent transit events at the times of the binary eclipses \citep{Coughlin2014AJ}. In JWST NIRCam images, crosstalk is also known to take place \citep{Rest2015jwst, 2026arXiv260115954J} and is well characterized. In NIRCam, crosstalk takes place between pixels that are read out at almost exactly the same time in the four detector amplifiers. The crosstalk signals have two components: a ``prompt'' component that creates a signal in the pixels read out simultaneously with the source, and a ``delayed'' component that creates a signal in the pixels read out immediately following the prompt component. Therefore, for any given pixel, there are six other pixels (in three distinct locations) across the detector that can possibly contaminate it via crosstalk. 

\begin{figure*}[t!]
\centering
\includegraphics[width=0.49\textwidth]{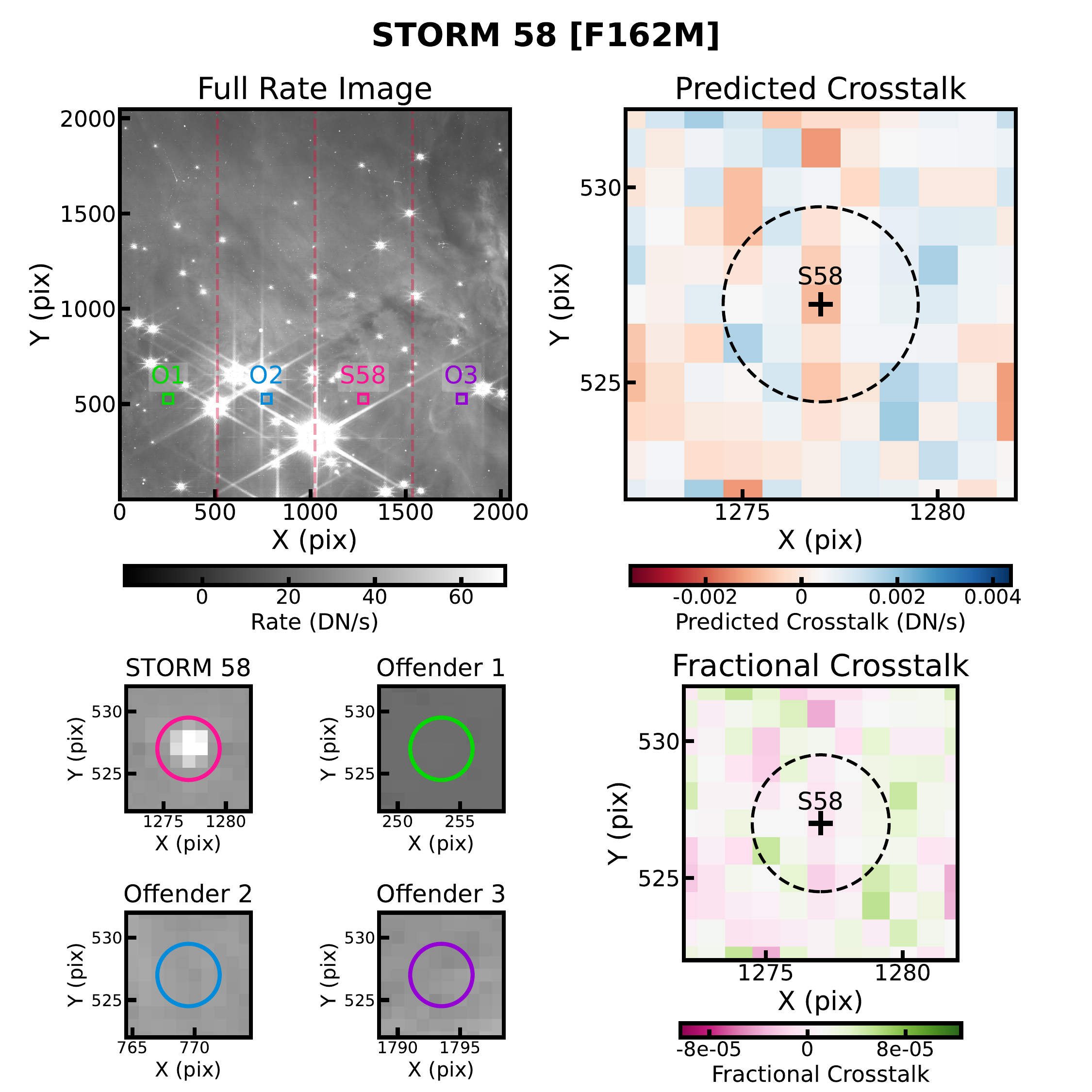}
\includegraphics[width=0.49\textwidth]{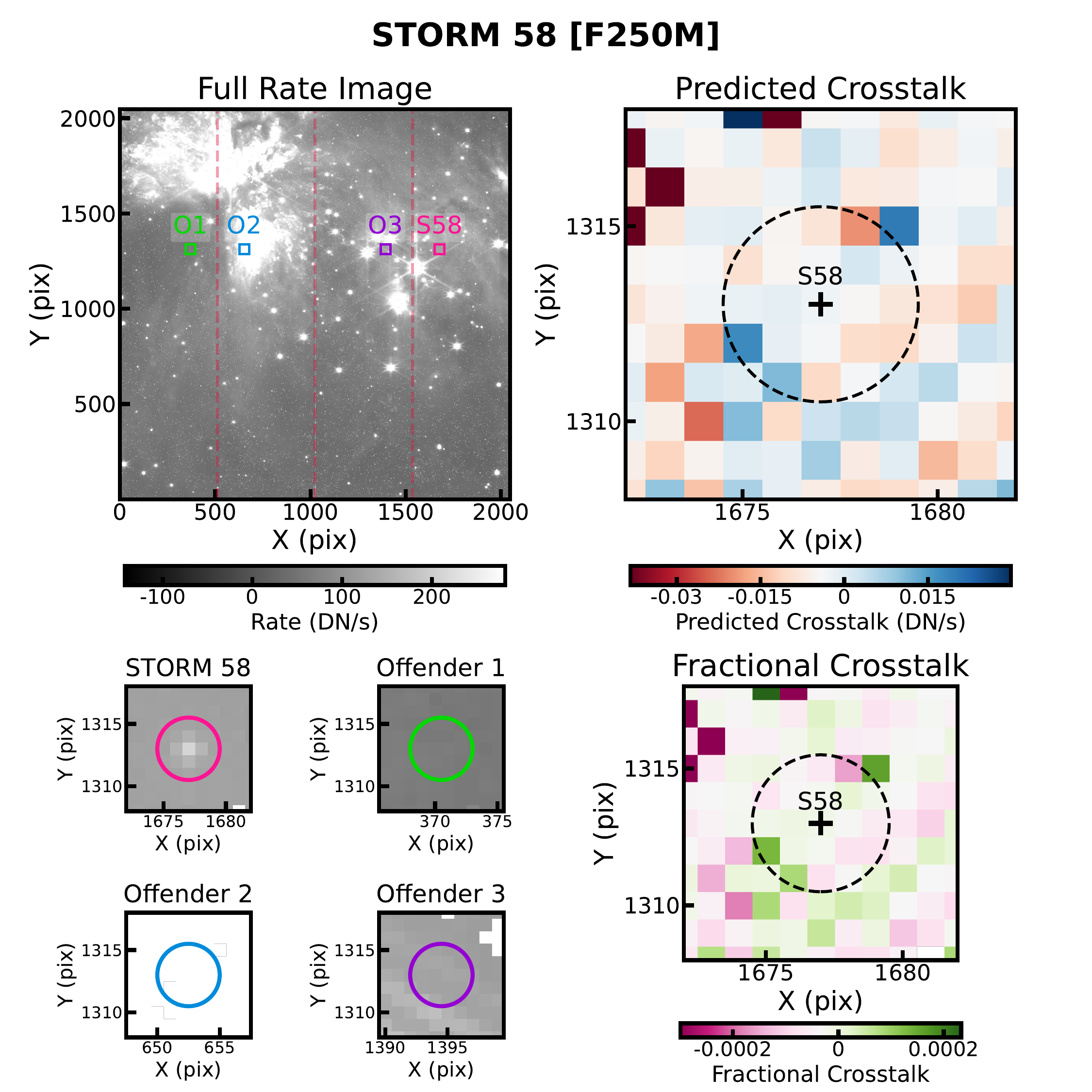}
\caption{Summary of possible crosstalk contaminants for STORM 58. \textit{Left half:} Diagnostics for the F162M band images. \textit{Right half:} Diagnostics for the F250M band images. Within each set of diagnostic plots, we show: \textit{Upper left:} Full image showing the location of STORM 58 (noted S58) as well as the three locations from which crosstalk can originate (O1,O2,O3). The red dashed lines distinguish regions of the detector that are read out by the different amplifiers. \textit{Upper right:} Predicted crosstalk in terms of absolute numbers of electrons at the location surrounding STORM 58. No point sources are visible in the predicted crosstalk image, indicating no obvious contaminants are present. \textit{Bottom right:} Predicted crosstalk in terms of the fraction of the measured flux at the location of STORM 58. The crosstalk is typically less than $10^{-4}$ of the measured flux from the region surrounding STORM 58, so any crosstalk-induced signals would have to be smaller than this amplitude. \textit{Bottom left:} Four panels showing STORM 58 and zoom-ins of the three locations that can contribute crosstalk signals. None of the possible locations from which crosstalk might originate show any point sources. All in all, these diagnostics conclusively rule out crosstalk as an origin for the transit signals of STORM 58.}
\label{xtalk}
\end{figure*}

To test whether the transits of STORM 58 could be caused by image crosstalk, we inspected the NIRCam images to identify sources that could plausibly create the transit signals we observe. \citet{2026arXiv260115954J} used measured crosstalk coefficients and behavior to predict crosstalk across the detector; we used a modified version of their method to determine the locations on the detector that might contribute crosstalk signals to any individual source. We show image cutouts of the detector locations from which any crosstalk signals must emerge in Figure \ref{xtalk}. In the F162M images, no sources appeared at any of the three locations that might crosstalk to the position of STORM 58. In the F250M images, two of the three locations showed no sources or significant emission, while the third showed no point sources, but significant nebular emission (which cannot produce short-timescale coherent changes in brightness like a point source). 
We note also that the presence of the signals in both the F162M and F250M detectors conclusively rules out crosstalk as a possible explanation, as the crosstalk would have to originate from different RA/Dec coordinates in the two bands.

\subsection{Contamination from a resolved source} \label{transitresponse}

Many false positive scenarios involving contamination from other sources (scattered background light, blended light from nearby sources, etc) can be identified by localizing the source of the signal and showing that it is not co-spatial with the target star \citep{Bryson2013PASP}. We therefore measure the position from which the transit signals originate using the method described by \citet{Gaibor2026arXiv}; this method is similar to the ``correlation images'' described by \citet{Bryson2013PASP}. 

We started by performing a Levenberg-Marquardt non-linear least squares fit using \texttt{mpfit} \citep{mpfit} to the four apparent transits in the STORM 58 light curve. We modeled each transit with a \citet{Mandel2002ApJL} curve, forcing the shape of the two shallowest events (A and D) to be the same (see Section \ref{dipadconsistency}). We then extracted a 10$\times$10 pixel cutout of the NIRCam images surrounding STORM 58, and we fitted the time series of each pixel flux with a linear model comprised of a basis spline (with breakpoints every 0.25 days), several diagnostic vectors used in our systematics corrections (background flux, X and Y centroids, X and Y PSF widths, and rotational cross terms), and the best-fit transit models from the full light curve. Each individual transit was separated into different vectors.   We performed a linear least squares optimization for each pixel via matrix inversion, iteratively excluding 3$\sigma$ outliers from the fit. Once the fits were performed, we extracted ``maps'' of the response of each transit signal by taking the best-fit linear coefficients for the transit signal at each pixel location. 

\begin{figure*}[t!]
\centering
\includegraphics[width=0.99\textwidth]{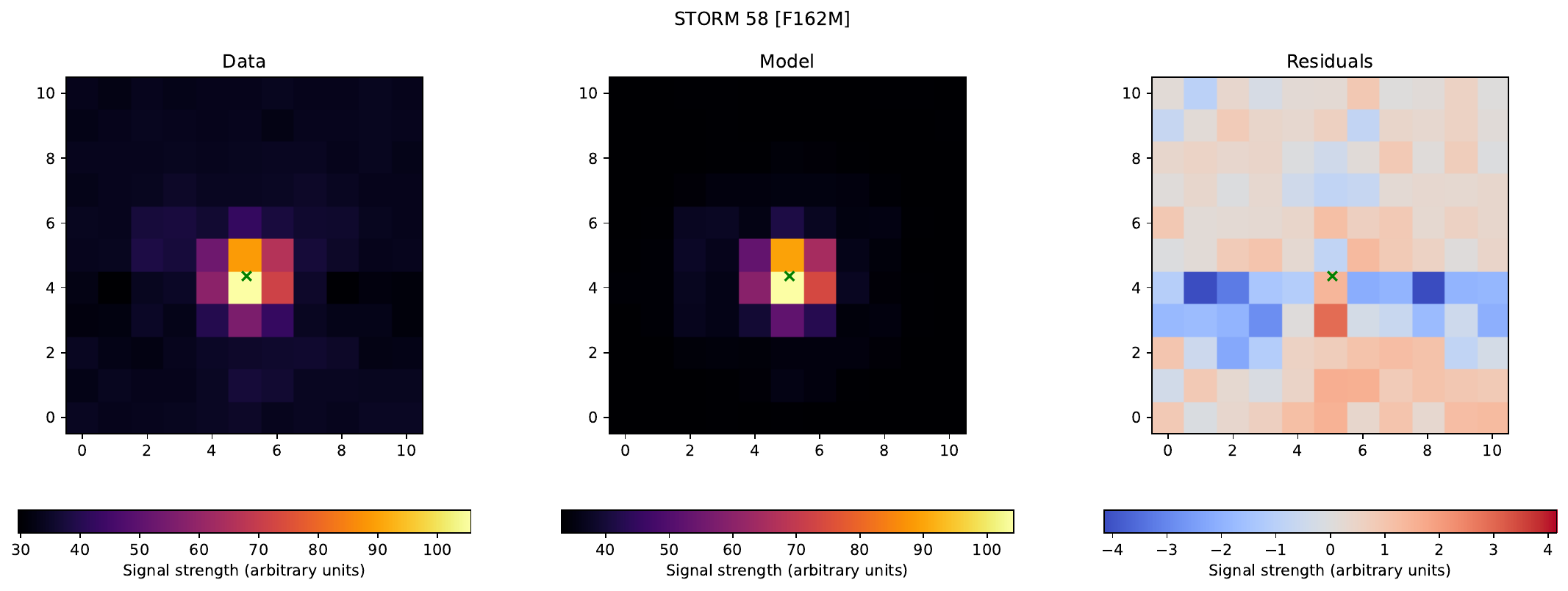}
\includegraphics[width=0.99\textwidth]{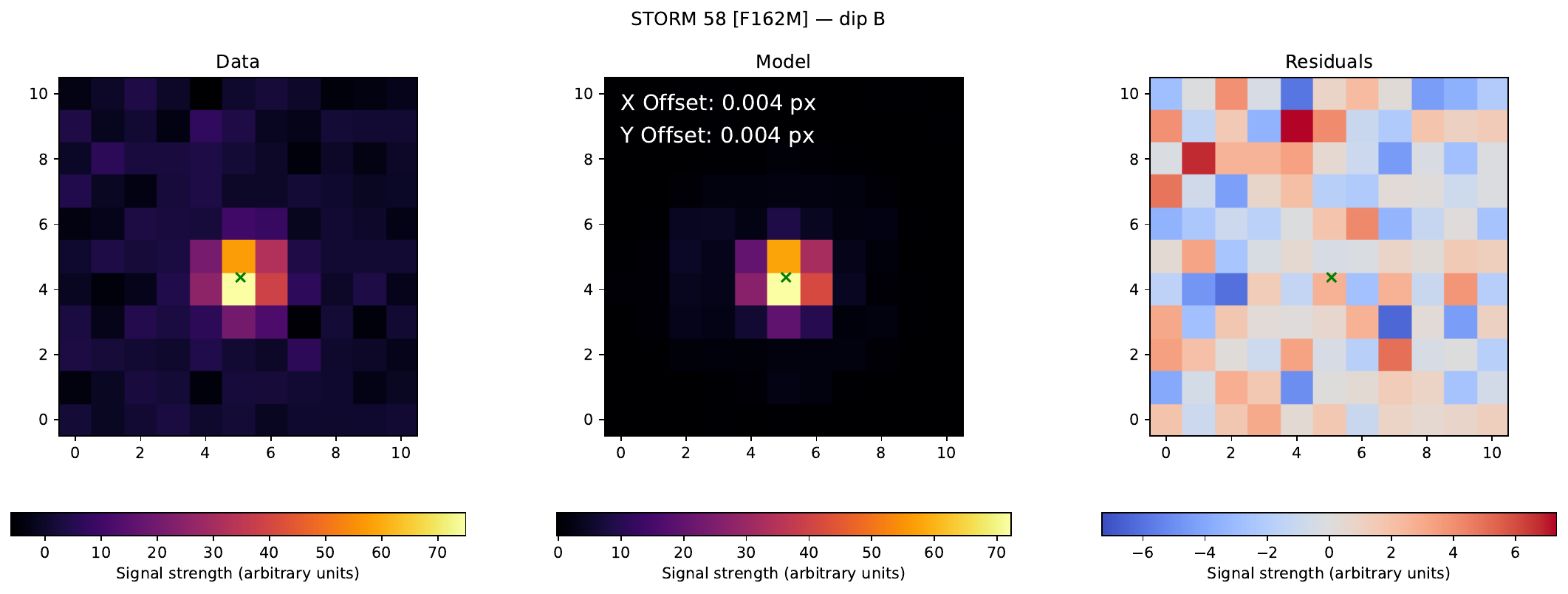}
\caption{Example of transit response map analysis. \textit{Top row:} The \textit{left} panel shows the median-combined image of STORM 58 in F162M band, the \textit{middle} panel shows the best-fit PSF model to that image, and the \textit{right} panel shows the residuals to that best fit. \textit{Bottom row:} Same as the top row, except that the \textit{left} panel shows the transit response map for dip B, and the \textit{middle} and \textit{right} panels show the best-fit model and residuals to that transit response map. The best fit centroid position of the transit response in this case is only 0.004 pixels away both horizontally and vertically from the position of STORM 58. This corresponds to a shift of only $1.7\times 10^{-4}$ arcseconds (170 microarcseconds), indicating extreme confidence the transits originate from STORM 58. }
\label{exampleresponseimage}
\end{figure*}

We show an example map, compared to the actual image of the star, in Figure \ref{exampleresponseimage}. The maps for each of the four events all showed point-source-like response maps, as expected for astrophysical signals originating from STORM 58, and contrary to expectations for signals originating from scattered background light or other sources. We measured the position from which the transits originate by fitting the maps with realistic JWST PSF models generated by the \texttt{STPSF} package \citep{Perrin_STPSF, PSF2012, PSF2014} using Levenberg-Marquardt nonlinear least squares \citep{mpfit}. We also fitted a median-combined image of STORM 58 to precisely measure its position. Comparing the two, we found that the best-fit position of the transits all were found within 2.5\% of a pixel of STORM 58 itself for the F162M images. Given the plate scale of NIRCam (0.031$^{\prime\prime}$/pixel), this corresponds to an angular separation of about 1 milliarcsecond and a projected physical separation of about 0.4 AU at the distance of the ONC. We repeated the test in the F250M images and likewise found excellent agreement between the positions, although with slightly poorer precision due to the larger plate scale and diffraction limit at longer wavelengths, as well as the lower SNR. All of these tests suggest strongly that the transits originate from STORM 58.

\section{Investigation of individual transits} \label{individualtransits}

Given that instrumental artifacts do not seem to explain the signals seen in the STORM 58 light curve, we investigated their properties, assuming they are indeed astrophysical, modeling them as if they are transits of the planet. 

\subsection{Consistency of dips A and D} \label{dipadconsistency}

We started by investigating the two shallowest transits that are present in the light curve of STORM 58: dips A and D (as labeled in Figure \ref{overview}). We focused on analyzing the light curve from the F162M filter, given its significantly lower scatter (0.85\% point to point scatter for F162M compared to 1.30\% for F250M). We extracted small segments of the light curve surrounding each transit (approximately 6 hours long). Since dip A is located close to the much deeper dip B, we subtracted the best-fit transit model for dip B from our quick optimization described in Section \ref{transitresponse}. 

We measured the shapes of each of those transits by fitting them individually with the analytic quadratic-law limb-darkened transit model curves as described by \citet{Mandel2002ApJL} and as implemented by \citet{Kreidberg2015PASP} in the \texttt{BATMAN} package. While \texttt{BATMAN} usually parameterizes transits using orbital parameters like inclination ($i$) and the ratio of semimajor axis to host radius ($a/R$), these parameters are degenerate with orbital period and are therefore difficult to constrain for individual transits. We therefore chose to fit directly for the total transit duration from first to fourth contact $t_{14}$ and the impact parameter $b$, as previously done for analysis of single transit events \citep[e.g.][]{Vanderburg2016ApJL}.

We constructed a likelihood function to compare the observed light curve, $f$, to the transit model, $m$. We start by calculating the transit model, given the input parameters. We then subtract the model from the light curve, and fit a basis spline, $s$, with break points spaced every 0.3 days to the residuals. We calculate the natural log likelihood, $\ln{\mathcal{L}}$ using:

\begin{equation} \label{likelihood}
    \ln{\mathcal{L}} = -\sum_i \left[ \frac{(f_i - m_i - s_i)^2}{2\sigma_j^2} + \ln{\sigma_j} \right ]
\end{equation}

\begin{figure}[t!]
\centering
\includegraphics[width=0.46\textwidth]{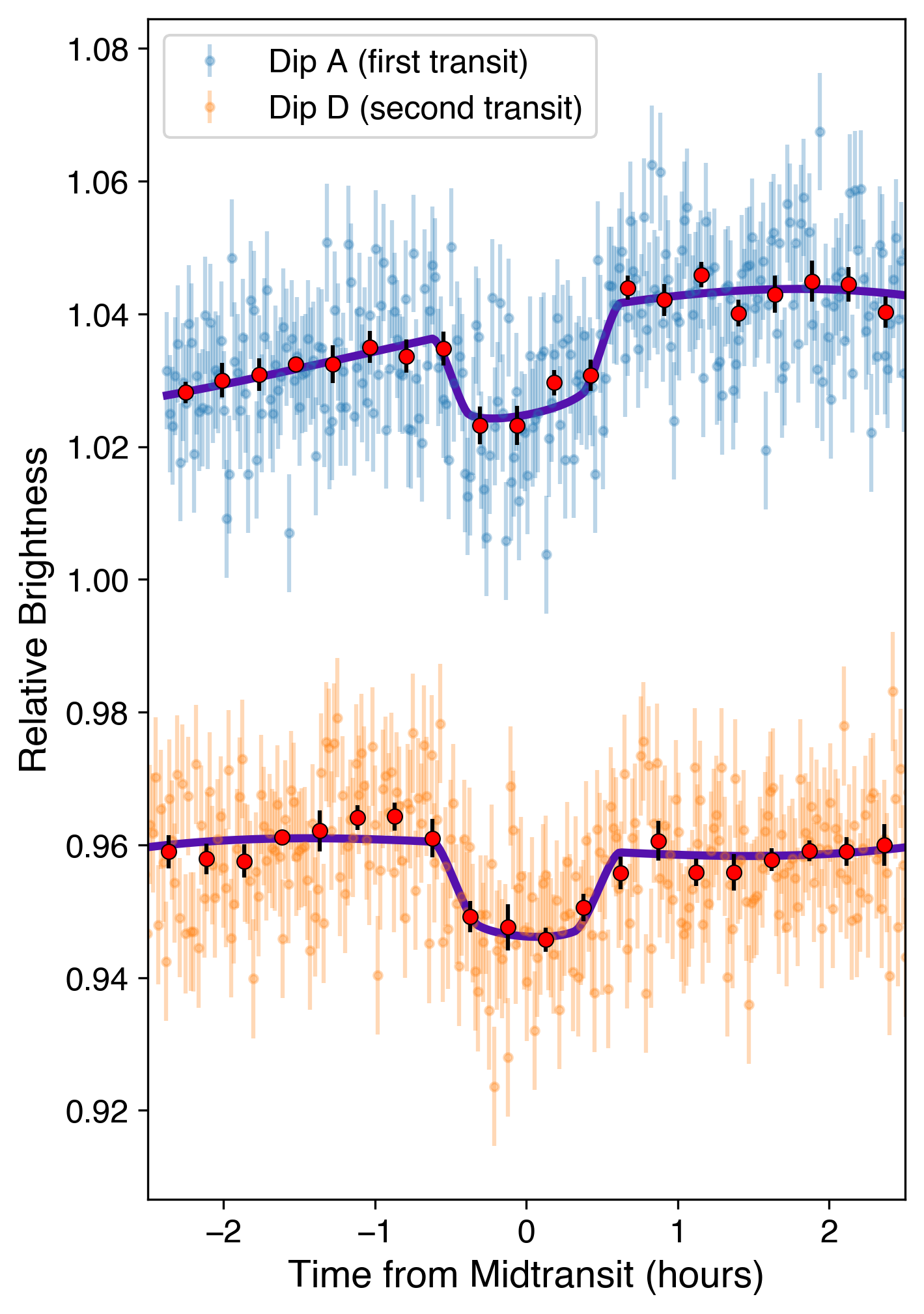}
\caption{F162M Light curves of STORM 58 centered on the midtransit times of dips A (\textit{top}, offset by 3\% upwards) and D (\textit{bottom}, offset by 3\% downwards). The best-fit models from each transit are shown as purple curves, and averages in 15 minute bins are shown as red points. The two transits appear nearly identical in depth and duration by eye, and their transit parameters are all consistent at the $<1\sigma$ level, indicating that these events could be repeated transits from the same object.}
\label{dipshapecomparision}
\end{figure}

\begin{figure*}[t!]
\centering
\includegraphics[width=0.96\textwidth]{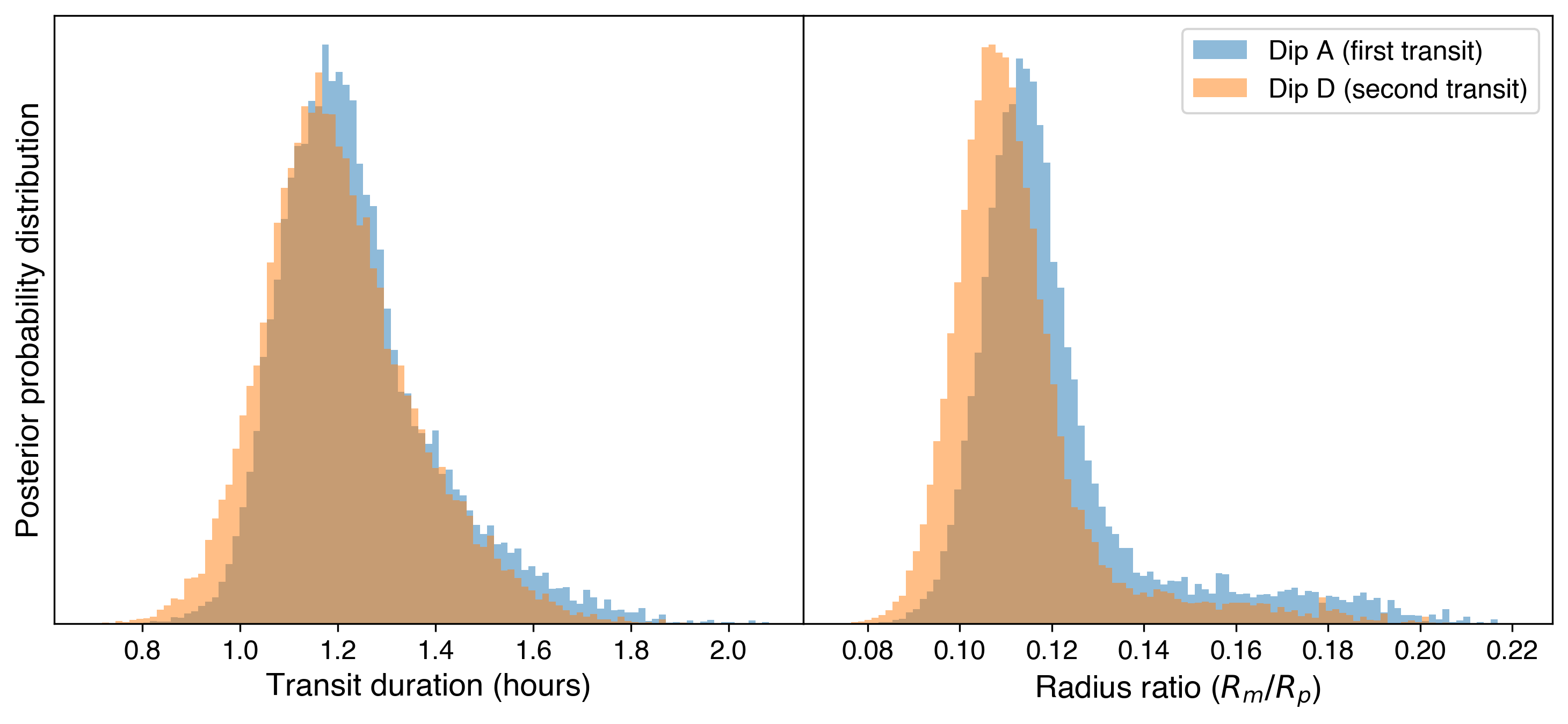}
\caption{Posterior probability distributions of the transit duration (\textit{left}) and companion/host radius ratio $R_m/R_p$ (\textit{right}) for dips A and D using only the F162M light curves. The probability distributions are nearly identical, suggesting that the two transits could have been caused by the same object transiting multiple times during our observations.}
\label{shapeposteriorcomparision}
\end{figure*}

\noindent where $\sigma_j = \sqrt{\sigma_{p2p}^2 + j^2}$ is the uncertainty in each light curve point (calculated using Equation \ref{p2pscatter}), inflated by adding some additional scatter (often called ``jitter''), $j$, in quadrature. The subscript $i$ refers to each individual point in the light curve. 

We explored parameter space using Markov Chain Monte Carlo (MCMC) using the Differential Evolution sampling strategy described by \cite{braak2006markov}, and implemented in the \texttt{edmcmc} package \citep{Vanderburg2021zndo}. For these fits, since we only cared about comparing transit parameters, we fixed the planet's linear and quadratic limb darkening coefficients to be $u_1= 0.185$ and $u_2 = 0.293$. These values come from theoretical limb darkening calculations for the F162M band using the PHOENIX ACES models \citep{Husser2013A&A} and the \texttt{exoctk} package \citep{Bourque2021zndo}, linearly extrapolated to the temperature of STORM 58, which is about 50 K cooler than the lower end of those model grids. We were left, therefore, with 5 free parameters per fit: transit time, duration, impact parameter, the natural logarithm of the companion/host radius ratio $\ln{R_m/R_p}$, and excess scatter $j$. We restricted the transit duration and excess scatter to be non-negative, and we (somewhat artificially) limited the impact parameter to be in the range $0\le b \le 1$ to speed convergence. All other parameters had uninformative uniform priors. For each transit, we evolved 100 walkers for 5000 links, discarding the first 2000 links as burn-in. We assessed convergence by calculating the Gelman-Rubin statistic \citep{gelmanrubin} for each chain and found that they were all below 1.03.

The results of our fits are shown in Figure \ref{dipshapecomparision}, which compares the best-fit model and light curves for each transit. Visually, the two transits appear nearly identical. The posterior probability distributions for parameters are likewise highly similar between the two transits. Figure \ref{shapeposteriorcomparision} shows the posterior probability distributions for the transit duration and companion/host radius ratio $R_m/R_p$ for the two transits. The shapes of the transits are highly consistent, suggesting that they could very plausibly be repeated transits from the same object.

\subsection{Transit depth ratio between F162M and F250M} \label{depthratiosection}

We next measured the ratio between the transit depths for the various transits in the STORM 58 light curve between the two bandpasses observed by JWST. Transits can exhibit different depths in different bandpasses for a variety of reasons, including transmission signals \citep[e.g.][]{Thao2023AJ} or dilution from blended stars with different colors \citep{Ciardi2015ApJ}, disks \citep[e.g.][]{Xu2019AJ}, or even thermal light from the planet itself \citep[e.g.][]{2010MNRAS.407.2589K,Kappelmeier2024ApJ}. Measuring the depth ratio in two different bands for the observed transits is a powerful diagnostic for understanding the properties of a system. 

We measured the transit depth ratio between F162M and F250M using MCMC fits similar to those described in Section \ref{dipadconsistency}. We combined dips A and D together to measure their depth in F250M both because their very similar properties indicate they are likely caused by the same orbiting object, and also because they are only marginally detected in F250M, so combining the two transits improves the signal-to-noise of the measurement. We included a free parameter to model the orbital period of the object causing dips A and D, which we required be non-negative. We fitted dips B and C individually. The model calculation for the F162M band was performed exactly as described in Section \ref{dipadconsistency}. We then calculated a second transit model for the F250M. We used identical parameters to the F162M band except for limb darkening, for which we used $u_1=0.152$ and $u_2=0.320$, estimated as described in Section \ref{dipadconsistency}. 
After calculating the F250M model, $m_{250}$, we manipulated it to scale the transit depths to calculate $m_{250,scaled}$, following: 

\begin{equation}
    m_{250,scaled} = \mathcal{R}_{\rm dil}(m_{250} - 1) + 1
\end{equation}

\noindent where $\mathcal{R}_{\rm dil}$ is the factor by which the F250M transit is either deeper or shallower than F162M. We then calculated the likelihood similarly to Section \ref{dipadconsistency}, but including both bands, with separate spline fits and jitter parameters for each band. For dips A/C/D, we used splines with breakpoints spaced every 0.3 days, but for dip B, we used a more aggressive spline with breakpoints spaced every 0.07 days in order to model a bump in the light curve immediately before the transit. Using this more flexible spline did not significantly affect the best-fit parameters, but did increase the uncertainties to account for the uncertainty in the out-of-transit level. Because dips B and C appear v-shaped and could be grazing, we relaxed the requirement that the impact parameter be less than 1, and instead only required that the companions transit with $0<b<1 + R_m/R_p$. We also required that the companions be smaller than the host, or $R_m/R_p<1$. Like before, we restricted the transit duration and excess scatter to be non-negative, and all other parameters had uninformative (ranging from $-\infty$ to $\infty$)  uniform priors. We again explored parameter space using differential evolution MCMC.  For each fit, we evolved 100 walkers for 10000 steps, discarding the first 2000 as burn-in. The Gelman-Rubin statistics were below 1.1 for each parameter, indicating good convergence.

\begin{figure}[t!]
\centering
\includegraphics[width=0.48\textwidth]{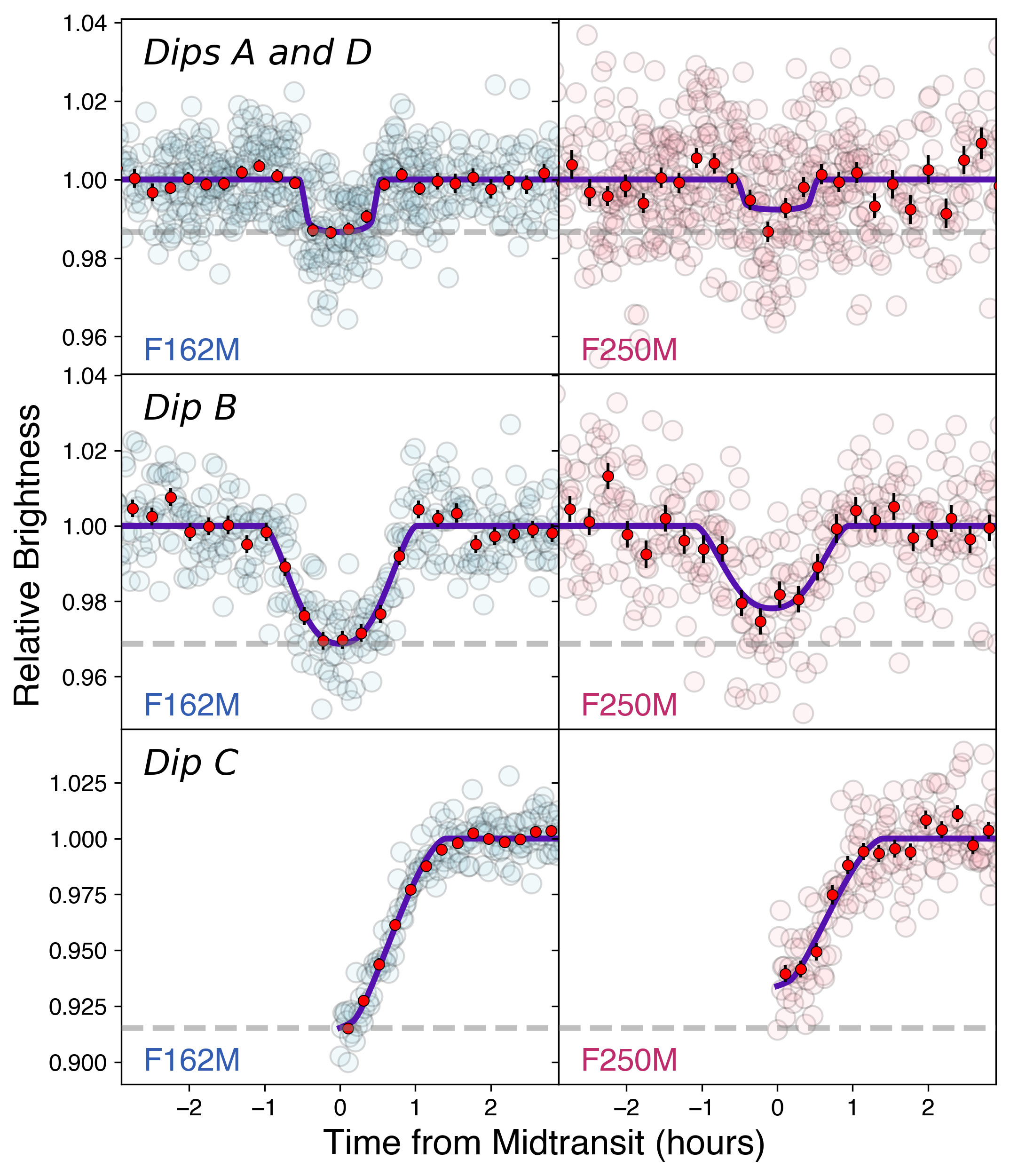}
\caption{Best fit light curves in F162M (\textit{left column}) and F250M (\textit{right column}) for dips A and D (\textit{top row}), B (\textit{middle row}) and C (\textit{bottom row}). The individual exposures are shown in transparent light blue (F162M) and pink (F250M), binned points (averaged over $\sim15$ minutes) are shown in red, and the best-fit models are shown as a solid purple curve. We include a gray horizontal line at the minimum value of the model curve in F162M to highlight the shallower transits in F250M for all three rows.}
\label{dilutionlightcurves}
\end{figure}

\begin{figure*}[t!]
\centering
\includegraphics[width=0.8\textwidth]{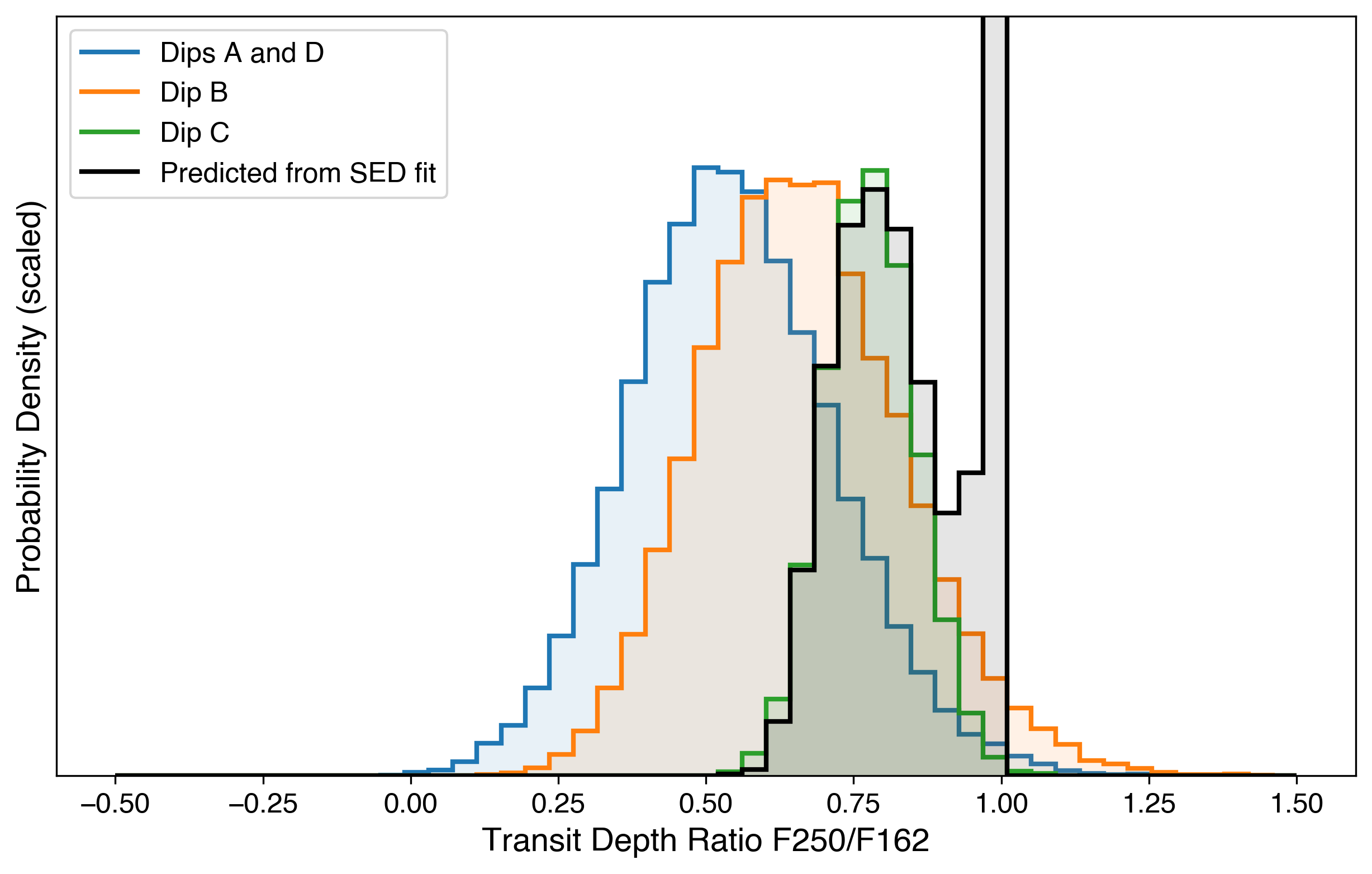}
\caption{Posterior probability distributions of the ratio between the transit depths in F250M and F162M for each of the dips. We measure the ratio for dips A and D together because they are detected at low SNR ($\approx 3 \sigma$) in F250M. We also show the posterior probability on the F250M/F162M depth ratio that would be expected based on the best-fit dusty disk model from SED modeling performed by \citet{Limbach2026Orion}. The predicted F250M/F162M depth ratio from the SED fits is consistent with the ratio we observe, suggesting a possible explanation for the chromaticity. }
\label{dilutionposteriors}
\end{figure*}

Our best-fit models compared to the light curves are shown in Figure \ref{dilutionlightcurves}, and the posterior probability distributions on the F250M/F162M depth ratio are shown in Figure \ref{dilutionposteriors}. We found that for each of the three transits (or sets of transits) we analyzed, the depth was significantly shallower in the F250M band than in the F162M band. The ratios between the transit depths (F250M/F162M) were $0.54\pm0.17$ for dips A and D, $0.70\pm 0.18$ for dip B, and $0.78\pm 0.08$ for dip C, ruling out equal depths in the two bands with $99.2\%$, $94.1\%$, and $99.7\%$ confidence, respectively. The measured depth ratios are all roughly consistent at the $<1.3\sigma$ level. A weighted average of the three results gives an overall depth ratio of $0.73\pm0.06$. We calculated $\chi^2 = 2.14$ for these three measurements compared to the weighted average, which shows no evidence that the three measurements differ significantly from the weighted average ($p=0.34$). 

We explore possible causes for the shallower transit depths in F250M in Section \ref{interpretation}, but one possible way to explain the shallower transits in F250M would be excess infrared emission in the system, perhaps from a warm dusty disk like those commonly found around young stars and planets. \citet{Limbach2026Orion} and \citet{Ashtari2026Exomoon} modeled the spectral energy distribution (SED) of STORM 58 (and other objects) assuming a dusty disk was present. The fit for STORM 58 favored a disk at the $4.7\sigma$ level, but the predicted flux contamination at 2.5 \micron\ was uncertain and multi-modal. One mode predicted negligible flux contribution from a dusty disk at 2.5 \micron, and the other mode predicted a disk that would produce 20\%-30\% shallower transits in F250M than in F162M. The flux contribution from the latter mode is highly consistent with the transit depth ratios we measured (see Figure \ref{dilutionposteriors}). If such a disk is present, it could explain the transit depth chromaticity we observe.

\section{System Interpretation} \label{interpretation}

At face value, the fact that we have detected likely transits of a young, self-luminous planet would suggest the presence of orbiting exomoon companions. However, such an extraordinary claim must be backed up by extraordinary evidence \citep{sagan1979broca}, so in this section, we consider a comprehensive set of other scenarios that could plausibly explain the transits of STORM 58. Any successful theory to explain the light curve of STORM 58 must explain several findings: 

\begin{enumerate}
    \item We observe four statistically significant transits, with three different depths/durations/shapes. 
    \item The transits are about $\approx 30$\% shallower at 2.5 \micron\ wavelengths than at 1.62 \micron\ wavelengths. 
    \item The transits originate from within about $\sim 1$ milliarcsecond of STORM 58. 
    \item There is no indication that the transit signals are caused by instrumental systematics or contamination from elsewhere on the detector. 
    \item STORM 58 is a highly probable ( $p\gtrsim0.999$) member of the Orion Nebula Cluster \citep{Franson2026Orion} based on its position near the Trapezium and measured proper motion, and an SED fit requiring low extinction. 
\end{enumerate}

Here, we consider each possible scenario in turn and assess whether it can explain each of these findings. 

\subsection{Possible misclassification of the host STORM 58 } \label{misclassification}

The first scenario we consider is that our characterization of STORM 58 as a young self-luminous planetary-mass member of the ONC is incorrect. Indeed, the exomoon interpretation of the transits of STORM 58 is entirely dependent on whether the host is actually a planet. This classification, in turn, mainly depends on whether STORM 58 is in fact a member of the ONC and therefore young, or whether it is a much older field interloper. If the host is actually a field star, then the transits could potentially be explained by more traditional exoplanet false positive scenarios (like in Section \ref{traditionalfpsceniarios}) or even by a system of multiple transiting exoplanets orbiting the star. 

However, evidence for STORM 58's membership in the ONC, and therefore its classification as a young planetary-mass object, is strong. \citet{Franson2026Orion} explore the case for ONC membership in detail through multiple lines of evidence, which we summarize here. Most importantly, \citet{Franson2026Orion} combine archival ground-based imaging with JWST observations to measure the proper motion of STORM 58 to be \bedit{1.6 $\pm$ 0.4 mas\,yr$^{-1}$ in right ascension and 1.9 $\pm$ 0.3 mas\,yr$^{-1}$ in declination}. This is consistent within about 1.6$\sigma$ of their measurement of the mean proper motion and dispersions of nearby sources \bedit{(1.8$\pm$1.10, -0.3$\pm 1.39$ mas\,yr$^{-1}$} in right ascension, declination respectively) as well as with estimates from Gaia ($1.577\pm0.83$, $0.464\pm1.12$ mas\,yr$^{-1}$ in right ascension, declination respectively, using means from \citealt{MaizApellaniz2022A&A} and dispersions from \citealt{Kim2019AJ}). Importantly STORM 58's proper motions are much smaller than the typical foreground contaminant. Combined with the fact that STORM 58 is located in the densest region of the ONC, and that the SED fits strongly rule out extincted background sources, \citet{Franson2026Orion} estimate a membership probability based on the proper motion and position of $p\gtrsim 0.999$, making the classification of STORM 58 as a cluster member, and therefore a young self-luminous planet, highly secure. 

That all being said, we do not yet have a spectrum of STORM 58, which would provide the gold-standard confirmation of the host's classification. Detecting spectroscopic indicators of youth and low gravity will eventually retire any slight remaining risk of misclassification. 

\subsection{Intrinsic Host Variability}\label{rotationalspotvariability}

We next consider the possibility that the apparent transits are due to spots on the surface of STORM 58 rotating in and out of view. Like other young objects, STORM 58 shows apparent variability consistent with a rotation period of $\geq$20-30\,hr \citep{Ashtari2026Exomoon, Allie}, but it is very difficult for rotation signals to cause apparent transit signals. The fundamental challenge is that unlike the sharp, short-duration signals we observe, rotating surface features normally produce broad, smooth modulations in the light curve because the observed brightness is integrated over the visible hemisphere of the host \citep{1906ApJ....24....1R,Zhan2019ApJ}. For example, a small dark spot on the equator of the host (and viewed equator-on) produces a dip with a full width at half maximum of $P_{\rm rot}/3$ \citep{2012MNRAS.419.3147A}, neglecting limb darkening, giving a 6.7--10~hr dip for rotation periods of 20--30~hr. This is substantially longer than even the fitted total $T_{14}$ durations of all the observed events. Limb darkening also tends to smooth out features, making it very hard to reproduce the sharp transitions into and out of transit that we observe. 

Special geometries involving spots near the poles can produce shorter-duration and sharper features \citep{Yu2015ApJ}, but do not explain the observed event timing for a stable rotating pattern in the atmosphere of the host. Specifically, if the nearly identical Events~A and D are repeats of the same surface feature, the co-rotating feature responsible for Event~B should also reappear directly after D, matching its separation from A. No such event is observed. A surface variability explanation would thus require selective spot evolution or extreme differential rotation that removes or significantly shifts (within one rotation) the B feature while preserving the similar depths, durations, and shapes of A and D. Or it would require us to invoke different structures for A and D that coincidentally produce nearly identical events. We therefore do not consider rotational surface variability a plausible explanation for the observed events.

\subsection{Common Astrophysical Transit False Positive Scenarios}\label{traditionalfpsceniarios}

We next consider ``traditional'' astrophysical false positive scenarios to explain the apparent transits of STORM 58. The exoplanet community has dedicated considerable thought and energy to the problem of identifying and quantifying the probability that other astrophysical scenarios can mimic planetary transits \citep{Torres2004ApJ, Torres2005ApJ, Torres2011ApJ, Morton2011ApJ, Morton2012ApJ, Morton2016ApJ, Giacalone2021AJ}. The most commonly considered false positive scenarios include: 

\begin{enumerate}

    \item \textit{At least one of the objects transiting STORM 58 is itself a star or brown dwarf:} Because the transit method only measures the radius ratio of the companion (and not its mass), it is possible to confuse giant planets and low-mass stars or brown dwarfs, because those classes of objects all have similar radii (about the size of Jupiter). This is a common false positive scenario for giant exoplanets \citep{Shporer2017ApJL}, and because the companions to STORM 58 could be the size of Jupiter or larger (see Figure \ref{moonradiusposteriors}), it is worth considering here. However, this scenario is inconsistent with the measured photometry of STORM 58 and its very likely cluster membership (\citealt{Franson2026Orion}; see also Section \ref{misclassification}). Nothing in the system can be more massive than the host, which we infer has mass of 8.5 \mj, because otherwise it would outshine the host planet. We confidently rule that scenario out with our SED fits. The luminosity that we infer is much lower than a star at the age and distance of the ONC. High levels of extinction cannot hide the flux of a star in the system either; extinction is constrained to be low thanks to the broad wavelength range of our SED fits. And finally, even if the flux of a star or brown dwarf was somehow consistent with the SED of STORM 58 that could only explain two of the different transit shapes that we observe (through a primary and secondary eclipse). Explaining the third unique transit would require an independent explanation.

    \item \textit{The signals originate from a physically unassociated blended object near STORM 58:} We find that the transit signals must originate from within a few milliarcseconds of the location of STORM 58 (see Section \ref{transitresponse}). \citet{Limbach2026Orion} estimated the density of unassociated sources in a region near the ONC, finding 27 sources within a $163^{\prime\prime} \times 163^{\prime\prime}$ region bright enough to cause the transits we see (within roughly 3 magnitudes of STORM 58). We estimate that the probability that any unassociated object happens to be within 3 milliarcseconds (chosen conservatively) of STORM 58 is $5\times10^{-9}$. Since we only observed about 300 stars, the probability that any of the objects would have such a close unassociated companion is about $1.5\times10^{-6}$. Based on the Kepler sample, which detected 2878 eclipsing binary stars out of $\sim 200000$ targets \citep{Kirk2016AJ}, only about 1 in 75 stars are eclipsing binaries, bringing the probability that any object in our sample would be indistinguishably blended with an eclipsing binary to roughly $\sim2\times10^{-8}$. And of course, because there are three different distinct transit depths/shapes in the light curve, at least two eclipsing binaries would be required to be found within a few milliarcseconds of STORM 58. All told, explaining STORM 58's light curve with a blended background eclipsing binary would require an extraordinarily unlikely series of coincidences. 
    
    \item \textit{The signals originate from a physically associated blended object near STORM 58:} Exoplanets orbiting stars can be mimicked if a much fainter star that is physically associated with the presumed transit host happens to itself be an eclipsing binary star. This scenario is not a concern for STORM 58. Because STORM 58 is itself planetary mass (as discussed by \citealt{Franson2026Orion} and summarized in Section \ref{misclassification}), any fainter host in the system would have an even lower mass and therefore would also lie in the planetary regime. Any companions orbiting a fainter planetary companion would also be exomoons. And once again, even if the host were not a cluster member, the fact that the light curve shows transits with three distinct durations/depths means that multiple eclipsing binary stars would be required to explain the observations, dramatically reducing the likelihood of that explanation. 
\end{enumerate}

In general, the confident detection of events with \textit{three} distinct shapes and depths makes it very challenging to explain them with any traditional exoplanet false positive scenario. This is not a novel observation -- it has long been understood that multi-planet systems are much less likely to be false positives than single planet systems in data from Kepler and TESS \citep{Latham2011ApJL, Lissauer2012ApJ, Lissauer2014ApJ, Rowe2014ApJ, Guerrero2021ApJS}.  JWST's high spatial resolution (a factor of 100-500 times sharper than Kepler and TESS) makes the probability of multi-transiting systems showing false positives dramatically lower than even these two missions.

\subsection{Transiting dust clumps}

Perhaps the most plausible false positive scenario that could explain the STORM 58 light curve is that the transits are not caused by solid bodies like exomoons, but instead are due to transits of loosely bound clumps of dust or debris from a circumplanetary disk. STORM 58 is very young ($\sim 1$ Myr based on its location within the ONC), and numerous similarly young objects have shown transits of clumps of circumstellar material \citep[e.g.][]{vanEyken2012ApJ, Cody2014, David2017ApJ, Zhan2019ApJ, Capistrant2022ApJS, Bouma2024AJ}. Some of these objects are classified as ``complex rotators'', which show multiple sharp, but not necessarily transit-like, light curve features that repeat on the timescale of the star's rotation period \citep{Stauffer2018AJ, Zhan2019ApJ, Gunther2022AJ, Bouma2024AJ, Bouma2025ApJL}, while others are classified as quasi-periodic dipper stars, which show deep irregularly-shaped transits \citet{Cody2014, Ansdell2016ApJ, Rodriguez2017ApJ, Hedges2018MNRAS, Bredall2020MNRAS, Capistrant2022ApJS}. However, a handful of these objects show transits with morphologies that are hard to distinguish from transits of solid bodies like planets and moons \citep{vanEyken2012ApJ, David2017ApJ}. The most (in)famous of these objects is PTFO 8-8695 \citep{vanEyken2012ApJ}, which has been the subject of considerable debate in the literature over whether it is a transiting exoplanet \citep{Ciardi2015bApJ, Tanimoto2020PASJ} or not \citep{Yu2015ApJ, Howarth2016MNRAS, Bouma2020AJ}. While there is still a lack of consensus in the literature, what is certain is that if PTFO 8-8695 hosts a planet, it is necessary to invoke extreme orbital evolution to explain massive timing variations, disappearing and reappearing transits, and variable transit shapes.  

\begin{figure}[h!]
\centering
\includegraphics[width=0.49\textwidth]{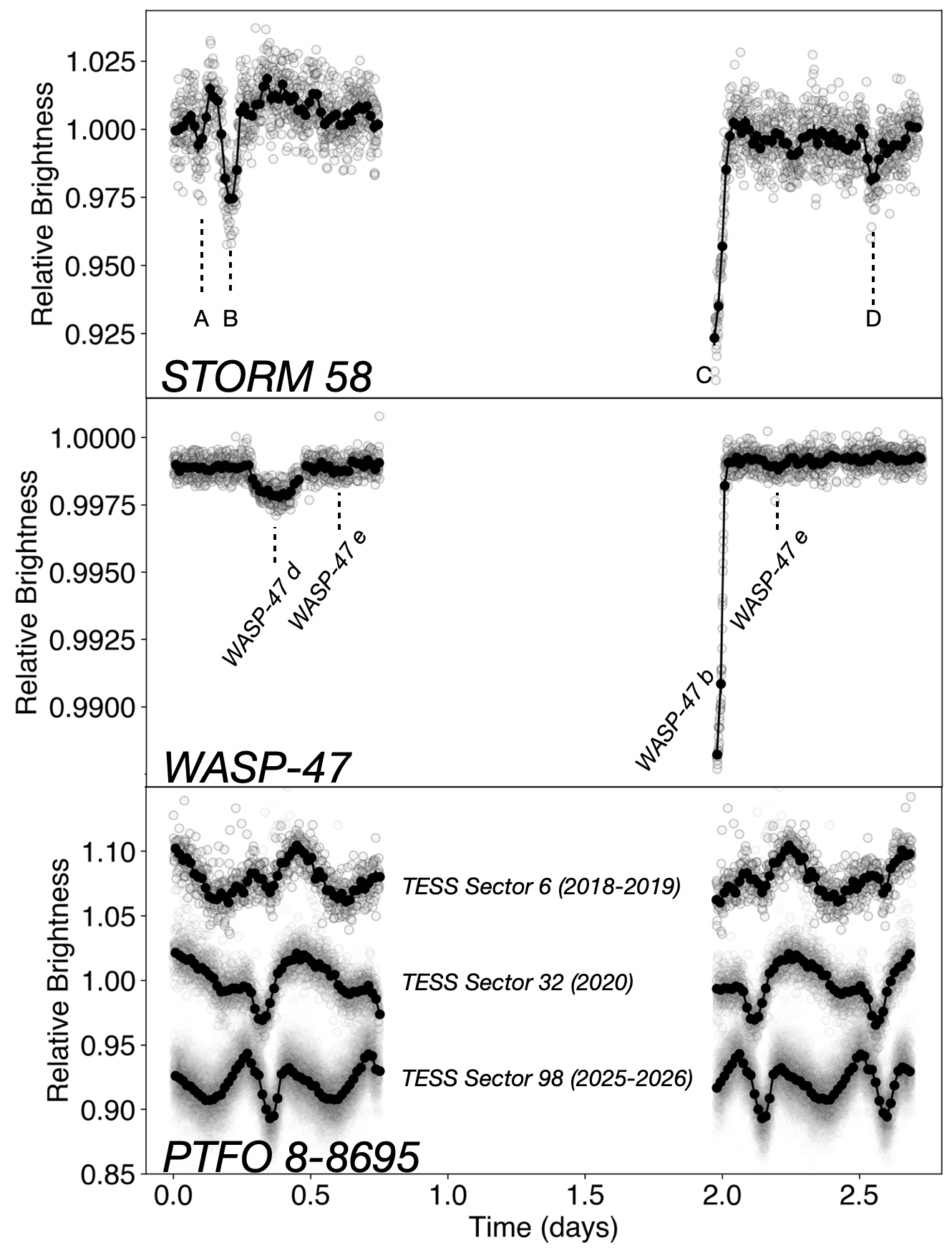}
\caption{\bedit{Un-folded light curve of STORM 58 compared to planetary transits as well as transiting dust clumps. \textit{Top panel:} F162M light curve of STORM 58, as shown elsewhere in the paper. \textit{Middle panel:} K2 light curve of the multi-planet hot Jupiter system WASP-47 \citep{Becker2015ApJL}. We show a segment of the light curve with the same duration and spacing of the JWST STORM 58 observations for comparison. We intentionally chose to show a portion of the K2 light curve that happens to mimic the rough location of transits in STORM 58 to facilitate comparison. \textit{Bottom panel:} TESS light curves of PTFO 8-8695 from three different sectors of observation taken between 2019 and 2026. We reduced the light curves following \citet{Vanderburg2019ApJL} and process them following \citet{Bouma2020AJ} to isolate the transit periodicity. Because the signal-to-noise ratio for individual transits is low to see, we phase-fold on 2$\times$ the transit period and repeat the light curve to cover the full duration of the JWST observations. In all panels, individual light curve points are shown as faint grey dots, while averages are shown as black circles. The light curve of STORM 58 shows isolated transit events, more reminiscent of planetary transits than the broad light curve features of transiting dust systems like PTFO 8-8695.}} 
\label{unfoldedcombined}
\end{figure}

Could the transits that we detect around STORM 58 be due to a similar phenomenon as PTFO 8-8695? Unlike any other scenario we have explored so far, transiting dust clumps like PTFO 8-8695 can explain all of the key findings about the system listed at the beginning of Section \ref{interpretation}. Like the exomoon scenario, youth and cluster membership are predicted for the transiting dust clump hypothesis. In this scenario, the planet would experience real transits, explaining the high signal-to-noise ratio of the transit signals and the fact that their origin is so close to the true location of STORM 58. It would also explain the shallower transits in the F250M band; PTFO 8-8695 also shows wavelength dependent transit depths \citep{Yu2015ApJ, Onitsuka2017PASJ}. 

\begin{figure}[h!]
\centering
\includegraphics[width=0.45\textwidth]{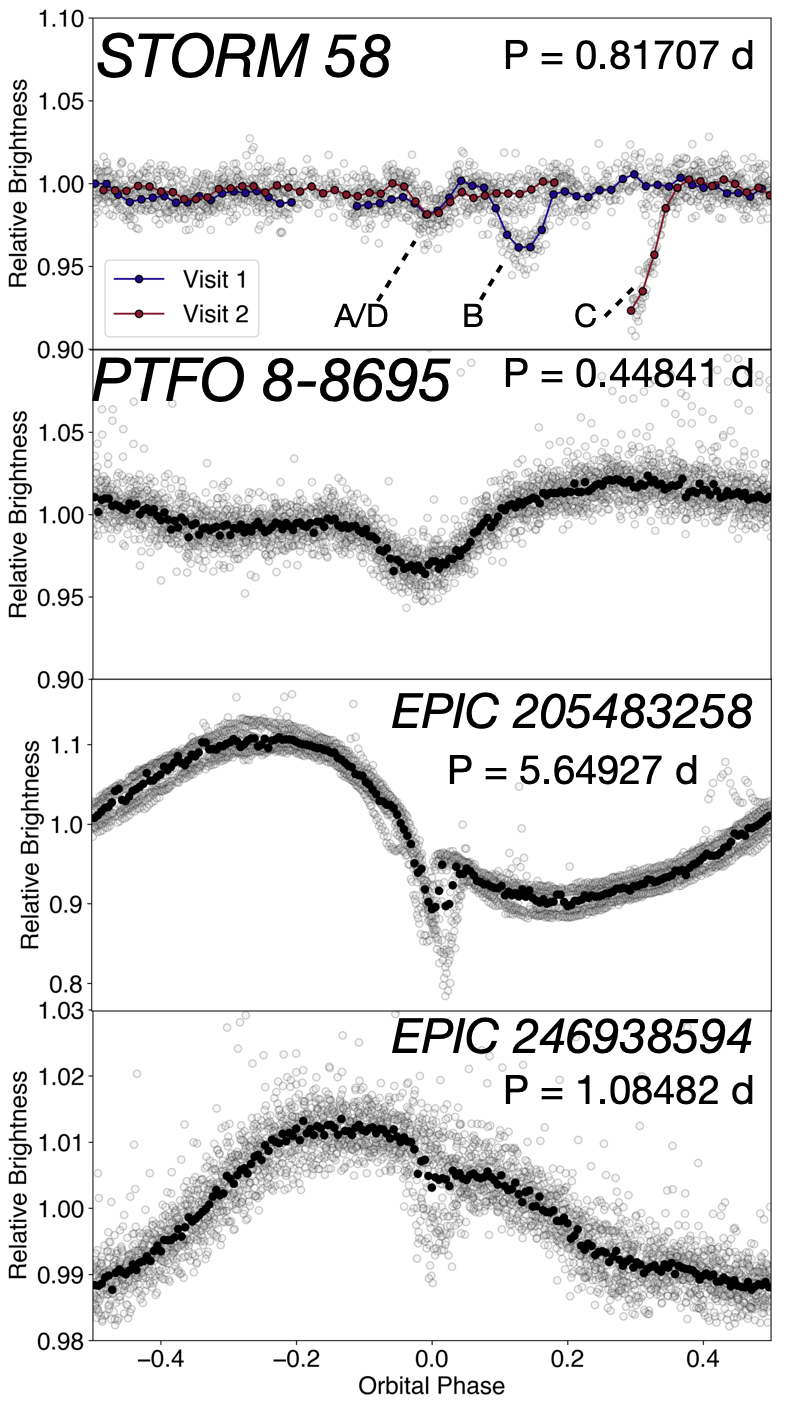}
\caption{\bedit{Phase-folded light curve of STORM 58 compared to several transiting dust clump systems. \textit{Top panel:} The light curve of STORM 58 phase-folded on the tentative shortest-possible orbital period implied by the A/D transits (0.81707 days). We have applied an offset between the two visits to align the A and D transits. Individual points are shown in grey dots, and 20-minute bins are shown in dark blue (visit 1) and dark red (visit 2) points. \textit{Lower panels:} Phase-folded light curves of known dust transit systems. The \textit{second panel} shows PTFO 8-8695, the \textit{third panel} shows EPIC 205483258 \citep{David2017ApJ}, and the \textit{fourth panel} shows EPIC 246938594 \citep{Rebull2020AJ}. The dust clump systems tend to have a single periodicity shared between the apparent transits and the high-amplitude variability in the light curve. In contrast, STORM 58 does not show strong variability at the 0.82 day period and has additional transits that do not fall at the same periodicity. We note that this figure was inspired by the excellent Figure 7 of \citet{Bouma2020AJ}, to which we refer the interested reader.}} 
\label{foldedcombined}
\end{figure}

However, we ultimately conclude that transiting dust clumps are not the best explanation for the system because the morphologies of the STORM 58 transits are different from typical occultations of dust clumps, including the transits of PTFO 8-8695. In particular: 

\begin{enumerate}
    \item The transits of STORM 58 appear smooth and symmetric (see Figure \ref{dilutionlightcurves}), and dips A and D appear flat-bottomed (see Figure \ref{dipshapecomparision}, although fits cannot completely rule out grazing transits). While dust clump transits can have a similar appearance, most often they are v-shaped or show asymmetry. 
    \item Most dust clump transits cover a large fraction of the orbital phase because they are physically extended and therefore have longer transit durations than compact objects like planets and moons. The duration of the transits of PTFO 8-8695 is about 2 hours \citep{vanEyken2012ApJ}, covering about 20\% of the orbital phase, while complex rotators and dipper stars show features covering even larger fractions of the orbital period. \bedit{These systems also often show variability throughout the orbit at the same period. On the other hand, transiting systems tend to show relatively short, isolated transits with a small duty cycle (see Figure \ref{unfoldedcombined}).} The largest possible fraction of orbital phase in transit for the two repeating dips A and D is about 7\% (assuming the shortest 0.82 day period), consistent with a compact transiting object. 
    \item Transiting dust clump systems tend to show a single periodicity, at the rotation period of the host. \bedit{ Figure \ref{foldedcombined} shows the phase-folded TESS (reduced following \citealt{Vanderburg2019ApJL}) and K2 light curves (reduced following \citealt{Vanderburg2014PASP} and \citealt{Vanderburg2016ApJS}) of various dust clump systems, compared to STORM 58}. If events A and D are indeed associated with the same object, this would not be the case for the transits of STORM 58. The association of dips A/D implies three possible orbital periods for that set of transits. The same orbital periods are confidently excluded for dip B because it occurs about 2.5 hours after dip A, and we confidently rule out a repeat of dip B 2.5 hours after dip D, requiring multiple periodicities be present. This would be unusual for a system showing occultations of dust clumps.   

\end{enumerate}

While we believe these factors disfavor the transiting dust clump interpretation, \bedit{morphology on few-day timescales cannot distinguish dust clumps from solid-body transits, and as such} we cannot rule out the dust clump scenario with existing data. The ultimate test of whether dust clumps can explain the transits of STORM 58 will be observations of future transits to determine the consistency of the shape and timing of the transit events. \bedit{The morphology of dust clump systems tends to change on month/year timescales (see the evolution of PTFO-8-8695's transits over the course of 7 years in Figure \ref{unfoldedcombined}).} If the transits remain relatively well-behaved over the course of years, like transits of confidently detected young exoplanets \citep{2016AJ....152...61M, 2020AJ....160...33R, Barber2024Natur}, that will be strong confirmation of the lunar nature of the signals. 

\subsection{Preferred interpretation: multiple transiting exomoons} \label{preferredinterpretation}

Given that all traditional false positive scenarios are effectively ruled out, and that the morphology of the transits are different from what is expected for transiting dust clumps, we consider the possibility that the transits are due to a system of exomoons orbiting STORM 58. The fact that we observe three distinct transit durations/depths/shapes suggests that STORM 58 is orbited by at least three different exomoons. The consistency between dips A and D is explained by multiple repeating transits of a single exomoon on a short-period orbit, while dips B and C each could be a single transit of longer-period moons. This interpretation is supported by the fact that dips A and D have shorter transit durations than dips B and C, implying shorter orbital periods and a greater likelihood that multiple transits would be observed in only 36 hours of observations.  

A system of three exomoons naturally explains four of the five key findings listed at the beginning of Section \ref{interpretation}. A multi-moon system would be expected to cause transits with three different transit depths/durations/shapes, corresponding to moons with different sizes, orbital inclinations, and orbital periods. The transits would be real and on-target, and the host's cluster membership and planetary mass would make the orbiting bodies lunar companions. The transit depths correspond to much larger exomoons than we observe in the Solar System (radii ranging from $\approx 4$\rearth to $\approx 10$\rearth, see Figure \ref{moonradiusposteriors}), but this is actually the expected size for recently-formed, low-mass worlds still holding onto a lightweight H/He envelope (\citealt{Hayashi1979E&PSL, Tang2026}; and see Section \ref{masssection}). 

The only finding that requires additional explanation are the $30\%$ shallower transit depths observed at 2.5 \micron\ wavelengths compared to 1.62 \micron, but there are a number of astrophysical explanations for why this might be the case. Some possibilities include:

\begin{enumerate}
    \item The events are all eclipses rather than transits. Secondary eclipses are known to have strong color dependence \citep{2005ApJ...626..523C}, but there are several issues with this interpretation. First, if the moons are cooler than the planet (likely true because the system flux is dominated by the planet's thermal emission), the transits should be deeper than the eclipses, so there is no reason why we would observe only eclipses, and no transits. Moreover, the events are deeper at 1.62 \micron\ than at 2.5 \micron, the opposite of what is usually expected for eclipses of cooler objects. Finally, there is no reason that eclipses of three different moons with different sizes and orbits would all show about the same transit depth ratio between the two bands. This explanation requires many relatively unlikely coincidences to explain the observations. 
    \item The moons may be very low mass but retain highly extended primordial envelopes, similar to that predicted for young, low-mass, proto-terrestrial objects (see Section~\ref{masssection}). In this case, the atmospheric scale height of the moons could be enormous, potentially making transit-depth differences of a factor of a few between filters plausible. Indeed, such large transit depth differences due to transmission signals have been observed for young puffy exoplanets \citep{Thao2024AJ, Barat2025AJ} However, the F250M band is located in a water absorption feature, so if water is present in the moons' atmospheres, we would expect the transit depths to be larger at 2.5 \micron\ than 1.62 \micron. Moreover, the scale heights of the different moons are expected to differ due to the different masses, radii, and temperatures, so there is no reason the three moons would show the same transit depth difference between the two bands. This explanation also requires relatively unlikely coincidences to explain the observations. 
    \item Dust/haze/aerosols exist in the upper atmospheres of the STORM 58 moons. If the particle sizes of the dust particles are roughly $\sim 1 \mu m$, their Mie scattering cross sections could cause the transits to be significantly shallower in redder bands. This has been seen in at least one young exoplanet, K2-33 b \citep{Thao2023AJ}, and could plausibly explain the transit depth differences.  
    \item The system has an infrared excess, perhaps from a hot inner disk or ring system, that dilutes the transits in F250M but contributes substantially less dilution in F162M, producing the observed transit chromaticity. This scenario is \textit{a priori} fairly likely, given the high fraction of planetary mass objects showing disks found in surveys of young star-forming regions \citep{Rodrigues2025A&A}. IR excess from a disk would explain the shallower transits at F250M and predicts that all three moons would show consistent transit depth ratios between the two bands. It is also supported by the detection of IR excess in the SED of STORM 58. Indeed, the SED fits performed by \citet{Ashtari2026Exomoon} and \citet{Limbach2026Orion} favor IR excess at $4.7\sigma$ confidence and predict a transit depth dilution consistent with what we observe in the light curves (see Figure \ref{dilutionposteriors}). 

\end{enumerate} 

While multiple different scenarios can explain the wavelength dependent transit depths we observe, the infrared excess provides the simplest explanation that predicts shallower transits at 2.5 \micron, explains why all three moons show similar depth ratios, and also is consistent with detection of IR excess in the SED modeling. Following Occam's razor, we therefore adopt this scenario as our working interpretation and proceed to model the system under that assumption.  In the following sections, we model and investigate the exomoon scenario in detail and propose a tentative system architecture.

\section{Final Analysis} \label{finalanalysis}

With a preferred explanation for the STORM 58 system identified, we proceed to model the observations of STORM 58 to determine its properties and architecture. 

\subsection{SED fit with dilution constraint from transits} \label{sedfits}

We start by reanalyzing the host's SED, taking into account the new information gleaned from the transit light curves. For our team's standard SED analysis of STORM 58 and other sources observed in the ONC by GO 8155 \citep[described in detail by][]{Limbach2026Orion}, we performed multiple fits, some of which included infrared excess flux contributions from some unknown source in the system. While the STORM 58 SED fits allowed an infrared excess flux contribution consistent with the measured transit depth ratio, the fits also allowed a mode with negligible flux contribution at 2.5 \micron\ wavelengths. We therefore reanalyzed the SED of STORM 58 and imposed a prior based on the observed transit depth difference between 1.62 \micron\ and 2.5 \micron. 

If a transiting companion occults only the central host, while the excess component remains unocculted, the observed transit depth, $\delta_{{\rm obs},j}$, in filter $j$ is
\begin{equation}
    \delta_{{\rm obs},j}=\delta_{{\rm host},j}\frac{F_{{\rm host},j}}{F_{{\rm host},j}+F_{{\rm excess},j}},
\end{equation}
where $F_{{\rm host},j}$ and $F_{{\rm excess},j}$ are the bandpass integrated host and excess fluxes in that filter, respectively, and $\delta_{{\rm host},j}$ is the undiluted transit depth. 

The transit analysis described in Section \ref{depthratiosection} returned a posterior constraint on the relative host-light dilution between the two GO~8155 bands. Specifically, the transit fits measured the transit depth ratio $\mathcal{R}_{\rm dil}$:
\begin{equation}
    \mathcal{R}_{\rm dil}=\frac{\left[F_{\rm host}/(F_{\rm host}+F_{\rm excess})\right]_{\rm F250M}}{\left[F_{\rm host}/(F_{\rm host}+F_{\rm excess})\right]_{\rm F162M}}=0.73\pm0.06
\end{equation}
This ratio, $\mathcal{R}_{\rm dil}$, directly constrains the wavelength dependence of the dilution. In the limiting case where the F162M excess is negligible, this value would imply an F250M excess fraction of approximately $1-\mathcal{R}_{\rm dil}\simeq0.27$. In the retrieval, however, we do not force the F162M excess to zero; instead, we allow the model to determine the F162M and F250M excess contributions subject to the transit-informed dilution-ratio constraint.

\begin{figure*}[]
\centering
\includegraphics[width=0.96\textwidth]{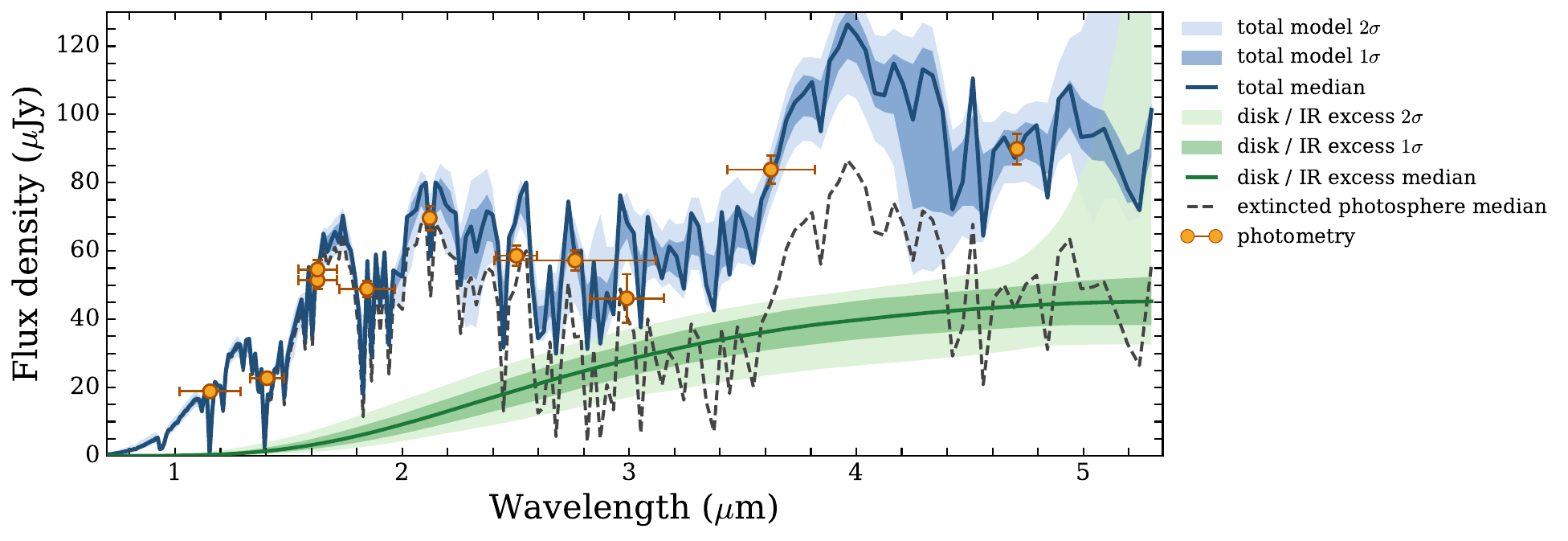}
\caption{Spectrum of STORM\,58 with transit-informed prior. The photometric measurements \citep[from GTO~1256 and this program;][]{Limbach2026Orion} are shown as orange points with error bars in the Y direction showing the uncertainty on the measurement, and error bars in the X direction showing the width of the filter. The best-fit total model and uncertainties are shown with a shaded blue region, while the best-fit IR excess component is shown as a green shaded region. }
\label{HostSED}
\end{figure*}

We then performed two new transit-informed SED retrievals for STORM\,58 using the same photometric dataset as described by \citet{Ashtari2026Exomoon}. Like before, our retrievals were conducted using code written around the \texttt{POSEIDON} package \citep{MacDonald2017,MacDonald2022,MacDonald2023}. One fit used the exact same SED model as \citet{Limbach2026Orion} and \citet{Ashtari2026Exomoon}, including the planet's model atmosphere, extinction, and a blackbody infrared excess component. The second fit tweaked the model by adding a second blackbody infrared-excess component with a different temperature and effective size. This modification was motivated by the bimodality of the original disk-inclusive SED posterior: a single excess component allowed either little F250M excess or a secondary mode with appreciable F250M excess, suggesting the possibility that a single-component parameterization might be too restrictive once the transit-derived dilution information was included. 
Both of the fits incorporated the information from the transit depth ratios. For each draw in the retrievals with both the single and double blackbody components, the model host and excess components were integrated through the F162M and F250M bandpasses to compute $\mathcal{R}_{\rm dil}$, and the transit-derived posterior was applied as an additional likelihood term.

We found highly consistent results between the two different fits. The difference in the Bayesian evidence between the two models was $\Delta \ln{Z} = 1$ in favor of the single blackbody model (indicating no significant preference between the two models), and the flux of the second blackbody at 4.7 microns (the reddest point in the SED fit) is consistent with 0 at the 1$\sigma$ level. Even though we find that the single blackbody model describes the data well, we ultimately choose to adopt the double blackbody model for its added flexibility, since real disks are not necessarily expected to have blackbody SEDs \citep{1997ApJ...490..368C}.

The parameters for our adopted double-blackbody plus atmosphere plus extinction SED model are given in Table~\ref{HostParams}. We note that the mass of the planet is almost the same as was determined in \cite{Ashtari2026Exomoon}. The new SED and corner plot from the fit are shown in Figure \ref{HostSED} and the Appendix~\ref{sedfitappendix}, respectively. We note that the one-sigma limits of the retrieved mass ($M = 8.5^{+3.5}_{-2.5}$\,$M_{\rm Jup}$) lies entirely within the planetary-mass regime. As was noted in \cite{Limbach2026Orion}, we generally do not use evolutionary model grids that include clouds. However, if the luminosity-to-mass conversion is instead performed with the Sonora Red Diamondback evolutionary grid \citep{2025ApJ...994..198D}, the inferred mass of STORM~58 is about 1\,$M_{\rm Jup}$ lower.

\begin{deluxetable}{lc}
\tablecaption{STORM 58 parameters from the two-blackbody disk retrieval with the host-ratio prior.}
\label{HostParams}
\tabletypesize{\scriptsize}
\setlength{\tabcolsep}{5pt}
\tablehead{\colhead{Parameter} & \colhead{Value}}
\startdata
$\log_{10}(L_{\rm bol}/L_\odot)$ &$-2.89^{+0.14}_{-0.23}$ \\
$L_{\rm bol}$ ($L_\odot$) &$1.30^{+0.48}_{-0.53}\times10^{-3}$ \\
$A_V$ (mag) & $5.98^{+1.27}_{-2.49}$ \\
$\log_{10}X_{\rm H_2O}$ & $-4.07^{+0.16}_{-0.14}$ \\
$T_{\rm BB,1}$ (K) & $1027^{+110}_{-87}$ \\
$F_{\rm BB,1}$ ($\mu$Jy at 2.5 \micron) & $18.7^{+4.6}_{-5.2}$ \\
$T_{\rm BB,2}$ (K) & $448^{+384}_{-275}$ \\
$F_{\rm BB,2}$ ($\mu$Jy at 4.7\micron) & $0.23^{+10.76}_{-0.23}$ \\
\cutinhead{Evolutionary-model quantities}
$M$ ($M_{\rm Jup}$) & $8.5^{+3.5}_{-2.5}$ \\
$T_{\rm eff}$ (K) & $2251^{+102}_{-179}$ \\
$R$ ($R_{\rm Jup}$) & $2.30^{+0.16}_{-0.22}$ \\
\enddata
\end{deluxetable}

\subsection{Transit Analysis} \label{transitanalysis}

With an SED model constrained by our knowledge of the F250M/F162M depth ratio in hand, we performed a final combined transit analysis. Unlike before in Section \ref{individualtransits}, we now model all of the transits simultaneously. We calculated transit models for three candidate moons: STORM 58 i, which we assume transits twice during our dataset as dips A and D, STORM 58 ii, which corresponds to dip B, and STORM 58 iii, which corresponds to dip C. All three moons have an ambiguous orbital period, since STORM 58 ii and iii only transit once during the observations, and data gap means that the two transits of STORM 58 i are consistent with three possible discrete orbital periods. We therefore use the same orbit-agnostic parameterization for our transit models as described in Sections \ref{dipadconsistency} and \ref{depthratiosection}. Like before, we included free parameters for transit duration, $\ln{R_m/R_p}$, transit time, impact parameter, and an orbital period for moon i. The priors on these parameters were the same as described in Section \ref{depthratiosection}. Unlike our earlier analysis, we allowed limb darkening to vary, although we still constrained the $u_1$ and $u_2$ limb darkening coefficients to remain close to the model-predicted values using a Gaussian prior. In particular, we imposed priors centered at ($u_1$, $u_2$) = (0.185, 0.293) for F162M and (0.152, 0.320) for F250M, with Gaussian standard deviations of 0.1 for each coefficient. 
 
We computed un-diluted transit models for the F162M and F250M light curves independently, sharing transit parameters between the models, but using separate limb darkening coefficients for each band. We included a free parameter in our fit for the fraction of the flux in the F250M band that is contributed by the disk (with an uninformative uniform prior). At each MCMC link, we took the proposed value of the disk flux fraction in F250M depth ratio and searched the posterior probability distribution from the SED fits described in Section \ref{sedfits} to find the sample with the closest matching flux fraction. Then, we took the flux contribution from the disk at F162M from that closest matching posterior sample from the SED fit and diluted the transit models accordingly. In particular, we calculated the diluted transit models $m_{diluted,j}$ for bandpass $j$ by manipulating the undiluted models $m_{undiluted,j}$ such that: 
\begin{equation}
    m_{diluted,j} = \frac{m_{undiluted,j} + F_{excess,j}/F_{host,j}}{1 + F_{excess,j}/F_{host,j}}
\end{equation}
    
\begin{figure*}[t!]
\centering
\includegraphics[width=0.95\textwidth]{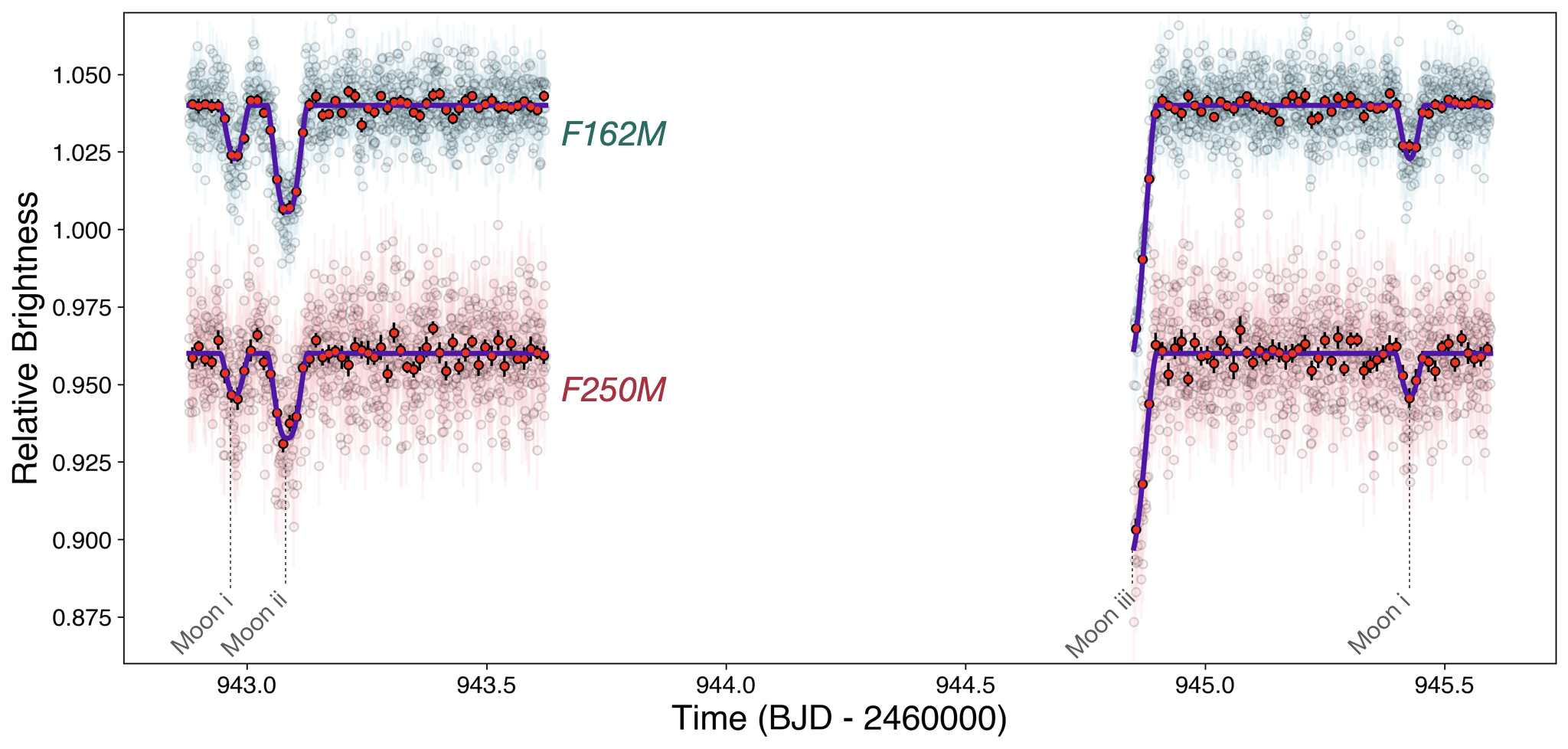}
\caption{Best fit light curves in F162M (\textit{top, light blue}) and F250M (\textit{bottom, light pink}). The individual exposures are shown in transparent light blue (F162M) and pink (F250M), binned points (averaged over $\sim20$ minutes) are shown in red, and the best-fit models are shown as a solid purple curve. The light curves have been flattened by removing the best-fit spline. }
\label{bestlightcurves}
\end{figure*}

\begin{figure*}[t!]
\centering
\includegraphics[width=0.8\textwidth]{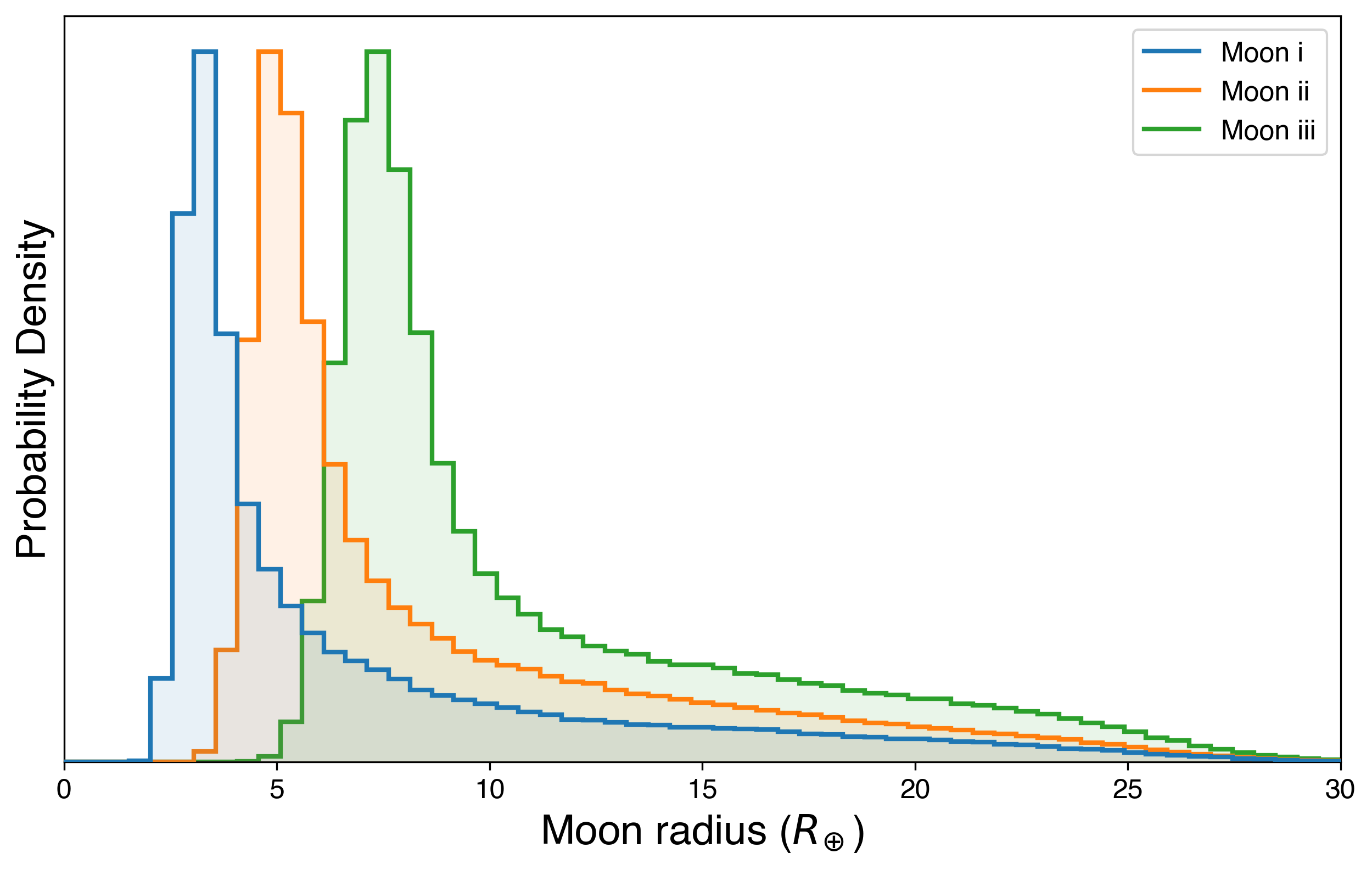}
\caption{Posterior probability distributions on the radius of the three possible lunar companions. Moon i is shown in blue and peaks at the smallest radius values around 3 \rearth, moon ii is shown in orange and peaks around 5 \rearth, and moon iii is shown in green and peaks around 7 \rearth. Each posterior has a substantial tail towards larger radii because our fits cannot completely rule out grazing transits.}
\label{moonradiusposteriors}
\end{figure*}

This allows us to estimate the \textit{true} depth of the transits even though there is likely dilution in both bandpasses we observed (our SED fits predict a disk flux fraction of $6.5^{+3.4}_{-2.4}$\% at 1.62 \micron). Once diluted model light curves were calculated, we subtracted them from the observed data and fit splines with breakpoints every 0.07 days to the residuals.  We found that the splines were underconstrained near the large partial dip C (moon iii), so we added a Gaussian prior to constrain the average slope of the spline during dip C using the mean and standard deviation of the slope values of the spline at each point in the rest of the light curve. We then calculated the (natural) log likelihood for each bandpass using equation \ref{likelihood}, and summed those together along with the Gaussian priors on the spline slope near dip C and the limb darkening parameters to yield the final log likelihood. We explored the parameter space with differential evolution MCMC, evolving 100 walkers for 50000 links and discarding the first 10000 links as burn-in. The Gelman-Rubin statistics were below 1.1 for all 20 free parameters, indicating acceptable convergence. The results of our fit are listed in Table \ref{bigtable}, and the best fit models are shown compared to the data in Figure \ref{bestlightcurves}. We multiplied the posterior probability distributions for the moon/planet radius ratios by the inferred radius of the host planet (from our fits described in Section \ref{sedfits}) to determine the radii of the companions. We show the posterior probability distributions for the radii of each moon candidate in Figure \ref{moonradiusposteriors}. The three posteriors each show a tail towards large radii --- this is because our fits cannot rule out grazing transits for each. The most probable radii are smaller: about 3 \rearth\ for moon i, 5 \rearth\ for moon ii, and 7 \rearth\ for moon iii. 

\begin{deluxetable}{lc}
\tablecaption{System Parameters \label{bigtable}}
\tablewidth{0pt}
\tablehead{
  \colhead{Parameter} & 
  \colhead{Value (68.3\% Interval)}
}
\startdata
\emph{Host parameters} & \\
Mass $M$ ($M_{\rm Jup}$) & $8.5^{+3.5}_{-2.5}$ \\
Radius $R$ ($R_{\rm Jup}$) & $2.30^{+0.16}_{-0.22}$ \\
Bolometric Luminosity $L_{\rm bol}$ ($L_\odot$) &$1.30^{+0.48}_{-0.53}\times10^{-3}$ \\
Effective Temperature $T_{\rm eff}$ (K) & $2251^{+102}_{-179}$ \\
\\
\emph{Moon i Parameters} & \\
Possible Orbital Period 1, $P_{i,1}$~[days] & \periodione \\
Possible Orbital Period 2, $P_{i,2}$~[days] & \perioditwo \\
Possible Orbital Period 3, $P_{i,3}$~[days] & \periodithree \\
Possible Semimajor Axis 1, $a_{i,1}$~[au] & \aione \\
Possible Semimajor Axis 2, $a_{i,2}$~[au] & \aitwo \\
Possible Semimajor Axis 3, $a_{i,3}$~[au] & \aithree \\
Time of Transit, $T_{t,i}$~[$\mathrm{BJD} - 2460000$] & \ttransiti \\
Transit Duration, $T_{14,i}$~[hours] & \durationi \\
Impact Parameter, $b_i$ & \bi \\
Radius Ratio, $R_i/R_p$ & \rprsi \\
Radius, $R_i$~[$R_\oplus$] & \radi \\
\\
\emph{Moon ii Parameters} & \\
Orbital Period, $P_{ii}$~[days] & \periodii \\
Semimajor Axis, $a_{ii}$~[au] & \aii \\
Time of Transit, $T_{t,ii}$~[$\mathrm{BJD} - 2460000$] & \ttransitii \\
Transit Duration, $T_{14,ii}$~[hours] & \durationii \\
Impact Parameter, $b_{ii}$ & \bii \\
Radius Ratio, $R_{ii}/R_p$ & \rprsii \\
Radius, $R_{ii}$~[$R_\oplus$] & \radii \\
\\
\emph{Moon iii Parameters} & \\
Orbital Period, $P_{iii}$~[days] & \periodiii \\
Semimajor Axis, $a_{iii}$~[au] & \aiii \\
Time of Transit, $T_{t,iii}$~[$\mathrm{BJD} - 2460000$] & \ttransitiii \\
Transit Duration, $T_{14,iii}$~[hours] & \durationiii \\
Impact Parameter, $b_{iii}$ & \biii \\
Radius Ratio, $R_{iii}/R_p$ & \rprsiii \\
Radius, $R_{iii}$~[$R_\oplus$] & \radiii \\
\\
\\
\emph{Inner disk/ring Parameters} & \\
Disk flux ratio (F250M) & \diskfluxratiored \\
Disk blackbody temperature $T_{\rm disk}$ [K] & $1027^{+110}_{-87}$ \\
Disk separation $a_{\rm disk}$~[au] & 0.0019-0.0026\\
\\
\emph{Other Parameters} & \\
Jitter (F162M) & \jitterblue \\
Jitter (F250M) & \jitterred \\
Limb darkening $u_1$ (F162M) & \ldoneblue \\
Limb darkening $u_2$ (F162M) & \ldtwoblue \\
Limb darkening $u_1$ (F250M) & \ldonered \\
Limb darkening $u_2$ (F250M) & \ldtwored \\
\\
\enddata
\end{deluxetable}

\subsection{Likely orbital periods}

It is possible to estimate the orbital period of transiting companions even when only a single transit is observed by using the transit shape and duration to estimate the orbital speed \citep{Yee2008ApJ}. This strategy has been used frequently to characterize singly-transiting planets from the Kepler and TESS missions \citep[e.g.][]{Vanderburg2016ApJL, Giles2018A&A, vanderburg2018, becker2019, Dholakia2020AJ, Osborn2022A&A, Incha2023MNRAS, Venner2026ApJL}. We estimate the orbital period of the transiting moon candidates around STORM 58 using the results of our orbit-agnostic transit fits. Following various other works \citep{Vanderburg2016ApJL, becker2019, Incha2023MNRAS}, we use the equations of \citet{Seager2003ApJ} that link the inferred host mass and radius with transit observables like duration $t_{14}$ and impact parameter $b$ to estimate the orbital period. In particular, we calculated:

\begin{equation}
P =  \left [\frac{t_{14}* (G M_p \pi/4)^{1/3}} { \sqrt{(R_m + R_p)^2 - b^2 R_p^2}} \right ]^3
\end{equation}

\noindent where $R_p$ and $M_p$ are the radius and mass of the planet, $R_m$ is the radius of the moon, and $G$ is the gravitational constant. For simplicity, we have assumed that the moons orbits are circular. This seems reasonable given that large moons (radii greater than 225 km) in the Solar System have a median eccentricity of only 0.0014\footnote{Moon data are taken from \url{https://ssd.jpl.nasa.gov/?sat_phys_par} and \url{https://ssd.jpl.nasa.gov/?sat_elem}.}. Moreover, the fact that we detected 4 transits in only 36 hours of observations suggests that the system may be tightly packed, which would likely require nearly circular orbits for stability. 

We calculated the orbital period for each posterior sample from our transit analysis, drawing samples for the host planet's mass and radius from distributions matching the results of our evolutionary model fits described in Section \ref{sedfits}. In particular, we drew samples for the planet mass from $e^{\mathcal{N}(\mu=2.14, \sigma =0.34)}$ \mj, and we drew samples from radius from $\mathcal{N}(\mu = 2.3, \sigma=0.22)$ \rj, where $e$ is the base of the natural logarithm and $\mathcal{N}$ denotes a normal distribution with mean $\mu$ and standard deviation $\sigma$. 

Once we had calculated orbital periods for each posterior sample, we imposed priors based on our observing baseline. Some orbital periods can be ruled out entirely based on the lack of additional transits during the 36 hours of observations. We set the minimum orbital period for each candidate to be the length of the longest contiguous stretch of observations during which no transits for that particular candidate occurred. For moons ii and iii, which only showed a transit in one of the two 18-hour-long visits to the ONC field, we ruled out periods that would result in a transit occurring during the other visit. We also imposed priors based on the probability of detecting transits in each of our visits. We calculated the prior following \citet{Dholakia2020AJ} for each moon. We imposed the priors by generating a uniform random number between 0 and 1 for each posterior sample and discarding the sample if the randomly chosen number was greater than the prior for that sample. 

\begin{figure*}[t!]
\centering
\includegraphics[width=0.95\textwidth]{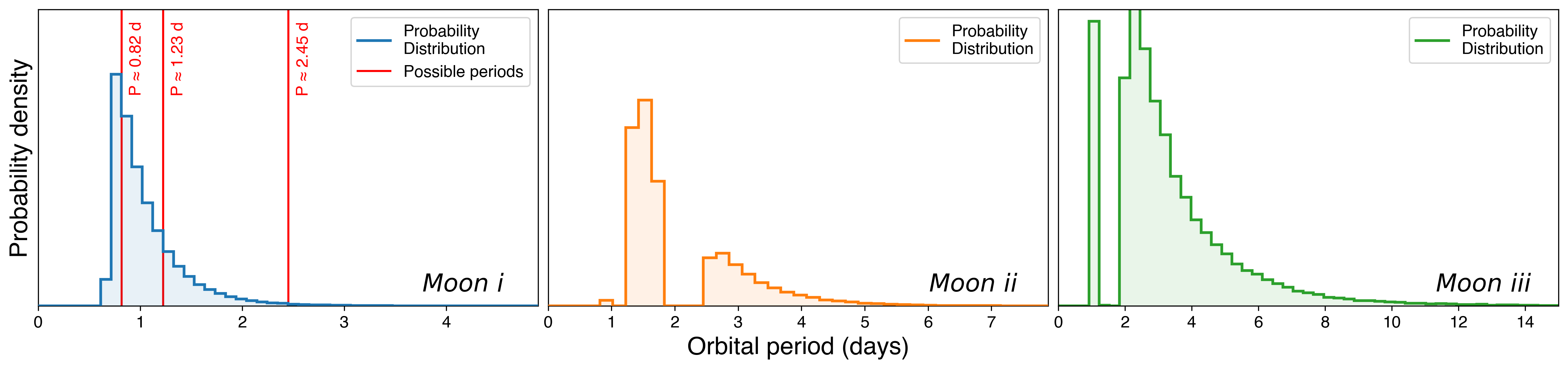}
\caption{Posterior probability distributions on the orbital period of the three possible lunar companions. \textit{Left:} Possible periods for Moon i. The blue histogram shows the probability distribution derived by the transit shape only, and the red vertical lines show the discrete possible periods inferred from the detection of two transits. The 0.82 day period is somewhat favored over the 1.23 day period (roughly 2:1 odds) and strongly favored over the 2.45 day period (roughly 50:1 odds). \textit{Middle:} probability distribution for the period of moon ii. \textit{Right:} probability distribution for the period of moon iii.  The gaps in the probability distributions of moon ii and iii correspond to orbital periods where transits would have been detected in the other visit to the ONC field.}
\label{perioddistributions}
\end{figure*}

The resulting probability distributions derived from the transit shapes are shown in Figure \ref{perioddistributions}. The distributions peak around 0.8 days for moon i, 1.5 days for moon ii, and 3 days for moon iii. For moon i, we measure a precise time between transits of \periodione\ days, but it is also possible that the period is one half (\perioditwo\ days) or one third (\periodithree\ days) of that value and additional transits were missed during the data gap. The probability distribution for orbital periods derived from only the transit shapes informs the relative likelihood of the three transits. In this case, the probability of the 0.82 day period is about 66\%, the 1.23 day period is about 32\%, and the 2.45 day period is about 2\%. We note that the three moons have broadly overlapping probability distributions, including many configurations with planets orbiting so close together that the system would not be dynamically stable. \bedit{We place further constraints on the orbital periods by requiring system stability \citep[e.g.][]{Vanderburg2016ApJL, Wang2018AJ} in Section \ref{stability}.}

\subsection{Mass estimates} \label{masssection}

Moon masses are a key parameter for understanding the system's formation, but our transit observations cannot directly constrain them in the STORM 58 system. For newly-formed objects like STORM 58 and any orbiting companions, the familiar mass/radius relations \citep{Chen_2016} derived from mature exoplanets  are unlikely to be accurate. We therefore estimate a range of plausible masses given the moon radii and orbital periods using theoretical models of newly-formed moons and planets.

\subsubsection{Model calculations} \label{mrcalculations}

Aside from the very prescient work of \citet{Hayashi1979E&PSL}, there have been relatively few calculations of mass/radius relations for roughly million-year-old \mbox{(sub-)Earth}-mass objects with thick H/He envelopes. Therefore, to estimate the candidate moon masses, we run planetary evolution models and construct custom mass-radius relationships over the age range of 0.1-10 Myr for each of the three moons, using the planetary parameters in Table \ref{bigtable}. For each moon, we calculate a set of 15 evolutionary models spanning core masses from $0.2M_\oplus$ to $17 M_\oplus$. Unlike conventional mass-radius relationships \citep[e.g.,][]{Lopez_2014}, which typically assume a fixed envelope mass fraction, our models explicitly evolve atmospheric mass loss and record the planetary radius together with the self-consistently determined envelope mass at each age. This approach accounts for the coupling between atmospheric mass loss and thermal contraction that is neglected in traditional mass-radius relationships, thus enhancing accuracy in radius. In addition, by determining the envelope mass through the evolutionary calculation rather than treating it as an independent free parameter, our approach reduces the dimensionality of the parameter space and the associated degeneracy.

For such a young system, the dominant mass-loss mechanism governing the evolution of the moon candidates and determining their radii is expected to be boil-off. Boil-off is a Parker-wind outflow loss \citep{Parker1958} driven by the hydrostatic disequilibrium that arises from the rapid decline in external confinement pressure during disk dispersal \citep{Ikoma2012,2016ApJ...817..107O}. The energy source sustaining the outflow is supplied primarily by incident bolometric heating from the host planet in the radiative zone and by the primordial thermal energy of the envelope in the convective envelope \citep{Tang2024}. We initialize the evolution of the model moons at the onset of disk dispersal, adopting the envelope mass fractions predicted by the gas accretion model of \citet{Ginzburg2016}. We assume a disk dispersal timescale of $10^5$ yr \citep{Mamajek2009}. At young ages, the energy deposited in the radiative zone is insufficient to sustain the Parker wind at its full hydrodynamic rate \citep{Tang2024}. We therefore model boil-off during this phase using an energy-limited escape prescription. 

When high-energy radiation (i.e. X-ray and extreme UV) penetrates below the Parker wind's sonic radius \citep{Owen2024}, mass loss transitions from bolometrically driven boil-off to photoevaporation. We model this transition and the subsequent photoevaporative mass loss using the analytical scaling developed by \citet{Tang2025b}. Based on hydrodynamic simulations, \citet{Tang2025b} showed that photoevaporation from young, low-gravity sub-Neptunes does not operate in the traditional energy-limited escape regime \citep{Watson1981}, but is instead regulated by the thermal energy of the outflow. The high-energy radiation is dominated by emission from the nearby O-star $\theta^1$ Ori C \citep{Rogers}. We estimate the flux to be $10^4$ times the present-day solar value at Earth. We note that this assumption has a minimal impact on our mass estimate, as boil-off accounts for most of the mass loss over the first 3 Myr of evolution.

The mass loss, interior structure, and thermal evolution are modeled self-consistently with the SEAMIST evolution framework of \citet{Tang2026}. SEAMIST incorporates refined treatments of the silicate/iron interior and radiative atmosphere, which dominate the energy budget \citep{Ginzburg2016} and radial structure \citep{Tang2025}, respectively, of low-mass, low-gravity planets, making it well suited to the parameter space explored in this work.

\begin{figure*}[t!]
\centering
\includegraphics[width=0.99\textwidth]{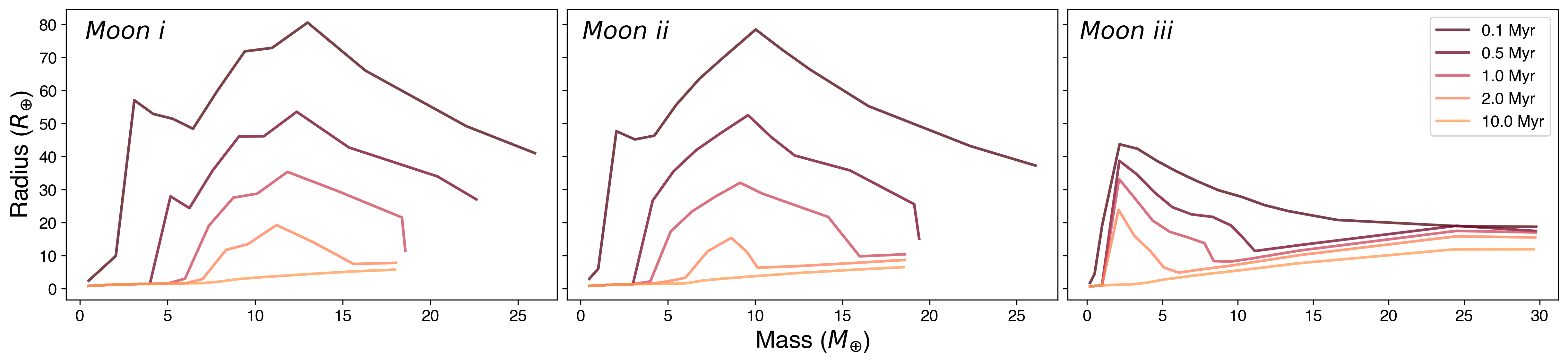}
\caption{Radius as a function of mass and age for moon candidates i (\textit{left}), ii (\textit{middle}), and iii (\textit{right}). Each subplot shows multiple curves (as described in Section \ref{mrcalculations}) calculated at different ages, where darker colors signify younger ages. We interpolate these relationships to estimate the masses of the moon candidates in Section \ref{massinference}.}
\label{mragerelations}
\end{figure*}

The result of our model calculations are estimates of moon mass and radius as a function of age given the radiation environment of each of the three moon candidates. We show the mass/radius/age relationships for each moon in Figure \ref{mragerelations}. We note that this treatment of the mass loss ignores the effects of lunar magnetic fields, which would tend to lower the mass loss rate, leading to larger moons at a given mass and age. 

\subsubsection{Moon age prior} \label{moonageprior}

The mass/radius relation for such young systems is strongly dependent on the age of the object in question. Therefore, to estimate the masses of each moon candidate, we therefore need an estimate of its age. 

STORM 58 lies near the Trapezium at the core of the ONC, which is one of the youngest regions within the cluster. Following the discussion of age in \citet{Limbach2026Orion}, we adopt the age of the host planet to be $1.0^{+1.0}_{-0.5}$ Myr. We note that while the literature favors the $\sim1$\,Myr age for sources this close to the ONC core \citep{Hillenbrand1998ApJ,Jeffries2007,2014ApJ...787..109G,2021ApJ...908...49F}, there are individual systems with suspected ages ranging from as young as 0.1 to as old as 3Myr \citep{Costero2026MNRAS}. 

Models of Galilean satellite formation timescales span $\sim$0.3-3\,Myr, with the outer-most moon, Callisto, showing only partial differentiation, suggesting a particularly long formation timescale \citep{2002AJ....124.3404C,2008Icar..198..163B,2010ApJ...714.1052S,2025PSJ.....6..138B}. Observational constraints on the circumplanetary disks (CPDs) of PDS~70\,c and SR~12\,c support similarly long formation timescales, including a Callisto-moon-like formation timescale of 1\,Myr \citep{2026arXiv260810409M}. Because these theoretical moon formation timescales are comparable to the age of STORM 58, the effective (post-formation) cooling ages of its candidate exomoons may be substantially younger than the host planet.  In fact, directly implementing the implied formation timescale ranges from the literature would yield (unphysical) negative exomoon ages for our STORM 58 system for a non-negligible fraction of plausible host ages and proposed formation timescales from literature. We therefore adopt a semi-log half-normal distribution centered at 0.1 Myr with a standard deviation of 1.38 in natural log units ($e$-folds). This distribution has a peak at the minimum age of 0.1\,Myr, declines with age with a long tail toward older ages, while requiring the moon age to remain younger than the host. We cut off the tail at 3 Myr, assuming the host has a maximum allowed age of no more than 2-3\,Myr. 

\subsubsection{Mass inference} \label{massinference}

With mass/radius/age curves and an estimate of the age of the moons in hand, we performed an analysis to determine plausible masses for the three moon candidates in the STORM 58 system. Because the mass/radius curves are not monotonic and moons with different masses can have the same radius at the same age, it is not possible to simply interpolate masses given radii and ages. Instead, we forward-modeled the moons' radii, given possible input masses and ages using MCMC. We defined a likelihood function that performs the following steps: 

\begin{enumerate}
    \item Extract the value of moon mass to explore from the MCMC sampler. 
    \item Draw a random age from the half log-normal distribution described in Section \ref{moonageprior}. This is a somewhat unconventional choice; usually, age would be included as a free parameter in the MCMC exploration, rather than being drawn from within the likelihood function. We also experimented with the more conventional choice of including age as a free parameter constrained by an informative prior, but found that the mass/radius models appeared to place strong constraints on the age, causing it to deviate significantly from the prior. Given the substantial model and observational uncertainties, we decided that simply imposing the age distribution from within the likelihood function would more accurately convey the uncertainties in the modeling process. 
    \item Given the sampled mass and randomly drawn age, we performed bilinear interpolation on mass/age plane using \texttt{scipy.interpolate.LinearNDInterpolator} to calculate the model-predicted radius. 
    \item We calculated the (natural) log likelihood of that radius by taking a high-resolution histogram of the moon radius posterior probability distribution, interpolating that histogram to find the probability density of the model-predicted radius, and returning the natural logarithm of that probability density. 
\end{enumerate}

We restricted the mass to be within the range $0.2 \mearth \le m \le 15 \mearth$ (where our models have good coverage). We sampled possible values of mass with differential evolution MCMC, again using \texttt{edmcmc}, evolving 200 walkers for 5000 links, and discarding the first 500 as burn-in. Convergence was checked using the Gelman-Rubin statistics (all below 1.02). 

\begin{figure*}[t!]
\centering
\includegraphics[width=0.8\textwidth]{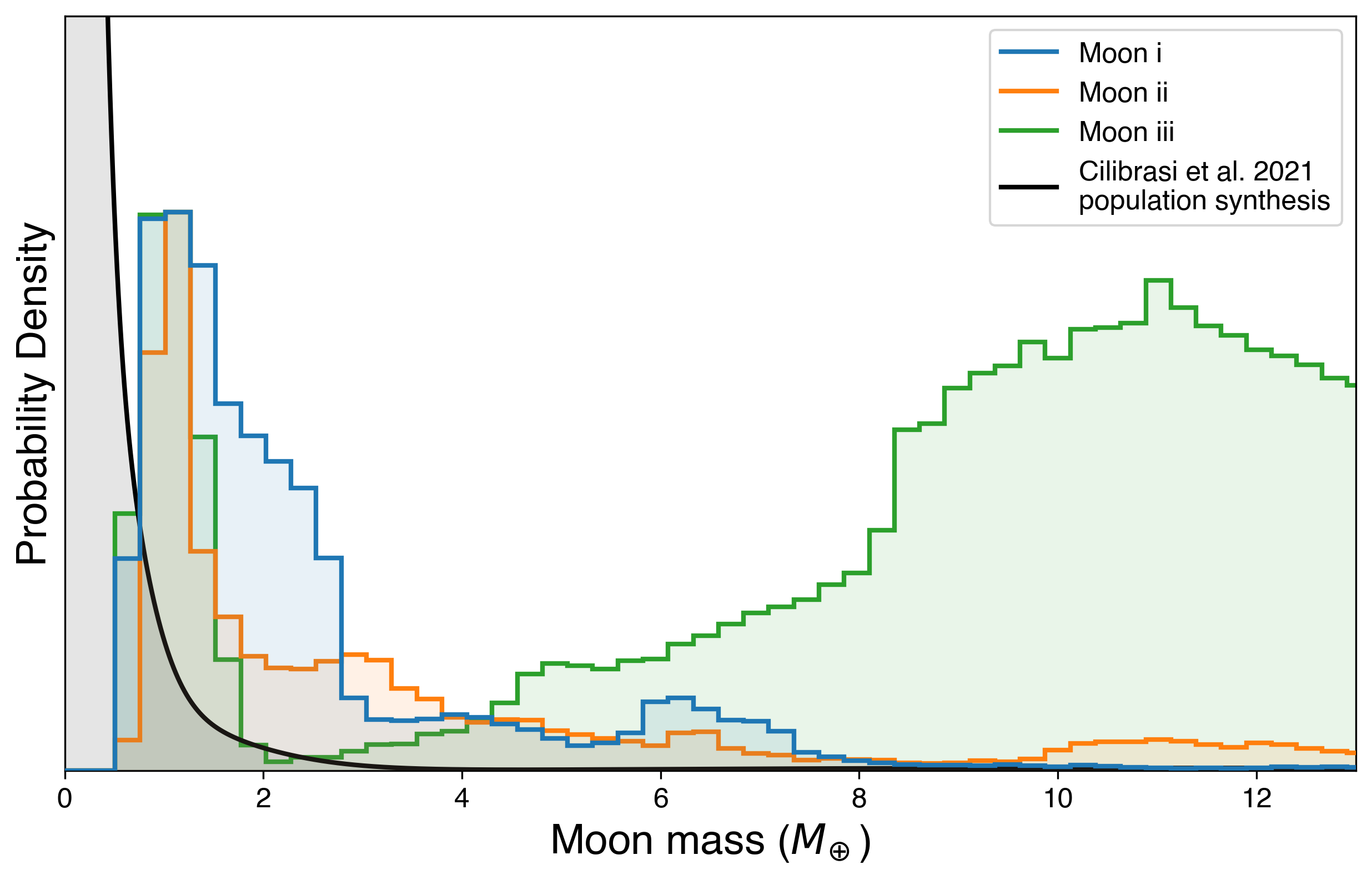}
\caption{Posterior probability distributions on the masses of the exomoon candidates. Like before, moon i is shown in blue, moon ii is shown in orange, and moon iii is shown in green. All three moon candidates are consistent with having masses in the range $0.5 \mearth \lesssim m \lesssim 10 \mearth$, and each have a long tail towards high possible masses (due to the tails towards large radii in our posterior distributions). At the low-mass end, the posteriors are truncated at the minimum mass value for our model grids, indicating that the true masses may be lower than what we show here. The larger uncertainty in the mass of moon iii is likely because of the additional uncertainty in its radius because of the partial transit. We also show in black the probability distribution for moon masses from population synthesis of Galilean moon formation (scaled up by a factor of 8.5 to account for STORM 58's higher mass compared to than Jupiter). The moon masses we infer are typically larger than, but not entirely inconsistent with, the predictions for Galilean moon formation. }
\label{massestimates}
\end{figure*}

The resulting probability distributions on moon masses are shown in Figure \ref{massestimates}. Under these assumptions, we find that the most probable masses for moon candidates i and ii are of order a few ($\sim$0.5-3) Earth masses. Moon iii has a bimodal distribution of probable masses, with one mode similar in mass to moons i and ii (0.5-3 \mearth) and a second mode around 10 \mearth. The larger uncertainty for moon iii is likely due to the fact that only a partial transit is observed so the size is poorly constrained. The most probable moon/host mass ratio would then be on the order of $\sim10^{-3}$. These masses are similar to the upper end of predicted masses for Galilean moon formation in the Solar System. \citet{Cilibrasi2021MNRAS} performed population synthesis to predict the population of moons orbiting Jupiter analogs and found that the mass ratios of moons that form and survive is almost always less than $10^{-3}$. We digitized the \citet{Cilibrasi2021MNRAS} cumulative distribution of moon masses, scaled it up by the mass ratio between STORM 58 and Jupiter, then smoothed and differentiated it to estimate a probability distribution of expected moon masses, which we also show in Figure \ref{massestimates}. The probability distribution for the three moon candidates around STORM 58 is consistent with the upper tail of moon masses from this population synthesis. 

\begin{figure}[h!]
\centering
\includegraphics[width=0.47\textwidth]{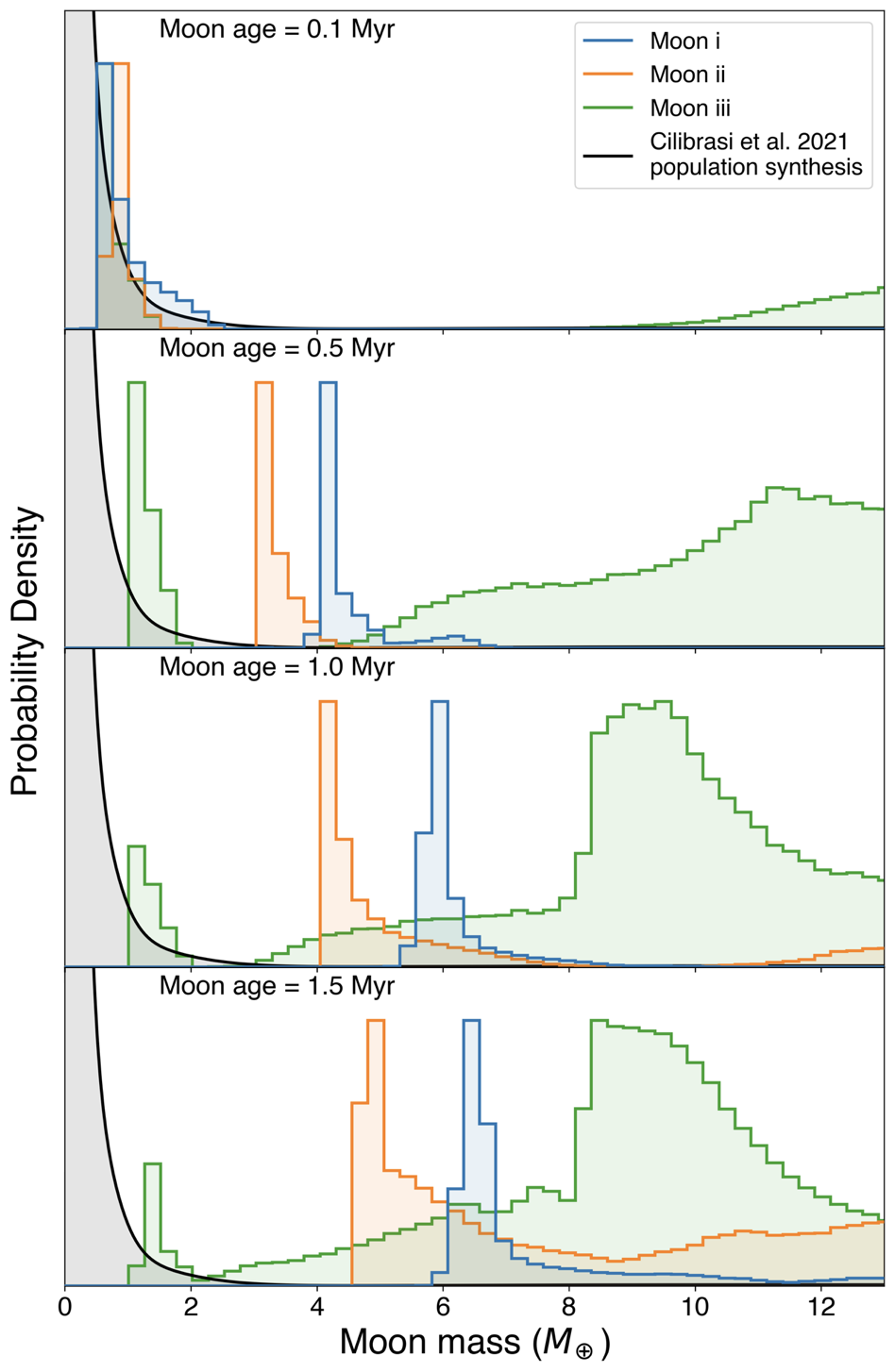}
\caption{Posterior probability distributions on the masses of the exomoon candidates as a function of age (from top to bottom, 0.1 Myr, 0.5 Myr, 1 Myr, and 1.5 Myr). The colors and labels are the same as Figure \ref{massestimates}, but here we show the results assuming four different ages. If the moons formed very recently (within the last 0.1 Myr), the masses of all three moons would be consistent with the upper end of Galilean moon formation. If the moons are older, they would likely have to be more massive.}  
\label{massagefigure}
\end{figure}

However, there are considerable uncertainties in the moon radii (whose probability distributions have large tails towards large radii), the moon ages (given that at such young ages, moons could have formed a significant fraction of the system's age after the host), and the modeling itself (radiation environment, mass loss physics, \bedit{and the assumption that no accretion is taking place currently}). As a result, the true masses of the companions could be significantly lower or higher than our estimates here. In Figure \ref{massagefigure}, we show how different assumptions about how recently the moons formed impacts the mass we infer. We produced these mass distributions by replacing the half-log-normal age distribution from Section \ref{moonageprior} with delta functions at four different ages (0.1 Myr, 0.5 Myr, 1.0 Myr, and 1.5 Myr). While in all cases the moon masses are much less than the host planet (mass ratios $\lesssim 10^{-2}$ for all plausible ages), considerably higher masses are possible if the moons form particularly quickly. Eventually, if mass measurements for these candidates become available from some other method, this modeling effort could yield estimates of moon formation timescale.

\begin{figure*}[t!]
\centering
\includegraphics[width=0.95\textwidth]{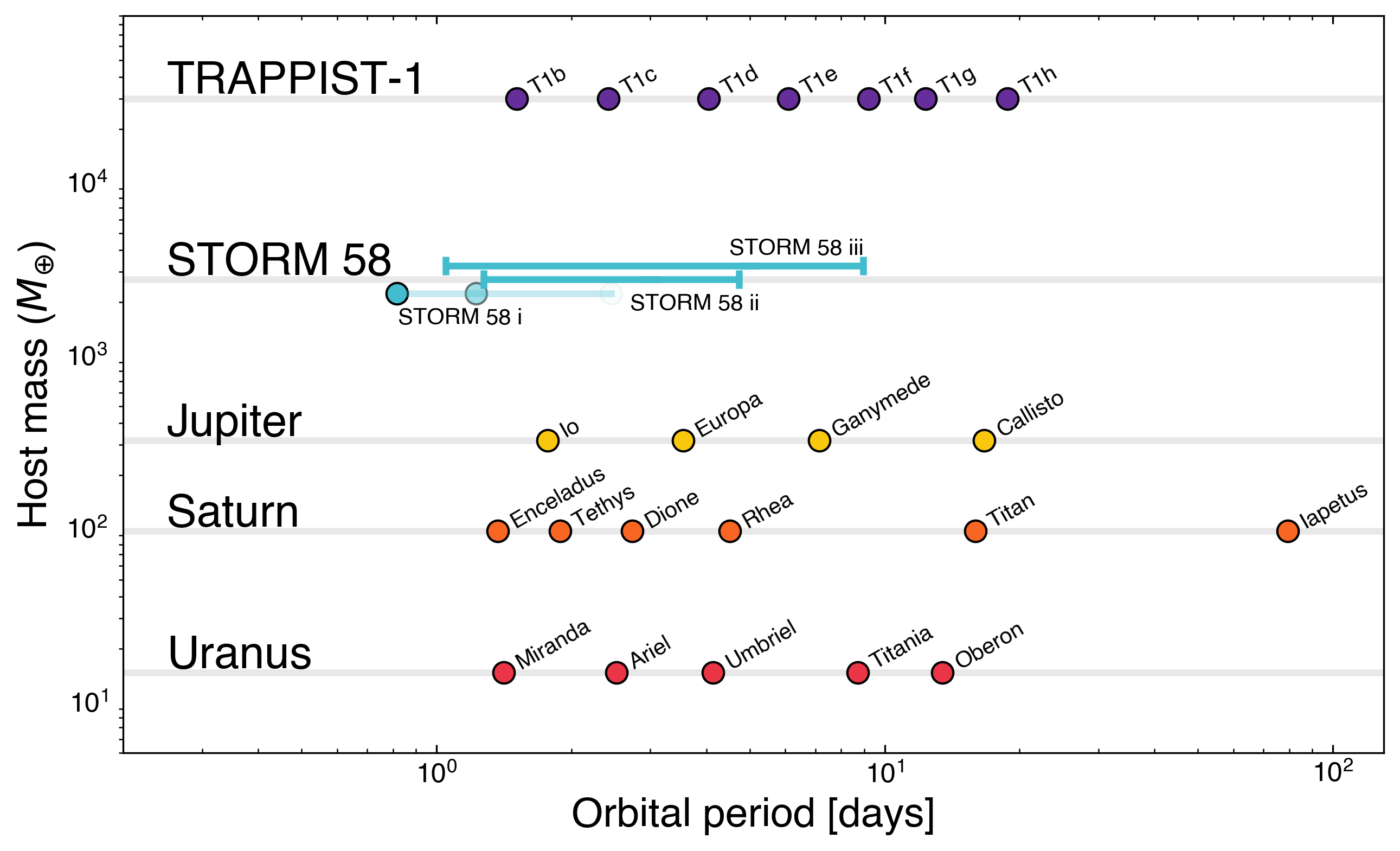}
\caption{The orbital periods of the STORM 58 candidates compared to the orbital periods of large objects ($R > 225$ km) around Solar System planets and the low-mass star TRAPPIST-1. The position of each object on the Y axis shows the mass of the host (note that we have offset the STORM 58 candidates slightly from its position on the Y axis for visual clarity). For STORM 58, we show the three possible orbital periods of moon i with blue points (with opacity proportional to the relative probability of each period), while for moons ii and iii we show the 95\% credible interval. Objects in these systems tend to have tightly packed orbital periods, several of which show orbital resonances (e.g. the Galilean moons of Jupiter and the 7-planet resonant chain in TRAPPIST-1).} 
\label{periodfigure}
\end{figure*}

\section{Discussion}\label{sec:Discussion}

After thoroughly examining the existing data and evidence, we come to the tentative conclusion that the JWST observations of STORM 58 are best explained orbited by a system of transiting exomoons. While this interpretation of the system remains unproven, here we consider some of the implications if it is ultimately confirmed. 

\subsection{Comparison of mass ratios/orbital periods to other systems}

The presence of frequent transits (four confident detections in 36 hours of observations) and the inference of multiple exomoon candidates with periods ranging from 0.82 to $\sim 5$ days around STORM 58 is reminiscent of other systems of compact planets and satellites around low-mass hosts. In Figure \ref{periodfigure}, we show the orbital periods of the STORM 58 candidates compared to the orbital periods of moons around solar system planets, as well as the planets orbiting the low-mass host star TRAPPIST-1 \citep{Gillon2016Natur, Gillon2017Natur, Luger2017NatAs}. For the Solar System planets, we show moons with radii larger than 225 km around planets with multiple such moons. The spacing and short periods of the moon candidates around STORM 58 appear similar to the architectures of Solar System moons as well as the tightly packed TRAPPIST-1 planetary system. 

\begin{figure}[t!]
\centering
\includegraphics[width=0.49\textwidth]{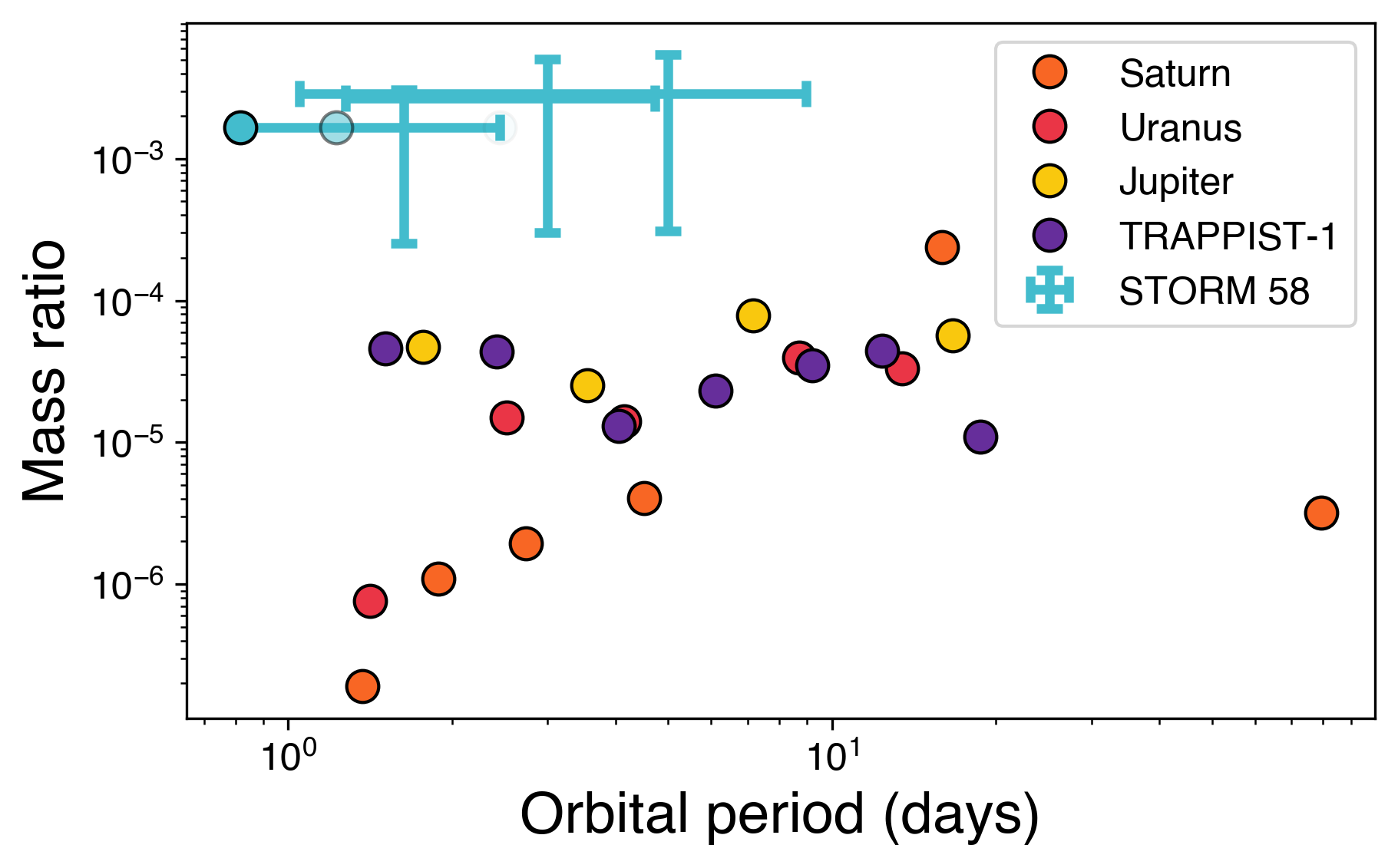}
\caption{The orbital periods and companion/host mass ratios of the STORM 58 candidates compared to large objects ($R > 225$ km) around Solar System planets and the low-mass star TRAPPIST-1. For STORM 58, we show the three possible orbital periods of moon i with blue points (with opacity proportional to the relative probability of each period), while for moons ii and iii we show the 95\% credible interval in orbital period. For all three moon candidates, we show the 95\% credible interval for the mass. While the orbital periods of the STORM 58 candidates are similar, the mass ratios of the STORM 58 candidates are nominally an order of magnitude larger than objects in these other systems.} 
\label{periodmassfigure}
\end{figure}

However, STORM 58 does stand apart from these other systems in terms of the candidate moon masses. We show in Figure \ref{periodmassfigure} the mass ratios and orbital periods of the same objects as in Figure \ref{periodfigure}. We estimate that the STORM 58 candidates have companion/host mass ratios of order $\sim 10^{-4}-10^{-3}$. As a point of comparison, the mass ratio for Ganymede (Jupiter's largest moon), is about 8$\times 10^{-5}$, the mass ratio of Titan (Saturn's largest moon) is about $2.4\times10^{-4}$, and the mass ratio of TRAPPIST-1 b (the most massive planet in the system) is about $4.6\times10^{-5}$. 

\bedit{Perhaps the most likely explanation for this discrepancy is that our estimated masses are systematically wrong. Our modeling relies on many uncertain assumptions (e.g. the moon ages, radiation environment, mass loss physics), and our posteriors touch the low-mass cutoff of our model grid. It is very possible that the masses of the objects are considerably smaller than what we estimate here. But if this is not the case,} our results might be a first indication that larger moons form beyond the solar system than previously seen. Indeed, the \citet{Cilibrasi2021MNRAS} population synthesis models for Galilean moon formation predict the formation of moons with mass ratios as high as $10^{-3}$ --- consistent with the STORM 58 candidates (See Figures \ref{massestimates} and \ref{massagefigure}). If that is true the STORM 58 candidates may represent a scaled-up version of Galilean moon formation.

\subsection{\bedit{Dynamical Stability}}\label{stability}

\bedit{Given the short inferred orbital periods for the STORM 58 moon candidates and their potentially large masses compared to Solar System analogs, we tested which realizations of the STORM 58 system would be dynamically stable. We can then use dynamical stability to further constrain the system parameters. To start, we first performed a quick check by estimating the spacing, $\Delta$, between the moons $j$ and $j+1$ in units of their mutual Hill Radii:}

\begin{equation}
    \Delta = (a_{j+1} - a_{j})/R_H
\end{equation}
\noindent \bedit{where $a_{j}$ is the semimajor axis of the $j$th moon, and $R_H$ is the mutual Hill radius given by: }

\begin{equation}
    R_H  = \left (\frac{m_j + m_{j+1}}{3M} \right)^{1/3} \frac{(a_{j+1} + a_{j})}{2}
\end{equation}

\noindent \bedit{where $m_j$ is the mass of the $j$th moon and $M$ is the host mass. We calculated the spacings for each posterior sample. As expected, given the overlapping period posteriors, we found that many configurations ($\sim$75\%) have a spacing less than $2\sqrt{3}$, the critical value for two-body stability \citep{Gladman1993}. We removed these unstable configurations and then tested three-body stability for approximately 2500 of the remaining posterior samples. Each system was then integrated for 3~Myr using \texttt{REBOUND} and the \texttt{WHFast} integrator \citep{Rein2012, Rein2015a}. We assumed circular orbits for these simulations. Approximately 60\% of the system realizations remained stable for at least 3 Myr, while 40\% became unstable.}

\begin{figure*}[t!]
\centering
\includegraphics[width=0.95\textwidth]{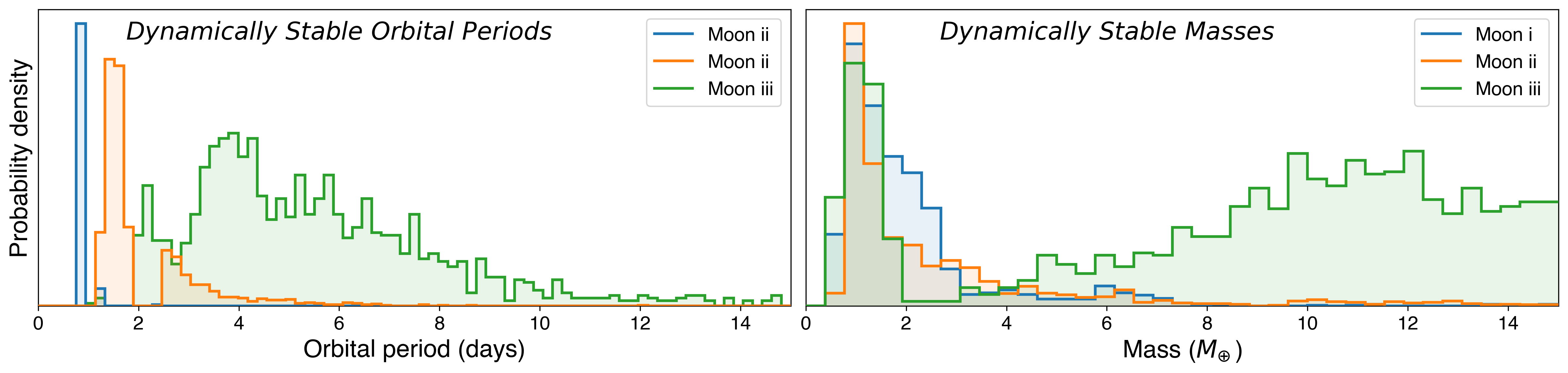}
\caption{\bedit{Probability distributions of the orbital period (\textit{left}) and mass (\textit{right}) of the STORM 58 moons, after removing dynamically unstable system realizations. Requiring dynamical stability sculpts the posterior distributions for orbital period, shifting the period of moon i more strongly towards the 0.82 day option and shifting moon iii towards longer periods. The mass distributions are less affected, although the high mass tail for moon iii is somewhat reduced in prominence. }}  
\label{dynamicalstability}
\end{figure*}

\bedit{Removing the unstable system realizations from the posteriors primarily impacts the periods of the objects --- the shortest period for moon i, 0.82 d, is now even more strongly favored at 93.8\% (5.8\% for 1.23 d and 0.4\% for 2.45 d). The period distribution for moon ii becomes more sharply peaked around 1.5 days, and for moon iii the spike at $\sim$ 1 d goes from $\sim$13\% of realizations to $<1$\%. The highest masses are also disfavored, although not extremely. We show histograms of the masses and periods for moons in the dynamically stable systems in Figure \ref{dynamicalstability}. }

\subsection{Formation timescale}\label{formationtimescale}

If confirmed, STORM~58 would provide the first direct constraint on the timescale over which moons can form. The compact and coplanar architecture of the candidate moons likely points towards formation in-situ within the circumplanetary disk (CPD), rather than capture or collision \citep{2017AJ....153..194F,2018MNRAS.480.4355C}. Existing theoretical models and constraints from CPD observations suggest moon formation timescales in the range of $\sim$0.3-3\,Myr are reasonable \citep{2002AJ....124.3404C,2008Icar..198..163B,2010ApJ...714.1052S,2025PSJ.....6..138B,2026arXiv260810409M}. If our current interpretation of the system is correct, the existence of the three transiting moons implies that the moons must have formed within the first $\sim$Myr of the system's lifetime. If future precise measurements of the moon masses and orbital periods were possible, they could test formation models, and specifically different predictions of moon mass distributions, migration histories, and resonant chain architectures \citep{2002AJ....124.3404C,2006Natur.441..834C,2021MNRAS.504.1854M,Cilibrasi2021MNRAS}. We note that a portion of the posterior for the moon mass is consistent with existing formation models, but if the true moon masses lie toward the higher end of that posterior, current models of moon formation may need to be substantially revised.

\subsection{Is STORM 58 bound to a star?}

STORM 58 is located at a projected separation of about 1100 au from a roughly 0.15 \msun\ star, which is a smaller separation than the distance from several known exoplanets to their host stars \citep[e.g.][]{Naud2014ApJ, Zhang2021ApJL, Rothermich2024AJ}. However, STORM 58 also resides in the most dense region of the Orion Nebula: the Trapezium, where close stellar encounters happen frequently, and where wide binaries ($a\gtrsim 400$ au) are rare \citep{Scally1999MNRAS, Reipurth2007AJ}. We therefore performed a calculation to assess the likelihood that STORM 58 is or could plausibly be bound to any individual star (rather than orbiting on its own within the wider Trapezium system). 

First, we estimated the typical distance between stars in the central region of the Orion Nebula Cluster. \citet{Hillenbrand1998ApJ} measured the central density of the Trapezium cluster to be about $n \approx 17000$ stars per cubic parsec. This corresponds to a typical distance $d \sim (4/3\, \pi\, n)^{-1/3} \sim  5000$ au. Therefore, STORM 58 could be somewhat closer to the nearest star than would be expected by random chance, but only by a factor of a few. Note also that since we only know the projected separation of STORM 58 from the nearest star, it could also be significantly farther away. 

We next estimated time $t_{encounter}$ between stellar encounters for stars with a minimum separation distance $d_{min}$ less than about 1100 au: \begin{equation}
t_{encounter} \sim (\pi\, d_{min}^2\, n\, v)^{-1}
\end{equation}
\noindent where $v$ is the typical velocity of stars in the cluster and $n$ is again the number density of stars in the cluster. Using the velocity dispersion of the Trapezium of 1.3-2 \kms\  \citep{vanAltena1988AJ, Jones1988AJ} as the typical stellar velocity, we estimate that a stellar encounter within 1100 au will take place every $3\times10^5$ to $5\times10^5$ years. Although this timescale is very short compared to the ages of most planetary systems, it is fairly similar to some age estimates for the Trapezium cluster \citep[e.g.][]{Costero2026MNRAS}. This may be an overestimate of the interaction timescale because it is possible that the environment was higher density at the time of the system's formation and it is likely the true distance from STORM 58 to the nearest star is larger than the projected distance of 1100 au. Nevertheless, it remains plausible that if STORM 58 formed bound to a star at roughly 1100 au at the same time of the Trapezium system, it could have remained bound until the present day. 

Given these results, there is no compelling evidence that STORM 58 is currently bound to a star, but it is plausible that it could be. However, it is virtually certain that if the planet is currently bound to a star, it will not remain bound very long --- close flybys with nearby stars will almost certainly cause the planet to be ejected within the next few hundred thousand to million years. It is also possible that STORM 58 was recently ejected from one of the nearby star systems given the short timescale for stellar flyby events.

\subsection{How did STORM 58 form?} \label{storm58formation}

Given that STORM 58 is likely not bound to any individual star (or at least will not remain bound to any stars for long), an important question for the interpretation of this object is the formation mechanism of the primary. If STORM 58 formed in a circumstellar disk and was ejected, then the candidate satellites likely formed in the surrounding circumplanetary disk, which is expected to be truncated within the Hill radius of the planet and which can be replenished by material from the circumstellar disk. On the other hand, if this object formed through the gravitational collapse and fragmentation of the molecular cloud, then the candidate moons may have formed in a process more like a scaled-down version of planet formation in an isolated circumplanetary disk. While full disambiguation of these formation scenarios is difficult, the mass of an object alone can provide a useful distinction. 

Core accretion in a disk can produce a wide range of planet masses \citep{2013ApJ...770..120B}, but gravitational fragmentation has a lower mass limit set by cooling \citep{Rees1976, Rafikov2005, Stamatellos2007, Kratter2010a, Lizano2010, Forgan2011, Adams2025}. Published estimates of the minimum mass for molecular-cloud fragmentation in the literature span about 1--10\,\mj, depending on various assumptions \citep{Rees1976,1976MNRAS.176..367L,2006A&A...458..817W}. Disk fragmentation is also constrained by cooling, with some calculations in the literature allowing masses as low as $\sim$2\,\mj \citep{Adams2025}, while others predict more massive fragments \citep{Rafikov2005,Kratter2010a}. Although some of these are model-dependent limits that are above our central mass estimate of $8.5^{+3.5}_{-2.5}$\,\mj, the mass of STORM 58 alone does not exclude formation in a circumstellar disk or fragmentation of a molecular cloud (both scenarios remain theoretically allowed).

We therefore turn to observations to understand whether this object more likely formed like a planet or in isolation. Microlensing surveys have measured the population of low-mass free-floating planets (which likely formed bound and were ejected) as well as the mass function of isolated stars/brown dwarfs \citep{Gould2022JKAS, Sumi2023AJ}. The stellar/brown dwarf initial mass function has also been measured from imaging in clusters and in the local neighborhood \citep[e.g.][]{Chabrier2005ASSL, Kroupa2013pss5, Kirkpatrick2024ApJS}. Comparing these populations can yield an estimate of the mass at which the free-floating population transitions from being dominated by ejected planets to being dominated by objects that formed like stars. \citet{Yee2025AJ} combined various measurements of the populations of these objects and identified transition masses ranging from $\sim 1$ \mj (using the \citealt{Sumi2023AJ} free floating planet and stellar/brown dwarf mass functions) to $\sim 5$ \mj\ (using the \citealt{Gould2022JKAS} mass functions). Taken at face value, these estimates tend to suggest that 8.5 \mj\ objects STORM 58 is somewhat more likely to have formed like a star than to have been ejected from a planetary system.

We note that these estimates are fairly uncertain --- they require power-law extrapolation of the two populations to determine their intersection, and they are based on an average galactic population of free-floating objects. STORM 58, on the other hand, is located near the core of the most massive star forming region within 500 parsecs of the Sun and is currently found within a few thousand AU of massive B- and O-type stars which likely produce more massive planets than the average star in the Milky Way \citep{2011ApJ...736...89J,Ghezzi2018ApJ,2026ApJ..1005...41W}. Future spectroscopic observations measuring chemical and isotope ratios \citep[e.g.][]{Liu2026ApJ} could reveal additional clues about STORM 58's formation process.

\subsection{Origin of the infrared excess}

In \cite{Ashtari2026Exomoon}, the SED retrieval of STORM~58 incorporating a blackbody infrared excess component favors an excess at the $\approx 4.7\sigma$ level. In Section~\ref{sedfits}, we conducted another retrieval, using the transit informed dilution constraint, that placed tighter constraints on the properties of the disk, assuming our preferred interpretation of the light curve is correct (e.g, that the shallower transit depths in F250M are caused by dilution from IR excess emission in the system). We inferred the presence of a source emitting blackbody radiation with a characteristic temperature of $T_{\rm disk}=1027^{+110}_{-87}$\,K.

Given that STORM 58 is young and objects with similar ages often show IR excess from disks \citep{Rodrigues2025A&A}, we estimated what disk properties would give rise to the spectral signature we infer. Using the fitted blackbody temperature, we estimate the planet-disk separation for two cases: (1) an optically thin disk and (2) an optically thick disk, both using simple models. For the optically thin case, we assume that the IR excess is produced by directly illuminated dust grains that absorb all incident radiation from STORM~58 and re-emit radiation isotropically. The semi-major axis, $a_{\rm thin}$, of the thin disk from \cite{2008ARA&A..46..339W} is given by
\begin{equation}
a_{\rm thin}=\frac{R_{\rm p}}{2}\left(\frac{T_{\rm p,eff}}{T_{\rm disk}}\right)^2.
\end{equation}
Using the planet parameter (median retrieved) values of $T_{\rm p,eff}=2251$ K and $R_{\rm p}=2.3\,R_{\rm Jup}$, we obtain $a_{\rm thin}=2.4\,R_{\rm p}=0.0026$\,AU.

If instead it is optically thick disk, the effective temperature of the disk from \citet{1997ApJ...490..368C} is approximated (in the flat-disk case) by
\begin{equation}
T_{\rm disk}=\left(\frac{2}{3\pi}\right)^{1/4}T_{\rm p,eff}\left(\frac{R_{\rm p}}{a_{\rm thick}}\right)^{3/4}.
\end{equation}
Solving for ${a_{\rm thick}}$ gives
\begin{equation}
a_{\rm thick}=R_{\rm p}\left(\frac{2}{3\pi}\right)^{1/3}\left(\frac{T_{\rm p,eff}}{T_{\rm exc}}\right)^{4/3}.
\end{equation}
Again using the same host planet parameters for STORM~58, this gives $a_{\rm thick}=1.7\,R_{\rm p}=0.0019$\,{\rm AU}.

From these two calculations, we conclude that the disk is likely at a separation of $a_{\rm disk} = 1.7\,R_{\rm p}$ (thick disk) to $a_{\rm disk} = 2.4\,R_{\rm p}$ (thin disk) from the planet, however we caution that these are simple approximations that do not include more complexities \citep{2009MNRAS.397..657A,2017ApJ...842..103S}. Both these estimates place the disk near the Roche limit of STORM~58. Then using a density of  $\rho_p = 0.9\,{\rm g\,cm^{-3}}$ for the planet and $\rho_{\rm s}\sim$1-3$\,{\rm g\,cm^{-3}}$ for a secondary object, the (fluid) Roche limit is given by
\begin{equation}
a_{\rm Roche}=2.44R_{\rm p}\left(\frac{\rho_{\rm p}}{\rho_{\rm s}}\right)^{1/3},
\end{equation}
which corresponds to a disk separation of $a_{\rm Roche}=1.6-2.4\,R_{\rm p}$ \citep{2013ApJ...765L..28T}. \bedit{Either way, this would be interior to the orbits of the moon candidates ($\approx3-10 R_{\rm p}$).} Because $a_{\rm Roche}$ is coincident with $a_{\rm disk}$, the disk could either be formed from a tidally disrupted body/exomoon that previously formed in the system only to be destroyed a short time later \citep[in which case, the disk would be best described as an extrasolar ring, having formed similarly to Saturn's rings;][]{2010Natur.468..943C,2012MNRAS.424.1419L,2022Sci...377.1285W,2024SSRv..220...70M} or it could be a disk remaining from formation in the system, in which case it would be more akin to a circumplanetary disk \citep[CPD;][]{2019ApJ...879L..25I,2021ApJ...916L...2B,2022ApJ...930L...3W,2021AJ....162..286S,2022ApJ...934L..20B,2024ApJ...966L..21C}.  

It is possible, but we think less likely, that the IR excess we infer comes from some other phenomenon. One possibility is that the excess could be caused by a clump of nebulosity coincident with the source, but the ONC nebulosity is generally colder than the excess we measure. Another way to explain the IR excess is the presence of a warm (roughly 1000\,K), luminous companion, but the surface area of this object would need to be considerably larger than the planet itself in order to contribute significant flux to the system. If newly-formed moons do orbit STORM 58, they could be luminous as well and contribute IR flux to the system, but we would then expect to also see secondary eclipses in the light curve that are significantly deeper at 2.5 \micron\ wavelengths than at 1.62 \micron. However, a hot inner CPD or ring is thus the explanation that most naturally accounts for the existing data, and following Occam's razor, we proceed with it as our preferred interpretation. Follow-up observations, especially in the mid-infrared, should help illuminate the source of the excess flux.

\subsection{Future work}\label{futurework}

Going forward, the highest priority objective for STORM 58 is to investigate all remaining possible false positive scenarios and identify a definitive interpretation for the system. Spectroscopy of the host planet could confirm the presence of water absorption and other indicators of low mass and temperature. \bedit{Such a dataset could also reveal whether the host is currently accreting, and help constrain the presence and location of any gas in the system.} Additionally, future time-series photometric observations are critically needed to establish whether the transits show consistent periodicities, durations, depths, shapes, and symmetry over timescales of years. If the transits show consistent shapes and behavior on long timescales, it would strongly support the exomoon interpretation of the light curve. On the other hand, changes to the transit shapes or departures from periodicity would instead support the dust clump interpretation. While the two moon candidates with only a single observed transit may require multiple observations to measure orbits and determine consistency, given that moon candidate i already shows two transits with consistent shape, it could be efficiently confirmed with just another handful of transits.  These future observations may also detect additional candidate exomoons in the system that did not happen to transit during the relatively short initial observation baseline.

If the moons are confirmed and precise orbital ephemerides are measured, follow up characterization is likely to be possible although challenging. If, like the Galilean moons and TRAPPIST-1 planets, the moons are in mean-motion resonances, transit timing variations should be measurable. Detection of the TTV signals could constrain the exomoon masses, eccentricities, and inclinations \citep{2005MNRAS.359..567A,2018A&A...613A..68G,2021PSJ.....2....1A}. Atmospheric characterization of the moons could even be feasible due to the extremely large scale heights at such young ages \citep{Tang2026}. Actually carrying out these measurements would require careful observational design and analysis to account for the nearby nebulosity, planetary variability and the spatially unresolved infrared excess emission. 

Spectroscopy of the host or multiband transit observations could also elucidate the nature of the infrared excess emission. Currently, there is only a single constraint on the relative flux ratios between the host and disk at 1.62 and 2.5 \micron. Adding constraint at different wavelengths could help determine the temperature and geometry of the emitting material. Moreover, extending observations into mid infrared \bedit{and submillimeter wavelengths} could reveal colder circumplanetary material. 

Finally, the method used in this survey to discover STORM~58 can potentially be scaled up to enable  detection of a population of exomoons. Even if it is eventually confirmed, it will be unclear if STORM~58 is representative of exomoon systems or if it is exceptional. Large exomoon transit surveys such as the proposed Roman TEMPO program \citep{2023PASP..135a4401L,2024arXiv240601492S}, as well as future JWST programs, ideally with longer continuous baselines, could place strong constraints on the occurrence rates of the population and determine if moon systems, such as the STORM~58 exomoon candidates, are common.

\section{Conclusion}\label{sec:Conclusion}

In this work, we have investigated the light curve of STORM 58, an $8.5^{+3.5}_{-2.5}$ \mj\ planet located in the Trapezium that was found by \citet{Ashtari2026Exomoon} to show four transit-like events over the course of 36 hours of JWST observations. In this work, we investigate the system and propose an interpretation which, despite remaining speculative, best explains the observations. Our conclusions are summarized as follows: 

\begin{enumerate}
    \item The four signals are almost certainly astrophysical. We subjected the signals to a battery of tests designed to reveal instrumental false positive scenarios, but found no indication that any of the transits were instrumental systematics or other types of false alarms. 
    \item The four signals originate from the STORM 58 system. We localized the position of the transit signals to within 1 milliarcsecond of the location of STORM 58. The probability of an unrelated background or foreground contaminant causing the signals is negligible (about 1 in $5 \times10^7$). 
    \item Two of the signals appear identical in depth and duration, suggesting they could be repeated transits of the same object. The other two signals have significantly different depths and durations, suggesting the presence of up to two additional objects. 
    \item The transits are all about 30\% shallower in the redder F250M bandpass (2.5 \micron) than in the bluer F162M (1.62 \micron) bandpass. We interpret this as the result of dilution from a dusty debris disk or ring system surrounding STORM 58. 
    \item A system of transiting exomoons orbiting STORM 58 is the best explanation for the observations, although this interpretation is not certain. The host is securely classified as a cluster member (with probability $p\gtrsim 0.999$) and therefore is young and low-mass. No ``traditional'' transiting exoplanet false positive scenarios involving eclipsing binary stars can explain the STORM 58 light curve. The most plausible false positive scenario that could explain the STORM 58 light curve is that the transits are caused by clumps of dust \citep{vanEyken2012ApJ, David2017ApJ, Bouma2020AJ}. The morphologies of the STORM 58 transits appear different from the dusty transits in those systems, but we cannot rule this scenario out conclusively. We therefore acknowledge that possibility, but proceed assuming the signals are caused by transiting exomoons.  
    \item Light curve modeling under this assumption suggests a system of three exomoons orbiting STORM 58. If real, the moons are large (most probable radii of $\approx 3$, $5$, and $7$ \rearth), have likely masses in the range $\sim 0.5-10$\mearth, and orbit with short-periods ($\sim 0.8$, 1.5, and 3 days). The companions to STORM 58 could be young analogs of Jupiter's Galilean moons. 
\end{enumerate}

The candidate exomoons orbiting STORM 58 are some of the highest signal-to-noise possible exomoon signals ever discovered (with individual transits ranging in SNR from $\approx 4$ to 24, \citealt{Ashtari2026Exomoon}). Follow-up observations that recover additional transits, measure orbital periods, and test whether the transit shapes remain unchanged over multiple years should make it possible to either confirm the moons or show that they are due to occultations of dust clumps. If the STORM 58 candidates are ultimately confirmed, they would provide an unprecedented glimpse at satellite formation beyond the Solar System and could kick start the field of exomoons the way 51 Pegasi b did for exoplanets over 30 years ago.  

\begin{contribution}

AV led the analysis and writing for this paper (except where noted). MAL performed the SED analysis, wrote Sections \ref{sedfits}, \ref{moonageprior} \ref{formationtimescale}, and \ref{futurework}, contributed to Section \ref{preferredinterpretation} and also led the writing and implementation of the \textit{Storms are brewing in the Orion Nebula Cluster} proposal. YT calculated the mass/radius relationships for young moons and wrote the description of that analysis in Section \ref{mrcalculations}. MG generated the PSF-fit light curve that was an input to the light curves used throughout our analysis, and also performed the PSF fits to the transit response images. AGBT performed calculations for and wrote parts of \bedit{Sections \ref{stability} and} \ref{storm58formation}. KB developed and performed the crosstalk analysis. All other coauthors participated in numerous discussions of the results, read and commented on the manuscript, and helped draw scientific conclusions. 
\end{contribution}

\begin{acknowledgments}

We thank Daniel Eisenstein for helpful discussions on image crosstalk in NIRCam, and we thank Ben Johnson for sharing his code to predict crosstalk images. This work is based on observations made with the NASA/ESA/CSA James Webb Space Telescope. The data presented in this paper were obtained from the Mikulski Archive for Space Telescopes (MAST) at the Space Telescope Science Institute. The specific GO~8155 observations analyzed can be accessed via \dataset[https://doi.org/10.17909/96w0-ds39]{https://doi.org/10.17909/96w0-ds39}. GTO~1256 JWST/NIRCam archival imaging of the ONC was used for supplemental photometry and can be accessed via \dataset[https://doi.org/10.17909/qb1v-fc62]{https://doi.org/10.17909/qb1v-fc62}.  STScI is operated by the Association of Universities for Research in Astronomy, Inc., under NASA contract NAS5–26555. Support to MAST for these data is provided by the NASA Office of Space Science via grant NAG5–7584 and by other grants and contracts. These observations are associated with program GO\,\#8155. Support for program GO\,\#8155 was provided by NASA through a grant from the Space Telescope Science Institute, which is operated by the Association of Universities for Research in Astronomy, Inc., under NASA contract NAS 5-03127. The Gemini Flash 3.6 LLM was used to write code to improve plot aesthetics.

\end{acknowledgments}

\facilities{JWST}.

\software{{\tt astro.py} \citep{2013A&A...558A..33A, 2018AJ....156..123A, 2022ApJ...935..167A}, {\tt numpy} \citep{2020NumPy-Array}}, \texttt{matplotlib} \citep{2007CSE.....9...90H}, \texttt{edmcmc} \citep{Vanderburg2021zndo}, \texttt{mpfit} \citep{mpfit}, {\tt pandas} \citep{2020zndo...3715232R}, {\tt POSEIDON} \citep{MacDonald2017,MacDonald2023}, \texttt{batman} \citep{Kreidberg2015PASP}, \texttt{stpsf} \citep{PSF2012, PSF2014, Perrin_STPSF}

\appendix
\setcounter{figure}{0}
\renewcommand{\thefigure}{A\arabic{figure}}
\vspace{-7mm}

\setcounter{figure}{0}
\renewcommand{\thefigure}{A\arabic{figure}}
\vspace{-7mm}
\section{Transit-Informed Host SED Fits}\label{sedfitappendix}

\begin{figure*}[]
\centering
\includegraphics[width=0.96\textwidth]{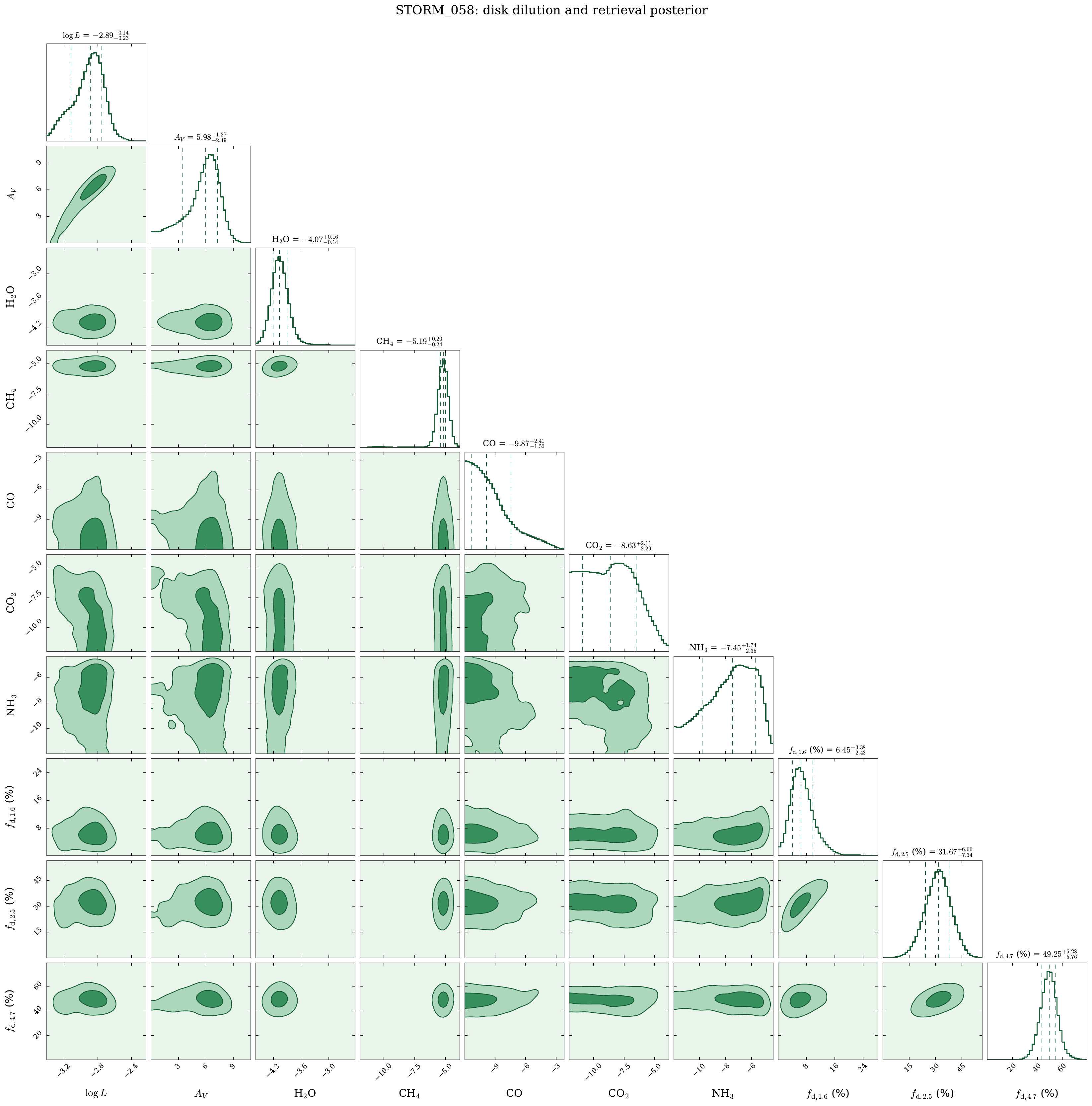}
\caption{Corner plot for STORM\,58 with transit-informed prior.  The dashed lines are the 16th, 50th and 84th percentile values for each individual parameter and the shaded regions are the 1$\sigma$ and 2$\sigma$ contours in the 2D parameter spaces. The lightest green shading is not the 3$\sigma$ contour, but rather just a style choice. Note if the methane detection is real, we suspect it may be due to spectroscopic features from the disk, rather than the host, as hydrocarbons are common in substellar disks. However, the methane detection is very low significance, as opposed to the water opacity, which is much more confident detection and is expected in the atmosphere of young planets \citep[see][for more detail]{Ashtari2026Exomoon}.}
\label{lab3l}
\end{figure*}

In Figure \ref{lab3l}, we show the corner plot for the STORM\,58 SED fits when including transit informed prior, as described in Section \ref{sedfits}.

\section{Transit response images}
\setcounter{figure}{0}
\renewcommand{\thefigure}{B\arabic{figure}}

\begin{figure*}[t!]
\centering
\includegraphics[width=0.8\textwidth]{F162_timage.pdf}
\includegraphics[width=0.8\textwidth]{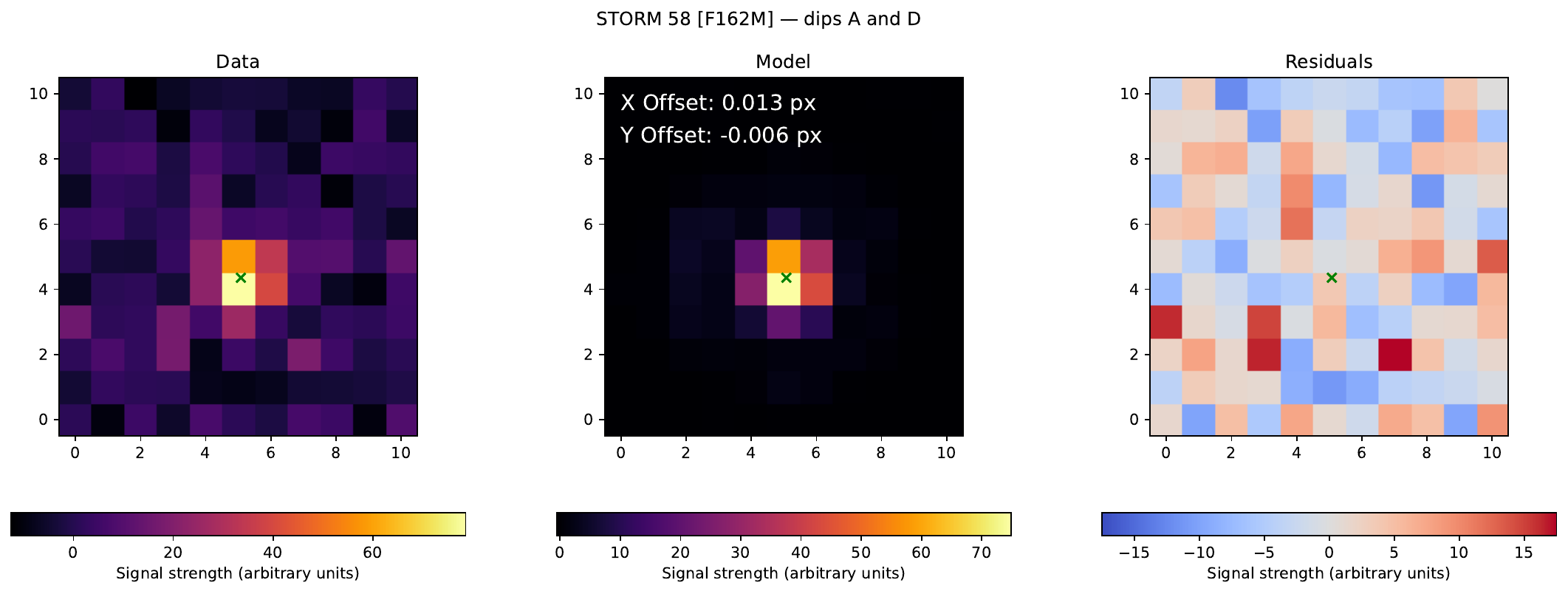}
\includegraphics[width=0.8\textwidth]{F162_transit1secmap.pdf}
\includegraphics[width=0.8\textwidth]{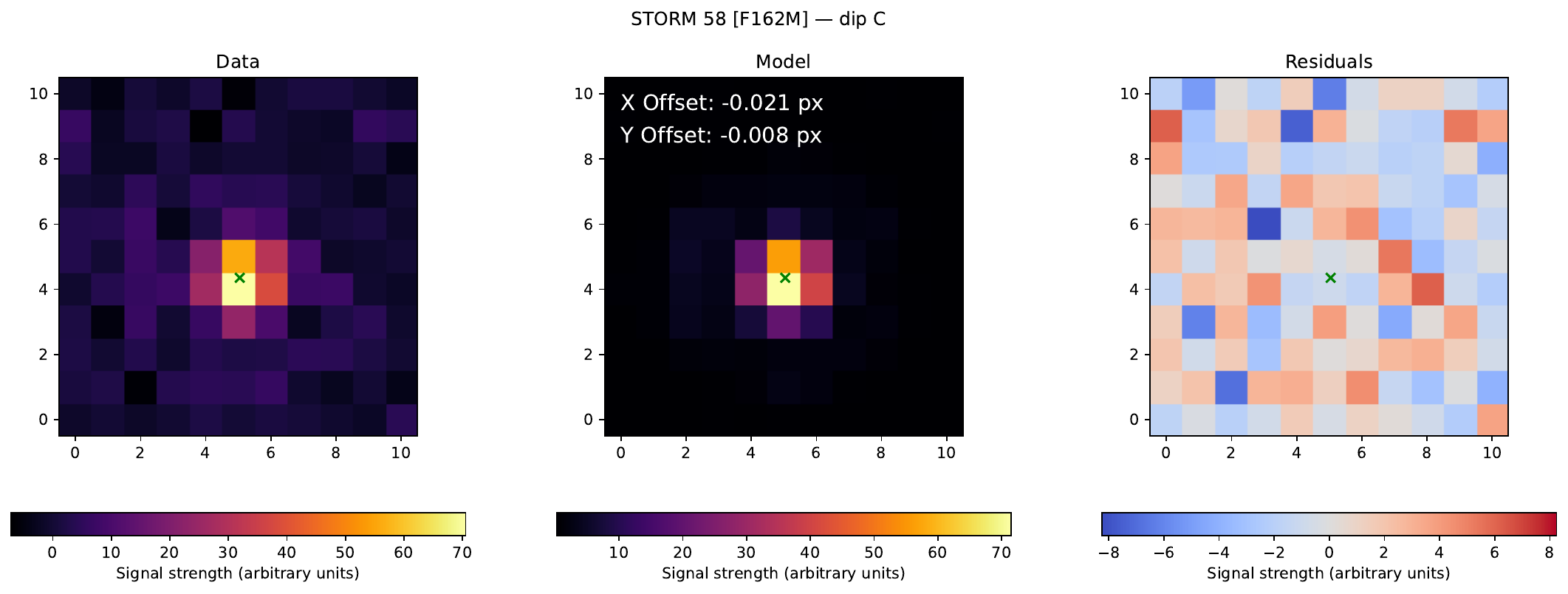}

\caption{Transit response map analysis for the F162M bandpass. \textit{Top row:} The \textit{left} panel shows the median-combined image of STORM 58 in F162M band, the \textit{middle} panel shows the best-fit PSF model to that image, and the \textit{right} panel shows the residuals to that best fit. \textit{Bottom three rows:} Same as the top row, except that the \textit{left} panel shows the transit response map for dips A and D (\textit{second row}), B (\textit{third row}), and C (\textit{bottom row}). The \textit{middle} and \textit{right} panels show the best-fit model and residuals to each transit response map.}
\label{allresponseimages162}
\end{figure*}

\begin{figure*}[t!]
\centering
\includegraphics[width=0.8\textwidth]{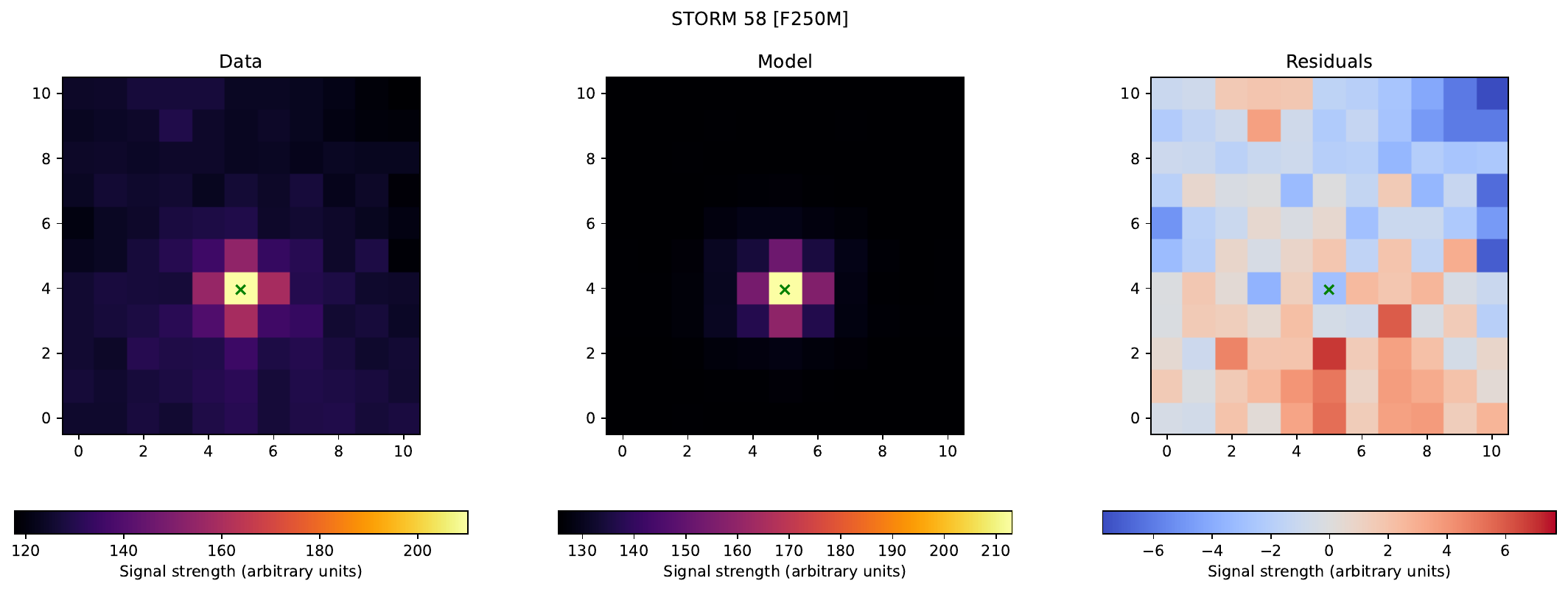}
\includegraphics[width=0.8\textwidth]{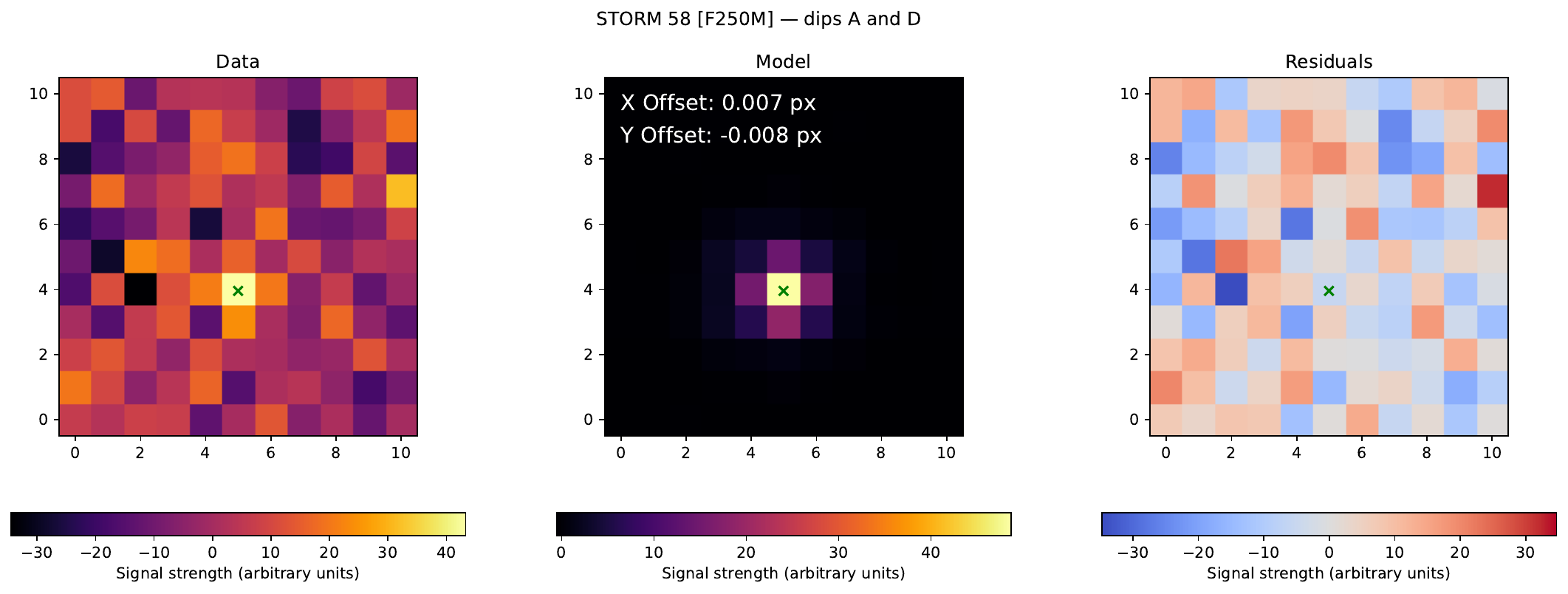}
\includegraphics[width=0.8\textwidth]{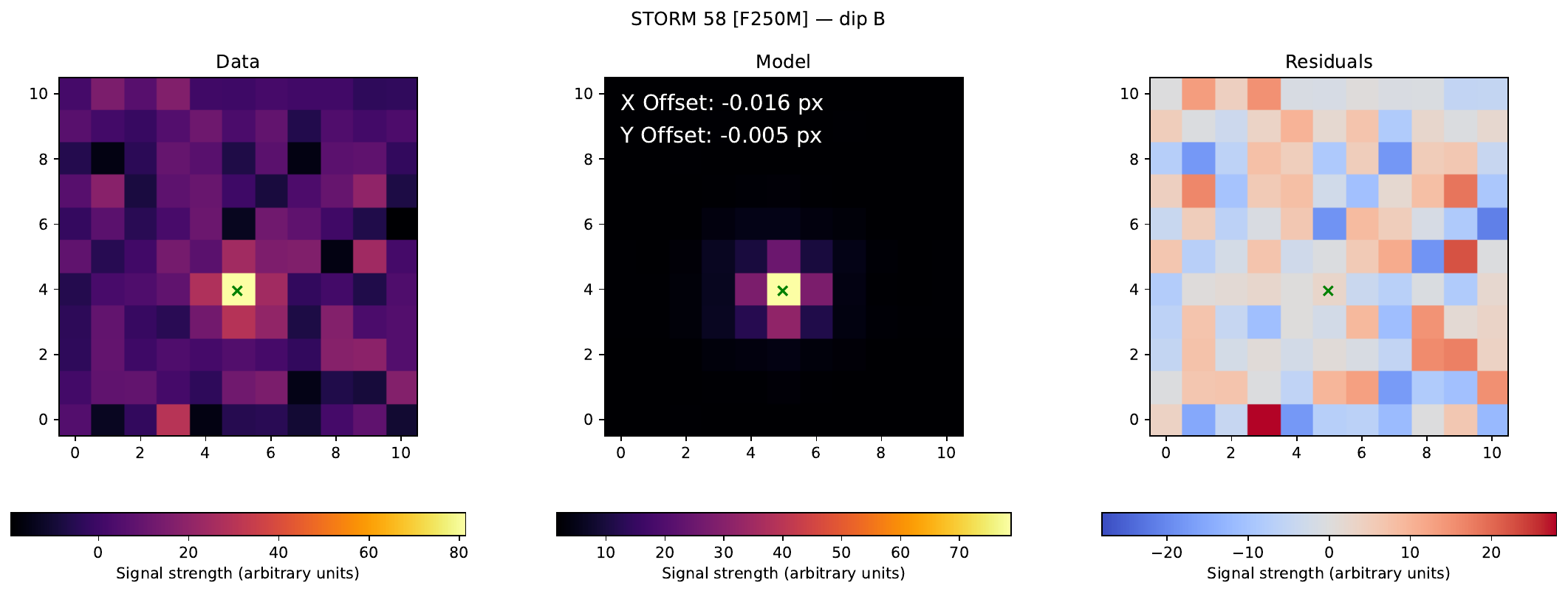}
\includegraphics[width=0.8\textwidth]{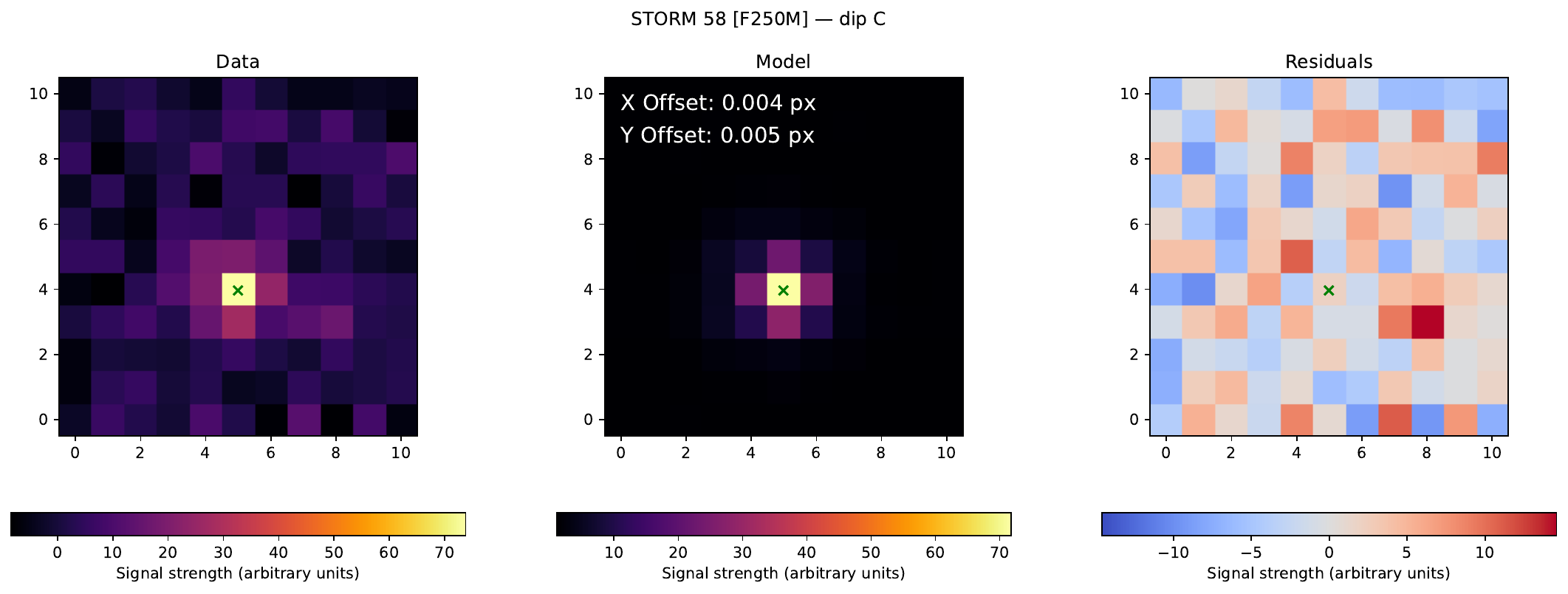}

\caption{Transit response map analysis for the F250M bandpass. \textit{Top row:} The \textit{left} panel shows the median-combined image of STORM 58 in F162M band, the \textit{middle} panel shows the best-fit PSF model to that image, and the \textit{right} panel shows the residuals to that best fit. \textit{Bottom three rows:} Same as the top row, except that the \textit{left} panel shows the transit response map for dips A and D (\textit{second row}), B (\textit{third row}), and C (\textit{bottom row}). The \textit{middle} and \textit{right} panels show the best-fit model and residuals to each transit response map.}
\label{allresponseimages250}
\end{figure*}

In Figures \ref{allresponseimages162} and \ref{allresponseimages250}, we show the transit response images and their best fits for all bands and all transits, as described in Section \ref{transitresponse}. In all cases, the response images are consistent with the sources of the transits being on-target. 

\vspace{4mm}


\bibliographystyle{aasjournalv7}
\end{document}